\documentclass[a4paper,11pt]{article}

\usepackage[T1]{fontenc}
\usepackage[utf8]{inputenc}
\usepackage{fullpage}
\usepackage{times}
\usepackage{microtype}
\usepackage{amsmath,amssymb,amsthm}
\usepackage{booktabs}
\usepackage{enumitem}
\usepackage[small]{caption}
\usepackage{natbib}
\usepackage[hidelinks]{hyperref}
\usepackage[capitalize,nameinlink]{cleveref}
\usepackage{xcolor}
\usepackage{tikz}
\usepackage{authblk}

\newtheorem{theorem}{Theorem}[section]
\newtheorem{corollary}[theorem]{Corollary}
\newtheorem{proposition}[theorem]{Proposition}
\newtheorem{lemma}[theorem]{Lemma}
\newtheorem{claim}{Claim}

\theoremstyle{definition}
\newtheorem{definition}[theorem]{Definition}
\newtheorem{example}[theorem]{Example}

\allowdisplaybreaks
\crefname{claim}{Claim}{Claims}
\Crefname{claim}{Claim}{Claims}
\title{\bfseries Epistemic Pairwise Maximin Share:\\Four Agents and Beyond}

\author{Saar Cohen\textsuperscript{\rm *}, Nicholas Teh\textsuperscript{\rm *}, Paul W. Goldberg, Michael J. Wooldridge}

\affil{University of Oxford, UK}

\date{}

\begin{document}

\maketitle
\def\thefootnote{*}\footnotetext{Equal contribution.}
\def\thefootnote{\arabic{footnote}}

\begin{abstract}
Pairwise maximin share fairness (PMMS) is a strong fairness notion for allocating indivisible goods, which applies the idea of cut-and-choose to every pair of agents. Since PMMS cannot always be satisfied, even when there are only three agents with additive valuations, we study its epistemic relaxation (EPMMS), which requires that each agent can redistribute the goods outside her bundle among the other agents in such a way that PMMS holds from her point of view. Previous work has shown that EPMMS allocations always exist for three agents, and left open the case of four agents. We show that existence is guaranteed for four agents, when there are at most $n+6$ goods for $n$ agents, when the number of additional goods is fixed and the number of agents is sufficiently large, or when all but one of the agents are of at most two types. In contrast, PMMS cannot always be satisfied even when all agents are of at most two types. When each agent has at most two different values for the goods, we can even satisfy the stronger notion of epistemic groupwise maximin share fairness in polynomial time. For arbitrary instances, we prove the existence of $0.904$-approximate EPMMS allocations, thereby improving upon the previously known factor of $5/6$. We also extend several of our exact results to chores, show that a $2/3$ approximation of EPMMS is compatible with Pareto optimality, and establish that $1/2$ is the tight approximation factor under fractional Pareto optimality.
\end{abstract}

\section{Introduction}

Alice, Bob, and Charlie have inherited a number of items from their grandmother, including a painting and several pieces of jewelry. Since the three siblings live in different cities, the family lawyer divides the items on their behalf, and informs each of them only about their own items. How should the lawyer divide the items so that each sibling can be convinced that the outcome is fair?

Dividing resources among interested agents is a fundamental task in society, with applications ranging from settling inheritances to assigning equipment to research groups to distributing donated goods among charities. It has long been studied in mathematics and economics, and more recently in computer science \citep{Moulin2003,AmanatidisEtAl2023}. In many of these applications, the resources are indivisible, which means that some unfairness is unavoidable. Indeed, if a single painting is to be divided between two siblings, then the one who does not receive it will be left envying the other. We therefore need to determine what each agent can reasonably expect to receive. For two agents, a familiar answer comes from \emph{cut-and-choose}: one agent divides the goods into two bundles, the other agent chooses the bundle that she prefers, and the first agent receives the remaining bundle. The first agent can thereby guarantee for herself her \emph{maximin share}, i.e., the best value that she can secure by dividing the goods into two bundles and getting the worse one.

When there are more than two agents, we can apply the same reasoning to every pair of agents. This leads to \emph{pairwise maximin share fairness} (PMMS), a notion introduced by \citet{CaragiannisEtAl2019}, which requires that for every pair of agents, the first agent likes her bundle at least as much as what she could guarantee for herself by dividing the combined goods of the two agents into two bundles. When all goods have positive values, PMMS implies \emph{envy-freeness up to any good} (EFX), which means that any envy that an agent has toward another agent disappears as soon as any good in the latter agent's bundle is removed. Unfortunately, PMMS allocations do not always exist, even when there are only three agents with additive valuations \citep{Golz2026,BeiEtAl2026}.

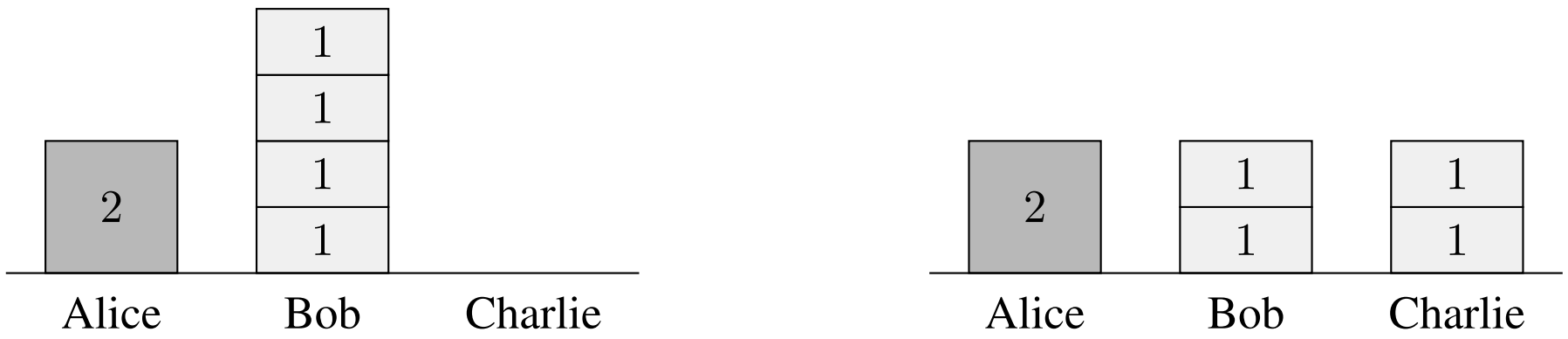
\begin{figure}[t]
\centering
\begin{tikzpicture}[x=1cm,y=0.5cm,every node/.style={font=\small}]
\tikzset{big/.style={draw,fill=black!28},small/.style={draw,fill=black!6}}
\begin{scope}
\draw[big] (0,0) rectangle node{$2$} (1,2);
\foreach \y in {0,1,2,3} \draw[small] (1.6,\y) rectangle node{$1$} (2.6,\y+1);
\draw (-0.3,0)--(4.5,0);
\node at (0.5,-0.6) {Alice}; \node at (2.1,-0.6) {Bob}; \node at (3.7,-0.6) {Charlie};
\node at (2.1,-1.7) {(a) The actual allocation};
\end{scope}
\begin{scope}[xshift=7cm]
\draw[big] (0,0) rectangle node{$2$} (1,2);
\foreach \x in {1.6,3.2} \foreach \y in {0,1} \draw[small] (\x,\y) rectangle node{$1$} (\x+1,\y+1);
\draw (-0.3,0)--(4.5,0);
\node at (0.5,-0.6) {Alice}; \node at (2.1,-0.6) {Bob}; \node at (3.7,-0.6) {Charlie};
\node at (2.1,-1.7) {(b) An allocation that Alice can imagine};
\end{scope}
\end{tikzpicture}
\caption{The perspective of Alice in our example. The numbers are her values for the items. In~(a), Alice could guarantee a value of $3$ for herself by dividing her and Bob's items into two bundles, so PMMS is violated. In~(b), she could only guarantee a value of $2$ in the comparisons with Bob and Charlie. Since her own bundle is the same in both cases, she is satisfied with respect to EPMMS even if the actual allocation is the one in~(a).}
\label{fig:alice}
\end{figure}

Besides the issue of existence, whether PMMS is satisfied for an agent depends not only on her own bundle, but also on how the remaining goods are divided among the other agents. To illustrate this, suppose that Alice receives the painting, which is worth $2$ to her, while Bob and Charlie share four pieces of jewelry, which are worth $1$ each to her. If Bob and Charlie receive two pieces each, then PMMS is satisfied for Alice. However, if Bob receives all four pieces, then Alice could guarantee a value of $3$ for herself by dividing her and Bob's items into two bundles, so PMMS is violated (see \cref{fig:alice}). Hence, the same painting is considered to be fair for Alice in one case but not in the other, although she receives one third of her value for all items in both cases, and the two cases differ only in how the jewelry is divided between Bob and Charlie. This distinction is difficult to justify when Alice does not know how the remaining items have been divided. Such a situation can arise because bundles are kept private, or because there are so many agents that no one keeps track of what all others have received.

Following the epistemic approach to envy-freeness and EFX \citep{AzizEtAl2018,CaragiannisEtAl2023}, \citet{FeldmanEtAl2026} introduced \emph{epistemic PMMS} (EPMMS). This notion requires that each agent can distribute the goods outside her bundle among the other agents in such a way that the PMMS condition holds from her point of view. In our example, Alice is satisfied regardless of how the jewelry is actually divided, because it is possible from her perspective that Bob and Charlie have received two pieces each. Note that different agents may have different distributions in mind, and none of these has to coincide with the actual allocation. As a result, whether an agent is satisfied depends only on her own bundle and her valuation, so the lawyer can convince each sibling of the fairness of the outcome without revealing what the others have received. When there are two agents, EPMMS coincides with PMMS, and when all goods have positive values, it implies the epistemic version of EFX.

Since EPMMS is easier to satisfy than PMMS, one may hope that it can always be attained. Indeed, \citet{FeldmanEtAl2026} showed that EPMMS allocations always exist for three agents, and left open the question of whether this is the case even for four agents. For an arbitrary number of agents, they considered approximations of EPMMS, where each agent only needs to receive an $\alpha$ fraction of the maximin share in each of her comparisons ($\alpha$-EPMMS), and proved that a factor of $\alpha=4/5$ can be attained. \citet{FeldmanNissan2026} improved this factor to $2(\sqrt2-1)\approx0.8284$, and \citet{Wang2026} attained $5/6\approx0.8333$ in polynomial time. However, as far as we are aware, no instance without an EPMMS allocation is known, so it is possible that no approximation is needed at all. This leaves two questions. Do EPMMS allocations always exist for four agents? And how close to EPMMS can we get for an arbitrary number of agents?

\subsection{Our Results}

In this paper, we answer the first question in the affirmative, and make progress on the second one by improving the approximation factor to $0.904$. In addition, we identify several classes of instances with an arbitrary number of agents for which EPMMS can be satisfied exactly. We also investigate the compatibility of EPMMS with economic efficiency, obtaining a tight approximation guarantee under fractional Pareto optimality. As is common in fair division, we assume that the agents have nonnegative additive valuations. Our model is described formally in \cref{sec:preliminaries}, and a summary of our results can be found in \cref{tab:summary}.

In \cref{sec:four}, we prove that an EPMMS allocation always exists for four agents (\cref{thm:four}). We cannot simply allocate a bundle to one agent and apply the known result for three agents to the remaining goods, because an agent who is satisfied in the smaller instance may no longer be satisfied once the allocated bundle is taken into account, even if she would not have been satisfied with that bundle herself \citep{FeldmanEtAl2026}. We therefore consider all four agents simultaneously. Our proof starts with a partition in which one agent is satisfied with every bundle, and repeatedly lets another agent re-divide some of her most valuable bundles. We show that if this never leads to an EPMMS allocation, then the roles of three of the agents can be rotated in such a way that a certain bundle becomes strictly less valuable to the fourth agent. Since there are only finitely many bundles, this cannot continue indefinitely.

\begin{table}[t]
\centering
\small
\begin{tabular}{@{}lll@{}}
\toprule
Setting & Guarantee & Result\\
\midrule
Four agents & EPMMS & \cref{thm:four}\\
Two types and one additional agent & EPMMS and IMMP & \cref{thm:types}\\
$m\le n+6$ & EPMMS$^*$ & \cref{thm:fewgoods}\\
$m\le 2n+1$, no agent is satisfied with a single good & EPMMS & \cref{thm:nosingle}\\
$m\le n+c$, fixed $c$, sufficiently large $n$ & EPMMS$^*$ & \cref{thm:manyagents}\\
At most two values per agent & EGMMS$^*$ & \cref{thm:twovalues}\\
Chores, up to four agents or two types plus one & EPMMS & \cref{cor:chores}\\
\midrule
Any instance of goods & $0.904$-EPMMS & \cref{thm:main}\\
$\sigma$-smooth valuations & $(1-\sigma)$-EPMMS$^*$ & \cref{thm:smooth}\\
\midrule
Pareto optimality & $2/3$-EPMMS & \cref{thm:po}\\
Fractional Pareto optimality & $1/2$-EPMMS (tight) & \cref{thm:fpo}\\
\bottomrule
\end{tabular}
\caption{Guarantees for additive valuations, where $n$ and $m$ denote the numbers of agents and goods, respectively. An asterisk indicates a polynomial-time algorithm, while the other results only concern existence. For any instance of goods, the best previously known factor was $5/6$, which can be attained in polynomial time \citep{Wang2026}. The factor $1/2$ for fractional Pareto optimality is tight, whereas we do not know whether this is also the case for the factor $2/3$ for Pareto optimality. IMMP requires that each agent receives her MMS or satisfies PMMS in the actual allocation. EGMMS extends the epistemic comparisons to groups of all sizes. The formal definitions can be found in the respective sections.}
\label{tab:summary}
\end{table}

In \cref{sec:special}, we present exact results for any number of agents. First, we consider instances in which many agents have the same preferences. We show that if all agents except for at most one are of at most two types, where agents of the same type have the same valuation, then there is an EPMMS allocation in which each agent additionally receives her maximin share with respect to all goods and all agents (MMS) or satisfies PMMS in the actual allocation (\cref{thm:types}). Next, we turn to instances in which the number of goods $m$ is not much larger than the number of agents $n$. We show that an EPMMS allocation always exists when there are at most $n+6$ goods (\cref{thm:fewgoods}). In contrast, this number of goods is not sufficient for PMMS for any $n\ge3$ \citep{WuHouDong2026}, nor for MMS when $n=3$ \citep{FeigeSapirTauber2021}. Our proof relies on the result for four agents. More generally, we show that if EPMMS allocations exist for all instances with at most $r$ agents, where $r\ge3$, then they also exist for all instances with at most $n+r+2$ goods. Moreover, if the number of agents is sufficiently large, then any fixed number of additional goods can be accommodated (\cref{thm:manyagents}).

We then consider \emph{personalized bivalued valuations}, where each agent has two possible values for the goods, and these values may differ across agents. Such valuations arise, for example, when each agent only distinguishes between goods that she particularly likes and all other goods. In this case, we can even attain \emph{epistemic groupwise maximin share fairness} (EGMMS), which strengthens EPMMS by requiring that each agent can use a single partition for her comparisons with all groups of other agents, and we give a polynomial-time algorithm for this task (\cref{thm:twovalues}). This strengthens both the result of \citet{FeldmanEtAl2026} on EGMMS, which assumes that the two values are the same for all agents, and that of \citet{Zhang2026} on MMS for goods. Our proof uses the observation that if an agent divides the goods into $n$ bundles as evenly as possible, then she is satisfied with each of these bundles, as well as with the bundles that lie between two of them in terms of the numbers of goods of either value, provided that their value is not too small. We also answer a question of \citet{FeldmanEtAl2026} by showing that PMMS and MMS together do not imply EGMMS, even when the two values are the same for all agents (\cref{prop:separation}). Finally, we turn to chores, i.e., items that the agents would rather not receive, such as household tasks. We show that the existence of EPMMS allocations for chores can be reduced to their existence for goods (\cref{thm:chores}). As a consequence, our results for four agents and for few types of agents also hold for chores (\cref{cor:chores}).

In \cref{sec:overview}, we turn to arbitrary instances and explain the main ideas behind our approximation informally. We revisit the lone-divider approach, which \citet{AkramiRathi2025} used for epistemic EFX and \citet{FeldmanNissan2026} for EPMMS. In this approach, one agent divides the remaining goods into bundles that she is satisfied with, some of these bundles are allocated, and the process is repeated with the remaining agents. We give a short derivation of the factor of \citet{FeldmanNissan2026}, which they showed to be the best possible for their argument. Our derivation also shows why it is difficult to go beyond this factor: if we allocate bundles that consist only of small goods, then the large goods accumulate, and a remaining agent may eventually have to put two or three of them into the same bundle.

In \cref{sec:main}, we address this difficulty by distributing the large goods over different bundles. Specifically, we allow different agents to propose bundles at the same stage, and give priority to the most valuable good in each bundle, which we call its \emph{leader}. With this rule, we show that a $0.904$-EPMMS allocation exists for any number of agents (\cref{thm:main}). Unlike the $5/6$ approximation of \citet{Wang2026}, however, our proof does not yield a polynomial-time algorithm. The main idea of the proof is that if we cannot complete the allocation, then a better choice could have been made at an earlier stage. To find this stage, we consider a remaining agent, take back some of the allocated bundles in increasing order of their leaders, and study how this agent would divide the goods that are then available. By counting large goods in this partition and in the bundles chosen at an earlier stage, we show that the earlier choice could have been improved. The last part of the proof requires moving goods along a sequence of bundles.

In \cref{sec:smooth}, we show that a better factor can be attained when goods of similar ranks have similar values. Suppose that each agent sorts the goods in nonincreasing order of value and divides them into blocks of $n$ consecutive goods, where goods of value $0$ are added to complete the last block. If the values within each block differ by at most a $\sigma$ fraction of the agent's average value per bundle, then a $(1-\sigma)$-EPMMS allocation can be computed in polynomial time (\cref{thm:smooth}).

Finally, in \cref{sec:efficiency}, we investigate how much fairness can be guaranteed together with economic efficiency. An allocation is \emph{Pareto optimal} if no other allocation makes some agent better off and no agent worse off. On the positive side, we show that a Pareto optimal $2/3$-EPMMS allocation always exists (\cref{thm:po}). Our proof specifies a value for each agent such that every bundle of at least this value satisfies her up to a factor of $2/3$, and shows that all of these values can be attained simultaneously. Since a Pareto improvement does not make any agent worse off, it preserves the guarantee. On the negative side, if we require \emph{fractional} Pareto optimality, which also rules out improvements in which goods are divided, then the best possible factor drops to $1/2$, even when there are only two agents and three goods (\cref{thm:fpo}). We also give a sufficient condition for attaining groupwise maximin share fairness together with fractional Pareto optimality when enough goods have a common value (\cref{prop:unit}).

\subsection{Further Related Work}

\paragraph{Pairwise maximin share and EFX.}
\citet{CaragiannisEtAl2019} showed that maximizing Nash welfare gives a $2/(1+\sqrt5)\approx0.618$ approximation of PMMS, and \citet{Kurokawa2017} obtained a $(\sqrt{17}-1)/4\approx0.781$ approximation. \citet{BarmanKarPathak2024} gave approximations that depend on how much the values of each good differ across agents. PMMS allocations are known to exist when all agents have the same valuation \citep{BarmanEtAl2018GMMS} and for certain other restricted classes of valuations \citep{ByrkaMalinkaPonitka2026,ChristodoulouMastrakoulis2026}. \citet{Aziz2026} gave a four-agent instance without a PMMS allocation, followed by three-agent examples \citep{Golz2026,BeiEtAl2026}. \citet[Corollary~1]{WuHouDong2026} showed that for every $n\ge3$, there is an instance with $n+6$ goods that does not admit a PMMS allocation. \citet{FeldmanNissan2026} showed that PMMS allocations may not exist even under an identical ranking, and that no factor above $0.973$ can be guaranteed even for two types of agents. EFX allocations exist for two agents with monotone valuations \citep{PlautRoughgarden2020} and for three agents with additive valuations \citep{ChaudhuryGargMehlhorn2024}, but do not necessarily exist for three agents with submodular valuations \citep{AkramiEtAl2026EFX}. \citet{AmanatidisBirmpasMarkakis2018} studied implications between approximate fairness notions.

\paragraph{Epistemic and individual guarantees.}
Besides the epistemic approach, other notions have been proposed for agents who do not know how the remaining goods are divided. \citet{ChanEtAl2019} introduced \emph{maximin-awareness}, which requires that no matter how these goods are divided among the other agents, there is at least one agent whom she does not envy, and \citet{HosseiniEtAl2020} studied envy-freeness when some of the goods are hidden. \citet{CaragiannisEtAl2023} proved the existence of epistemic EFX allocations for additive valuations. \citet{AkramiRathi2025} extended this to monotone valuations using a lone-divider argument. \citet{FeldmanEtAl2026} showed that the same reasoning does not carry over to EPMMS and proved existence for two types of additive agents. For three agents, they obtained EPMMS together with IMMP, which requires that each agent receives her MMS or satisfies PMMS. A related condition, IMMX, allows each agent to satisfy either MMS or EFX \citep{BabaioffFrosh2026}. \citet[Theorem~4]{HosseiniEtAl2026} showed that such allocations exist for two types of agents and one additional agent, even when the items may be goods or chores. In the case of goods, we strengthen this result by replacing EFX with PMMS, which is the stronger notion when all goods have positive values, and by attaining EPMMS at the same time.

\paragraph{Maximin share.}
The MMS \citep{Budish2011} is defined with respect to all goods and all agents. For $m\le n+2$, it is even possible to satisfy groupwise maximin share fairness (GMMS), which applies the maximin share to all groups of agents \citep{AmanatidisMarkakisNtokos2020}. MMS allocations exist for $m\le n+5$ \citep{FeigeSapirTauber2021}, for $m\le n+6$ if $n\ne3$, and for $m\le n+c$ with $c$ fixed and sufficiently many agents \citep{Hummel2023}. For monotone valuations, \citet{Feige2026} showed that the number of additional goods that can always be accommodated is logarithmic in $n$. In general, only approximations of MMS are possible \citep{KurokawaProcacciaWang2018,GhodsiEtAl2018,BarmanKrishnamurthy2020,GargTaki2021,AkramiGarg2024,HeidariEtAl2026}, and the best known factor is $7/9$ \citep{HuangZhou2025}. We use the reduction to identical rankings from the MMS literature \citep{BouveretLemaitre2016} in its epistemic form \citep{FeldmanEtAl2026}, as well as the lone-divider method of \citet{Kuhn1967} and its matching formulation \citep{AignerHorevSegalHalevi2022}, which has also been applied to MMS \citep{HosseiniSearnsSegalHalevi2022}. For broader accounts of fair allocation, see \citet{Moulin2003} and \citet{AmanatidisEtAl2023}.

\section{Preliminaries}\label{sec:preliminaries}

Let $N=[n]$ be the set of agents, where we use $[z]$ to denote $\{1,\dots,z\}$ for each positive integer $z$, and let $M$ be the set of $m$ indivisible goods. Each agent $i$ has a nonnegative additive valuation $v_i$, i.e., $v_i(S)=\sum_{g\in S}v_i(\{g\})$ for every $S\subseteq M$. We write $v_i(g)$ instead of $v_i(\{g\})$ for a single good $g$. A \emph{bundle} is a subset of $M$. The parts of a partition are indexed and may be empty. We let $[0]=\varnothing$, and only the empty set can be partitioned into zero parts. An \emph{allocation} $(A_1,\dots,A_n)$ is an ordered partition of $M$ into $n$ bundles such that bundle $A_i$ is allocated to agent $i$. A \emph{singleton} is a bundle that consists of a single good.

For a positive integer $k$ and a bundle $S$, let
\[
 \mu_i(k,S)=\max_{(S_1,\ldots,S_k)}\,\min_{j\in[k]}v_i(S_j),
\]
where the maximum is taken over all partitions of $S$ into $k$ bundles. Agent $i$ receives her \emph{maximin share} (MMS) if $v_i(A_i)\ge\mu_i(n,M)$. We write $\mu_i(S)=\mu_i(2,S)$ since most of our comparisons involve only two bundles. For $\alpha\in(0,1]$, an allocation is \emph{$\alpha$-PMMS} if $v_i(A_i)\ge\alpha\,\mu_i(A_i\cup A_j)$ for all distinct $i,j\in N$. We write \emph{PMMS} for $1$-PMMS. For disjoint bundles $A,C$, we say that $A$ is \emph{$\alpha$-satisfactory toward} $C$ for agent $i$ if $v_i(A)\ge\alpha\,\mu_i(A\cup C)$.

\begin{definition}[\citealp{FeldmanEtAl2026}]\label[definition]{def:epmms}
A bundle $A$ is \emph{$\alpha$-feasible} for agent $i$ if there exists a partition $(C_1,\dots,C_{n-1})$ of $M\setminus A$ such that $A$ is $\alpha$-satisfactory toward $C_k$ for agent $i$ for every $k\in[n-1]$. An allocation $(A_1,\dots,A_n)$ is \emph{$\alpha$-EPMMS} if $A_i$ is $\alpha$-feasible for agent $i$ for every $i\in N$. We write \emph{EPMMS} for $1$-EPMMS.
\end{definition}

When $\alpha$ is clear from the context, we say that an agent \emph{accepts} a bundle if it is $\alpha$-feasible for her, and that she \emph{rejects} it otherwise. Note that whether an agent accepts a bundle depends only on the bundle and her valuation, and not on how the remaining goods are actually allocated. Moreover, different agents may use different partitions $(C_1,\dots,C_{n-1})$. In particular, when we show that an agent accepts a bundle, we may rearrange all other goods as we like.

\paragraph{Comparing two bundles.}
The following lemma describes what happens when a bundle is not $\alpha$-satisfactory toward another bundle. The quantity $q=\frac2\alpha-1$, which is at least $1$, will be used throughout the paper.

\begin{lemma}\label[lemma]{lem:cut}
Let $v$ be an additive valuation, and let $A$ and $C$ be disjoint bundles such that $A$ is not $\alpha$-satisfactory toward $C$. Then the following hold.
\begin{enumerate}[label=\textup{(\roman*)},leftmargin=2em]
\item The goods in $A\cup C$ can be partitioned into two parts that are both worth more than $v(A)/\alpha$.
\item There exist partitions $(A_1,A_2)$ of $A$ and $(C_1,C_2)$ of $C$ such that
\[
v(C_1)>v(A_1)+\left(\tfrac1\alpha-1\right)v(A)\quad\text{and}\quad v(C_2)>v(A_2)+\left(\tfrac1\alpha-1\right)v(A).
\]
Conversely, if such partitions exist, then $A$ is not $\alpha$-satisfactory toward $C$.
\item $v(C)>q\cdot v(A)$ and $C$ contains at least two goods of positive value.
\end{enumerate}
\end{lemma}

\begin{proof}
Part~(i) follows from the definition of the maximin share. Let $(S_1,S_2)$ be the partition from (i), and let $C_1=C\cap S_1$, $A_1=A\cap S_2$, $C_2=C\cap S_2$, and $A_2=A\cap S_1$. Then $v(C_1)+v(A_2)=v(S_1)>v(A)/\alpha=v(A_1)+v(A_2)+(\frac1\alpha-1)v(A)$, and the first inequality in (ii) follows. The second one is analogous. By summing up the two inequalities, we get $v(C)>(\frac2\alpha-1)v(A)=q\cdot v(A)$. Moreover, $C_1$ and $C_2$ both have positive value. For the converse in (ii), the parts $A_1\cup C_2$ and $A_2\cup C_1$ are both worth more than $v(A)/\alpha$, so $\alpha\,\mu(A\cup C)>v(A)$, where $\mu$ denotes the maximin share with respect to $v$.
\end{proof}

\cref{lem:cut} implies that $A$ is $\alpha$-satisfactory toward $C$ whenever $v(C)\le q\cdot v(A)$ or $|C|\leq 1$. We will use both conditions frequently.

The next lemma states that replacing goods in an $\alpha$-feasible bundle by goods of at least the same value preserves $\alpha$-feasibility. Its proof, like that of \cref{lem:ordered}, can be found in \cref{app:ordered}.

\begin{lemma}\label[lemma]{lem:dominance}
Let $A$ and $A'$ be bundles such that the goods in $A$ can be matched to different goods in $A'$ that agent $i$ values at least as much. If $A$ is $\alpha$-feasible for agent $i$, then so is $A'$.
\end{lemma}

\paragraph{Leximin partitions.}
Consider a collection of partitions of a set of goods into a fixed number of bundles, and a valuation $v$. A \emph{leximin} partition in this collection maximizes the smallest value of a bundle, subject to that maximizes the second smallest value, and so on. The next lemma is standard, and implies that if all agents have the same valuation, then a leximin partition satisfies PMMS \citep{BarmanEtAl2018GMMS}.

\begin{lemma}\label[lemma]{lem:leximin}
Let $X$ be a leximin partition in a collection of partitions. Suppose that we replace some of the bundles in $X$ by the same number of bundles with the same union, and that each new bundle is worth more than the least valuable of the replaced bundles. Then the resulting partition does not belong to the collection.
\end{lemma}

\begin{proof}
Let $z$ be the smallest value of a replaced bundle. The replacement does not change the number of bundles of each value less than $z$, and strictly decreases the number of bundles of value exactly $z$. Hence, the new partition is preferred to $X$ with respect to leximin.
\end{proof}

\paragraph{Reductions.}
We now present two reductions that simplify the instances that we need to consider. An instance has an \emph{identical ranking} if the goods can be labeled $g_1,\dots,g_m$ so that $v_i(g_1)\ge\dots\ge v_i(g_m)$ for every agent $i$. Given an instance, its \emph{ordered version} is the instance with goods $g_1,\dots,g_m$ in which the value of agent $i$ for $g_r$ is the $r$th largest value of agent $i$ for a good in the original instance.

\begin{lemma}\label[lemma]{lem:ordered}
Let $\alpha\in(0,1]$.
\begin{enumerate}[label=\textup{(\roman*)},leftmargin=2em]
\item If the ordered version of an instance admits an $\alpha$-EPMMS allocation, then so does the instance itself.
\item Fix $n$, and suppose that an $\alpha$-EPMMS allocation exists for every instance with $n$ agents and an identical ranking in which all goods have positive values and each agent assigns different values to any two different bundles. Then, an $\alpha$-EPMMS allocation exists for every instance with $n$ agents.
\end{enumerate}
\end{lemma}

Part~(i) is due to \citet{FeldmanEtAl2026}, whose proof uses an argument similar to that of \cref{lem:dominance}. We provide a proof for completeness. The second reduction allows us to allocate a single good to an agent and continue with the remaining agents and goods. Similar reductions are a standard tool for approximating MMS \citep[e.g.,][]{GhodsiEtAl2018,GargTaki2021}.

\begin{lemma}\label[lemma]{lem:reduction}
Let $n\ge2$ and $\alpha\in(0,1]$. Suppose that some agent accepts a singleton. If we allocate it to her, then any $\alpha$-EPMMS allocation of the remaining goods among the remaining $n-1$ agents yields an $\alpha$-EPMMS allocation of the original instance.
\end{lemma}

\begin{proof}
Consider another agent, and a partition of the remaining goods outside her bundle into $n-2$ parts that shows that her bundle is $\alpha$-feasible in the smaller instance. If we add the singleton as another part, then we obtain $n-1$ parts, and her bundle is $\alpha$-satisfactory toward the singleton by \cref{lem:cut}(iii).
\end{proof}

\paragraph{Partial matchings.}
We will use the following consequence of Hall's theorem, which extends a lemma of \citet{AkramiRathi2025}. Unlike their lemma, it allows us to choose one bundle that is only allocated if all other bundles are allocated as well. In \cref{sec:surplus}, this will be the only bundle with three goods, and in \cref{sec:main}, the bundle whose most valuable good is the worst.

\begin{lemma}\label[lemma]{lem:matching}
Suppose that there are $t\ge1$ agents and $t$ bundles, and that each bundle is accepted by at least one agent. Let $\hat B$ be one of the bundles. Then it is possible to allocate a nonempty set of bundles to the same number of agents, one bundle each, such that
\begin{itemize}
\item every agent accepts the bundle that she receives, and every agent who does not receive a bundle rejects all allocated bundles, and
\item either all $t$ bundles are allocated, or $\hat B$ is not allocated.
\end{itemize}
\end{lemma}

\begin{proof}
For a set $\mathcal S$ of bundles, let $N(\mathcal S)$ be the set of agents who accept at least one bundle in $\mathcal S$. If $|N(\mathcal S)|>|\mathcal S|$ for every nonempty set $\mathcal S$ that does not contain $\hat B$, then we allocate $\hat B$ to an agent who accepts it. Every set $\mathcal S$ of other bundles is still accepted by at least $|\mathcal S|$ other agents, so by Hall's theorem, all bundles can be allocated. Otherwise, let $\mathcal S$ be an inclusion-minimal nonempty set with $\hat B\notin\mathcal S$ and $|N(\mathcal S)|\le|\mathcal S|$. By minimality, every nonempty proper subset $\mathcal S'$ of $\mathcal S$ satisfies $|N(\mathcal S')|>|\mathcal S'|$. Since every bundle is accepted by at least one agent, this implies that $|N(\mathcal S)|=|\mathcal S|$, and that the bundles in $\mathcal S$ can be allocated to the agents in $N(\mathcal S)$ by Hall's theorem. All other agents reject every bundle in $\mathcal S$.
\end{proof}

If we know which agent accepts which bundle, then the allocation in \cref{lem:matching} can be found in polynomial time. Indeed, by Hall's theorem, there is a nonempty set $\mathcal S$ with $\hat B\notin\mathcal S$ and $|N(\mathcal S)|\le|\mathcal S|$ if and only if for some agent, the bundles other than $\hat B$ cannot be matched to the other agents. If such a set exists, then we can find an inclusion-minimal one by removing bundles one at a time, as long as the remaining bundles still contain such a set.

\section{Four Agents}\label{sec:four}

In this section, we show that an EPMMS allocation always exists for four agents. Throughout the section, we let $\alpha=1$, so an agent accepts a bundle if it is $1$-feasible for her.

\begin{theorem}\label{thm:four}
Every instance with four agents and additive valuations admits an EPMMS allocation.
\end{theorem}

Our proof relies on one simple operation, which allows an agent to turn her most valuable bundles in a partition into bundles that she accepts.

\begin{lemma}\label[lemma]{lem:redivide}
Let $X$ be a partition of $M$ into $n$ bundles, and let $\mathcal T$ be a nonempty set of bundles in $X$ such that agent $i$ values each bundle in $\mathcal T$ at least as much as each bundle not in $\mathcal T$. If we replace $\mathcal T$ by a leximin partition of the goods in these bundles into $|\mathcal T|$ bundles according to $v_i$, then agent $i$ accepts each of the $|\mathcal T|$ new bundles. In particular, agent $i$ accepts her most valuable bundle in every partition of $M$ into $n$ bundles.
\end{lemma}

\begin{proof}
Let $A$ be one of the new bundles. We show that the other $n-1$ bundles in the resulting partition demonstrate that $A$ is $1$-feasible for agent $i$. If $C$ is a bundle not in $\mathcal T$, then $v_i(C)$ is at most the smallest value of a bundle in $\mathcal T$, which is at most the smallest value of a new bundle by the choice of the leximin partition. Hence $v_i(C)\le v_i(A)$, and $A$ is $1$-satisfactory toward $C$ by \cref{lem:cut}(iii). If $C$ is another new bundle and $A$ is not $1$-satisfactory toward $C$, then by \cref{lem:cut}(i), the goods in $A\cup C$ can be partitioned into two bundles that are both worth more than $v_i(A)$, which contradicts \cref{lem:leximin}. The final statement follows by letting $\mathcal T$ consist only of the most valuable bundle, in which case the partition does not change.
\end{proof}

When we apply \cref{lem:redivide}, we say that agent $i$ \emph{re-divides} the bundles in $\mathcal T$. Observe that the bundles outside $\mathcal T$ do not change, so every agent who accepted or rejected one of them continues to do so. If the operation does not lead to a desired allocation, we can also undo it. \citet{FeldmanEtAl2026} used this operation for three agents and for two types of agents, and \citet{ChanEtAl2019} for three agents in the context of maximin-awareness. In these proofs, the operation is applied only once, whereas we will let different agents apply it repeatedly.

As a warm-up, let us see how the lemma implies the result of \citet{FeldmanEtAl2026} for three agents. Agent~$1$ starts with a leximin partition of $M$ into three bundles, all of which she accepts. If agents~$2$ and $3$ accept two different bundles, we allocate these bundles to them and the remaining bundle to agent~$1$. Otherwise, since each of them accepts at least one bundle, both accept the same bundle $Y$ and reject the other two. We let agent~$2$ re-divide her two most valuable bundles, one of which is $Y$. Agent~$3$ rejects the third bundle, so her most valuable bundle is one of the two new bundles. We allocate this bundle to agent~$3$, the other new bundle to agent~$2$, and the third bundle to agent~$1$. Every agent accepts her bundle.

For four agents, we may need several re-divisions. Suppose that no EPMMS allocation exists. We will show that we can repeat the operation in such a way that one agent assigns a strictly smaller value to a particular bundle each time.

\begin{proof}[Proof of \cref{thm:four}]
Assume for the sake of contradiction that some instance with four agents does not admit an EPMMS allocation. We will use the following definition. For an ordering $(a,b,c,d)$ of the four agents, we say that a partition $(X,Y_1,Y_2,Y_3)$ of $M$ is \emph{arranged} for $(a,b,c,d)$ if
\begin{itemize}
\item agent $a$ accepts $X$,
\item agent $b$ accepts each of $Y_1,Y_2,Y_3$, and
\item agents $c$ and $d$ reject $X$.
\end{itemize}

\paragraph{Step 1. Finding an arranged partition.}
Let agent $1$ choose a leximin partition of $M$ into four bundles. By \cref{lem:redivide}, she accepts all four bundles. We refer to this partition as $X^*$, and to agents $2,3,4$ as the \emph{other agents}.
We first establish the following property of $X^*$.
\begin{itemize}
\item[$(\star)$] Let $\{i,j,k\}=\{2,3,4\}$, and let $X$ be a least valuable bundle of $X^*$ for agent $i$. If agent $k$ accepts $X$, then agent $j$ also accepts $X$, and $v_j(X)>v_j(W)$ for some bundle $W\neq X$ in $X^*$.
\end{itemize}
To prove this, let agent $i$ re-divide two most valuable bundles among the three bundles of $X^*$ other than $X$. Note that these are also two most valuable bundles of $X^*$ for her. Let $W$ be the bundle that is neither $X$ nor re-divided. Consider a most valuable bundle of agent $j$ in the new partition, which she accepts. If it is one of the two new bundles, then we allocate it to agent $j$, the other new bundle to agent $i$, $X$ to agent $k$, and $W$ to agent~$1$. If it is $W$, then we undo the re-division, and allocate $W$ to agent $j$ and $X$ to agent $k$. Among the two bundles that agent $i$ had re-divided, we allocate a more valuable one for her to agent $i$ and the other one to agent~$1$. In both cases we obtain an EPMMS allocation, a contradiction. Hence $X$ is the unique most valuable bundle of agent $j$ in the new partition, which implies $(\star)$.

We claim that for some $i\in\{2,3,4\}$, a least valuable bundle of $X^*$ for agent $i$ is rejected by both of the other two agents in $\{2,3,4\}$. Suppose that this is not the case, and choose a least valuable bundle for each of the three agents. By $(\star)$, each of these bundles is accepted by both of the other two agents. If we have chosen the same bundle $X$ for two of the agents, say $i$ and $j$, then the third agent $k$ accepts $X$. However, $(\star)$ then implies that $v_j(X)>v_j(W)$ for some bundle $W$ of $X^*$, contradicting the fact that $X$ is a least valuable bundle for agent $j$. Hence, the three chosen bundles are different. We allocate the bundle chosen for agent~$2$ to agent~$3$, the bundle chosen for agent~$3$ to agent~$4$, the bundle chosen for agent~$4$ to agent~$2$, and the remaining bundle to agent~$1$. Every agent accepts her bundle, a contradiction.

Let $i$ be an agent as in the claim, and let $X$ be the corresponding least valuable bundle. If agent $i$ re-divides the other three bundles, then we obtain an arranged partition for $(1,i,j,k)$, where $j$ and $k$ are the other two agents in $\{2,3,4\}$.

\paragraph{Step 2. Obtaining a new arranged partition.}
Let $(X,Y_1,Y_2,Y_3)$ be any partition that is arranged for some ordering $(a,b,c,d)$. We derive several properties of it.

First, agents $c$ and $d$ have the same unique most valuable bundle, which is one of $Y_1,Y_2,Y_3$. Indeed, both agents reject $X$, so all of their most valuable bundles are among $Y_1,Y_2,Y_3$. If we could choose different most valuable bundles for $c$ and $d$, we would allocate these to the two agents, the remaining bundle among $Y_1,Y_2,Y_3$ to agent $b$, and $X$ to agent $a$, which yields an EPMMS allocation, a contradiction. Assume without loss of generality that the common most valuable bundle is $Y_1$.

Second, each of the agents $c$ and $d$ values $X$ more than $Y_2$ and $Y_3$. Suppose for contradiction that this is not the case. By symmetry, we may assume that $v_c(Y_2)\ge v_c(X)$ and $v_c(Y_2)\ge v_c(Y_3)$. Then $Y_1$ and $Y_2$ are two most valuable bundles for agent $c$, and we let her re-divide them. Agent $d$ rejects $X$, so her most valuable bundle in the new partition is either one of the two new bundles or $Y_3$. In the former case, we allocate this bundle to agent $d$, the other new bundle to agent $c$, $Y_3$ to agent $b$, and $X$ to agent $a$. In the latter case, we undo the re-division, and allocate $Y_3$ to agent $d$, $Y_1$ to agent $c$, $Y_2$ to agent $b$, and $X$ to agent $a$. Both cases yield an EPMMS allocation, a contradiction.

Third, agents $a$, $c$, and $d$ all reject $Y_2$ and $Y_3$. If agent $c$ accepts $Y_2$, then we can allocate $Y_2$ to agent $c$, $Y_1$ to agent $d$, $Y_3$ to agent $b$, and $X$ to agent $a$, a contradiction. The other cases for agents $c$ and $d$ are analogous. Suppose now that agent $a$ accepts one of these two bundles, say $Y_2$. By the first two properties, $Y_1$ and $X$ are the two most valuable bundles for agent $c$, and we let her re-divide them. Since agent $d$ rejects $Y_2$ and $Y_3$, her most valuable bundle is one of the two new bundles. We allocate this bundle to agent $d$, the other new bundle to agent $c$, $Y_2$ to agent $a$, and $Y_3$ to agent $b$, a contradiction.

We are now ready to construct another arranged partition. Assume without loss of generality that $v_c(Y_3)\le v_c(Y_2)$, so $Y_3$ is a least valuable bundle for agent $c$. Let agent $c$ re-divide the other three bundles $X,Y_1,Y_2$. Agent $b$ accepts $Y_3$, agent $c$ accepts the three new bundles, and agents $a$ and $d$ reject $Y_3$. Hence, the resulting partition is arranged for $(b,c,a,d)$, with $Y_3$ in the role of $X$. By the second property, $v_d(Y_3)<v_d(X)$.

\paragraph{Step 3. Conclusion.}
By Step 1, an arranged partition exists. We can apply Step 2 to it, and then again to the resulting partition, and so on. Agent $d$ remains in the same position throughout, and her value for the first bundle of the arranged partition strictly decreases each time. Since there are only finitely many bundles, this is impossible.
\end{proof}

The proof does not bound the number of re-divisions by a polynomial, and a re-division itself requires computing a leximin partition. We therefore do not obtain an efficient algorithm. For five or more agents, the argument in Step~2 no longer determines how the agents rank the bundles, since more than two agents may compete for the same bundle.

\section{Further Exact Results}\label{sec:special}

In this section, we identify further classes of instances that admit an EPMMS allocation, for any number of agents. We consider instances with few types of agents, with few goods, and with two values for each agent, and then turn to chores. As in \cref{sec:four}, we let $\alpha=1$, so an agent accepts a bundle if it is $1$-feasible for her.

\subsection{Two Types of Agents and One Additional Agent}\label{sec:types}

Two agents have the same \emph{type} if they have the same valuation. \citet{FeldmanEtAl2026} established the existence of EPMMS allocations both for two types and for three agents. We show that the two results have a common generalization. Note that for two types of agents, neither PMMS nor MMS can always be satisfied \citep{Aziz2026,FeigeSapirTauber2021}. EFX allocations are known to exist for up to three types \citep{Mahara2024,HVEtAl2025}. Moreover, our allocation also satisfies their \emph{IMMP} condition, which requires that each agent receives her MMS or a bundle that is $1$-satisfactory toward the bundle of every other agent in the actual allocation. Which of the two guarantees holds may differ across agents.

\begin{theorem}\label{thm:types}
Every instance with additive valuations in which all agents except for at most one are of at most two types admits an allocation that is both EPMMS and IMMP. The same is true even if we only require agents of the same type to agree on the ranking of all bundles, with ties allowed.
\end{theorem}

We first show how to accommodate the additional agent. As in Algorithm~1 of \citet{HosseiniEtAl2026}, we let her choose a bundle after an agent of the second type has re-divided some of the bundles. Unlike in their algorithm, if she chooses an unchanged bundle, then we undo the re-division and repeat it with one fewer bundle, similarly to the algorithm of \citet{FeldmanEtAl2026} for three agents. This ensures that every agent in the first group receives a bundle from the original partition.

\begin{lemma}\label[lemma]{lem:groups}
Suppose that the agents can be divided into a group $N_1$, a nonempty group $N_2$ of agents of the same type, and one additional agent $i$, and that there is a partition $X$ of $M$ into $n$ bundles such that every agent in $N_1$ accepts every bundle in $X$. Then there exists an EPMMS allocation in which the agents in $N_1$ receive parts of $X$, those in $N_2$ satisfy PMMS in the actual allocation, and $i$ receives her MMS.
\end{lemma}

\begin{proof}
Let $k=|N_2|$, and sort the bundles in $X$ in nonincreasing order of their value to the agents in $N_2$. Let $X'$ be the partition that results from $X$ if an agent in $N_2$ re-divides the first $k+1$ bundles. By \cref{lem:redivide}, all agents in $N_2$ accept the $k+1$ new bundles. Consider a most valuable bundle $C$ for agent $i$ in $X'$, which she accepts by the same lemma.

If $C$ is one of the new bundles, then we allocate $C$ to agent $i$, the other $k$ new bundles to the agents in $N_2$, and the $n-k-1$ unchanged bundles to the agents in $N_1$. If $C$ is one of the unchanged bundles, then we instead start from $X$ and let an agent in $N_2$ re-divide only the first $k$ bundles. The bundle $C$ is unchanged in this case as well. We allocate $C$ to agent $i$, the $k$ new bundles to the agents in $N_2$, and the other $n-k-1$ unchanged bundles to the agents in $N_1$. In both cases, each agent in $N_1$ accepts her original part. Each agent in $N_2$ receives one of the bundles that resulted from the last re-division, and the proof of \cref{lem:redivide} shows that such a bundle is $1$-satisfactory toward every other bundle in the allocation. Agent $i$ accepts $C$ in both cases, since this only depends on the bundle itself. Moreover, as $C$ is a most valuable bundle for her in a partition of $M$ into $n$ bundles, we have $v_i(C)\ge v_i(M)/n\ge\mu_i(n,M)$.
\end{proof}

\begin{proof}[Proof of \cref{thm:types}]
The statement is trivial for $n=1$. If $n\ge2$, then we can divide the agents into two groups $N_1$ and $N_2$ of agents of the same type and one additional agent, where $N_2$ is nonempty and $N_1$ may be empty. Let $X$ be a leximin partition of $M$ into $n$ bundles according to the valuation of the agents in $N_1$, or an arbitrary partition if $N_1$ is empty. By \cref{lem:redivide}, every agent in $N_1$ accepts every bundle in $X$, so \cref{lem:groups} applies. Since every bundle in $X$ is worth at least the MMS to the agents in $N_1$, the resulting allocation is also IMMP.

For the second statement, observe that $v_i(A)\ge\mu_i(k,S)$ holds if and only if every partition of $S$ into $k$ parts contains a part that is worth at most $v_i(A)$ to agent $i$. Hence, whether an agent accepts a bundle, receives her MMS, or satisfies PMMS only depends on how she compares bundles, so we can use the valuation of one agent for all agents of the same type. Note that for this argument, it would not be sufficient if the agents only agreed on the ranking of individual goods. For example, two agents with values $5,3,1$ and $5,4,3$ for three goods rank the goods in the same way, but only the first one prefers the first good to the other two goods together.
\end{proof}

\subsection{Few Goods}\label{sec:surplus}

We now consider instances in which the number of goods is not much larger than the number of agents. If $m\le n$, then any allocation that gives each agent at most one good is EPMMS. We therefore study how many additional goods can be allowed. An MMS allocation always exists if $m\le n+5$ \citep{FeigeSapirTauber2021}, and also if $m=n+6$ and $n\ne3$ \citep{Hummel2023}, but there is an instance with three agents and nine goods that does not admit one \citep{FeigeSapirTauber2021}. For PMMS, the case $m=n+6$ is already problematic for every $n\ge3$ \citep{Golz2026,WuHouDong2026}. In contrast, EPMMS allocations exist in all instances of this size.

\begin{theorem}\label{thm:fewgoods}
Every instance with additive valuations and $m\le n+6$ goods admits an EPMMS allocation. More generally, if an EPMMS allocation exists for all instances with additive valuations and at most $r$ agents, where $r\ge3$, then one exists for all such instances with $m\le n+r+2$ goods. For fixed $r$, such an allocation can be computed in polynomial time.
\end{theorem}

A difficulty in allocating bundles one at a time is that an agent may accept a bundle in the smaller instance even though she rejected it in the original one. This can happen even if she rejected all of the bundles allocated so far \citep{FeldmanEtAl2026}, in contrast to epistemic EFX \citep{AkramiRathi2025}. \citet{FeldmanNissan2026} circumvented this problem for leximin partitions at the cost of an approximation factor. We instead identify a condition on the allocated bundles under which the problem does not occur for any factor, including $\alpha=1$.

\paragraph{Removing rejected bundles.}
Fix an agent with valuation $v$. Call a bundle \emph{rigid} for her if all its bipartitions with both parts of positive value yield the same unordered pair of values. For example, every pair of goods is rigid. More precisely, a bundle is rigid if and only if it contains at most two goods of positive value, or exactly three such goods and these have equal value. Indeed, for three positive values $x\le y\le z$, the smaller values in the three bipartitions are $x$, $y$, and $\min\{z,x+y\}$, which coincide only if $x=y=z$. If there are at least four goods of positive value, then the less valuable side is worth more if we put the two least valuable of these goods together on one side than if we put only the least valuable one there.

\begin{theorem}\label{thm:rigid}
Let $\alpha\in(0,1]$. Suppose that we remove $k<n$ disjoint bundles that are rigid for agent $i$ and not $\alpha$-feasible for her, along with $k$ other agents. If a bundle is $\alpha$-feasible for agent $i$ in the resulting smaller instance, then it is also $\alpha$-feasible for her in the original instance. Moreover, it suffices to add the removed bundles as further parts to any partition that shows the $\alpha$-feasibility in the smaller instance.
\end{theorem}

\begin{proof}
We first compare two bundles $A,B$ for $v=v_i$. Suppose that $B$ is rigid and $A$ is not $\alpha$-satisfactory toward $B$. By \cref{lem:cut}, we have $v(B)>v(A)$, and some bipartition of $A$ has both parts worth strictly less than the respective parts of a bipartition of $B$. The latter parts have positive value. Hence, for \emph{every} bipartition $(B_1,B_2)$ of $B$ we can find a bipartition $(A_1,A_2)$ of $A$ with $v(A_j)\le v(B_j)$ for $j=1,2$. If $B_1$ and $B_2$ both have positive value, then this follows from the fact that $B$ is rigid. Otherwise, one of them is worth $v(B)>v(A)$, and we put all of $A$ on this side.

Consequently, if $A$ is $\alpha$-satisfactory toward some third bundle $C$, then so is $B$. Indeed, if $B$ is not $\alpha$-satisfactory toward $C$, then there are partitions of $B$ and $C$ as in \cref{lem:cut}(ii). If we replace the two parts of $B$ by the corresponding parts of $A$, then the right-hand sides of the inequalities do not increase. Hence, $A$ is not $\alpha$-satisfactory toward $C$ either.

Now, let $A$ be a bundle that is $\alpha$-feasible in the smaller instance, and consider the partition of $M\setminus A$ into the $n-k-1$ parts that show this and the $k$ removed bundles. Suppose for contradiction that $A$ is not $\alpha$-satisfactory toward some removed bundle, and choose a most valuable such bundle $B$. By the preceding argument, $B$ is $\alpha$-satisfactory toward each of the $n-k-1$ parts, and also toward $A$ since $v(B)>v(A)$. As $B$ is not $\alpha$-feasible, there must be another removed bundle $B'$ toward which $B$ is not $\alpha$-satisfactory. Then, $v(B')>v(B)$ by \cref{lem:cut}(iii), and $A$ is not $\alpha$-satisfactory toward $B'$ either. This contradicts the choice of $B$.
\end{proof}

In particular, we can allocate disjoint pairs to agents who accept them as long as each remaining agent rejects all of these pairs. We will use this with $\alpha=1$. (See \cref{lem:rank} in \cref{app:rank} for a condition that applies to larger bundles as well.)

\begin{theorem}\label{thm:nosingle}
Every instance with additive valuations and $m\le2n+1$ goods in which no agent accepts a singleton admits an EPMMS allocation.
\end{theorem}

\begin{proof}
If $M$ is empty, the result is immediate. Otherwise, by \cref{lem:dominance}, no agent accepts the empty bundle either. We proceed in stages. We maintain the following property: when $t$ agents remain, there are at most $2t+1$ remaining goods, every allocated bundle is a pair that is accepted by its recipient, and every remaining agent rejects all allocated bundles. This holds at the beginning.

At each stage, an arbitrary remaining agent partitions the remaining goods into a leximin partition $X$ with $t$ bundles. By \cref{lem:cut,lem:leximin}, every bundle in $X$ is $1$-feasible for her in the instance with the remaining goods and agents, so by \cref{thm:rigid}, she accepts every bundle in the original instance. Hence, every bundle in $X$ contains at least two goods. Since there are at most $2t+1$ goods, all bundles in $X$ are pairs, except for at most one bundle with three goods. We apply \cref{lem:matching}, where $\hat B$ is the bundle with three goods if there is one, and an arbitrary pair otherwise. If all bundles are allocated, then we are done. Otherwise, only pairs are allocated, and all remaining agents reject them. Since we allocate two goods to each agent who receives a bundle, the number of remaining goods is still at most twice the number of remaining agents plus one.
\end{proof}

The proof needs the condition on singletons, because when we allocate a singleton, the number of goods decreases by one, whereas the bound $2n+1$ decreases by two. The difference $m-n$, however, stays the same.

\begin{proof}[Proof of \cref{thm:fewgoods}]
We prove the general statement by induction on $n$. For $n\le r$, the assertion holds by assumption. If $n\ge r+1$, then $m\le n+r+2\le2n+1$. If no agent accepts a singleton, then \cref{thm:nosingle} applies. Otherwise, we allocate a singleton to an agent who accepts it. The remaining instance has $n-1$ agents and $m-1\le(n-1)+r+2$ goods, so the statement follows from the induction hypothesis and \cref{lem:reduction}. By \cref{thm:four,thm:types}, an EPMMS allocation exists for at most four agents, so taking $r=4$ yields the first assertion.

To compute such an allocation, we may assume that the instance has an identical ranking by \cref{lem:ordered}(i). If $m\le n$, then it suffices to give each agent at most one good. Otherwise, let $c=m-n\le r+2$. As long as the number $t$ of remaining agents is larger than $c$, we allocate the best remaining good to an arbitrary remaining agent. She accepts this singleton in the instance with the remaining goods and agents. Indeed, the other $t+c-1\le2(t-1)$ goods can be divided into $t-1$ parts of size at most two, and if we divide such a part and the allocated good into two bundles, then one of the bundles contains at most one good, which is worth at most as much as the allocated good. At the end, there are at most $c$ agents and $2c$ goods. By the first part of the theorem, this instance admits an EPMMS allocation, and since its size is bounded for fixed $r$, we can find one by exhaustive search. Applying \cref{lem:reduction} repeatedly yields an EPMMS allocation of the entire instance. For $r=4$, the search only involves at most six agents and twelve goods.
\end{proof}

\paragraph{Many agents.}
If the number of agents is sufficiently large, then any fixed number of additional goods can be accommodated, even without assuming that EPMMS allocations exist for smaller numbers of agents. As in the argument of \citet{Hummel2023} for MMS, it is sufficient to consider the last $2c$ goods, and we look for a partition of these goods that is chosen by many agents. By \cref{lem:groups}, two of the agents that we consider at the end may disagree with the others.

\begin{theorem}\label{thm:manyagents}
Let $c\ge3$ be an integer and let $S(2c,c)$ denote the number of partitions of $2c$ goods into $c$ nonempty, unlabeled parts. If $m\le n+c$ and $n\ge\max\{c,(c-3)S(2c,c)+1\}$, then an EPMMS allocation exists and can be computed in polynomial time for fixed $c$.
\end{theorem}

\begin{proof}
By \cref{lem:ordered}(i), we may assume that the instance has an identical ranking, and by adding goods of value $0$, that $m=n+c$. For each agent, we choose a leximin partition of the last $2c$ goods into $c$ bundles in which all bundles are nonempty. Such a partition exists, since moving a good from a bundle with at least two goods to an empty bundle does not make the sorted list of values worse.

Since $n>(c-3)S(2c,c)$, at least $c-2$ agents choose the same partition $X$ up to the order of the bundles. Let $N'$ consist of $c-2$ of these agents and two arbitrary other agents. We allocate the first $n-c$ goods one by one to the agents outside $N'$. As in the proof of \cref{thm:fewgoods}, each of these agents accepts her good in the instance with the remaining goods and agents. Consider now the instance with the last $2c$ goods and the agents in $N'$. By \cref{lem:redivide}, each of the $c-2$ agents who chose $X$ accepts every bundle in $X$ in this instance. Hence, we can apply \cref{lem:groups}, where $N_1$ consists of these agents and $N_2$ of one of the other two agents, and obtain an EPMMS allocation for this instance. By \cref{lem:reduction}, this yields an EPMMS allocation of the entire instance. For fixed $c$, the number of partitions of $2c$ goods and the size of the last instance are bounded, so all steps can be carried out in polynomial time.
\end{proof}

\subsection{Two Values for Each Agent}\label{sec:twovalues}

We next allow any number of types, but assume that each agent $i$ assigns one of two values $a_i\ge b_i\ge0$ to each good. Such valuations are called \emph{personalized bivalued}. Both the values and the set of goods worth the higher value may differ across agents.

For such valuations, we can guarantee a notion that is stronger than EPMMS. \emph{Groupwise maximin share fairness} (GMMS) requires each agent to receive her maximin share within every group of agents containing her, with respect to the goods allocated to the group \citep{BarmanEtAl2018GMMS}. In the epistemic version, an agent may rearrange the other goods, but she must use the same arrangement for all groups \citep{FeldmanEtAl2026}. Formally, $A$ is \emph{EGMMS-feasible} for $i$ if there is a partition $(C_1,\ldots,C_{n-1})$ of $M\setminus A$ such that
\[
 v_i(A)\ge\mu_i\Bigl(1+|J|,\, A\cup\bigcup_{j\in J} C_j\Bigr)
 \quad\text{for every }J\subseteq[n-1].
\]
An allocation is \emph{EGMMS} if each agent receives such a bundle. Taking $|J|=1$ and $J=[n-1]$ gives EPMMS and MMS, respectively.

If the two values are the same for all agents, then MMS allocations always exist \citep{Feige2022}, and \citet[Definition~5.1 and Theorem~2]{FeldmanEtAl2026} strengthened this result to EGMMS. For personalized values with integer ratios, \citet{EbadianPetersShah2022} obtained MMS and \citet{ByrkaMalinkaPonitka2026} obtained PMMS. Finally, \citet[Theorems~1 and~2]{Zhang2026} established the existence of MMS allocations for arbitrary ratios, for goods as well as chores. We obtain a common strengthening of the results on EGMMS and MMS for goods.

\begin{theorem}\label{thm:twovalues}
Every instance with personalized bivalued valuations admits an EGMMS allocation. Moreover, such an allocation and a corresponding partition for each agent can be computed in polynomial time.
\end{theorem}

We follow \citet{Zhang2026} in choosing the numbers of goods to request before assigning the goods, in using convex functions for this purpose, and in bounding the number of requests for high goods by a weighted constraint, as in Lemma~5.2 of that paper. While Zhang considers $n$ possible choices of these numbers simultaneously, a single choice is sufficient for our proof. The main difficulty here is that for EGMMS, knowing the value of a bundle does not tell us how to partition its complement. We show that an agent accepts the bundles in her leximin partition as well as the bundles in between, and that a suitable partition of the complement can be specified in each case.

First, every part of an agent's leximin partition is EGMMS-feasible using the other parts \citep{BarmanEtAl2018GMMS}. Indeed, if some of the parts could be repartitioned into the same number of bundles that are all worth more than one of these parts, then this would contradict \cref{lem:leximin}. Moreover, \cref{lem:dominance} holds for EGMMS-feasibility as well. To see this, we can use the same partition of $M\setminus A'$ as in the proof in \cref{app:ordered}. The argument there, applied to a partition of the union of $A'$ and $k-1$ of the new parts into $k$ bundles, shows that the maximin share increases by at most $v_i(A')-v_i(A)$.

For one agent, call the goods of the larger value \emph{high} and the others \emph{low}. If all values are equal, we regard all goods as low.

\begin{lemma}\label[lemma]{lem:between}
Let $v$ be the valuation of an agent with two values, and let $B$ and $D$ be two distinct parts of a leximin partition $X$ of $M$ into $n$ bundles according to $v$. Let $A$ be a bundle such that the number of high goods in $A$ is between those in $B$ and $D$, and the same holds for the number of low goods. If $v(A)\ge\min\{v(B),v(D)\}$, then $A$ is EGMMS-feasible for this agent.
\end{lemma}

\begin{proof}
Whether $A$ is EGMMS-feasible only depends on its numbers of high and low goods, so we may assume that $A\subseteq B\cup D$. We show that we can use the partition that results from $X$ if we replace $B$ and $D$ by $A$ and $C=(B\cup D)\setminus A$. Consider any $k$ parts of this partition that include $A$. If they include $C$, then their union is also the union of $k$ parts of $X$ that include $B$ and $D$. By \cref{lem:leximin}, its maximin share with respect to $k$ bundles is at most $\min\{v(B),v(D)\}\le v(A)$.

Otherwise, let $S$ be the union of the $k-1$ selected parts other than $A$. Suppose for contradiction that $A\cup S$ can be partitioned into $T_1,\ldots,T_k$, all worth more than $v(A)$. If $v(A)<\max\{v(B),v(D)\}$, then $C$ is worth more than $\min\{v(B),v(D)\}$. Hence, replacing $B$, $D$, and the $k-1$ parts that form $S$ by $C,T_1,\ldots,T_k$ contradicts \cref{lem:leximin}.

It remains to consider $v(A)\ge\max\{v(B),v(D)\}$. Suppose first that one of the parts $B$ and $D$ contains at least as many goods of both kinds as $A$. By adding goods to $T_1$ and permuting goods of equal value, we obtain a partition of the union of this part and $S$ into $k$ bundles that are all worth more than $v(A)$, and therefore more than this part. This contradicts \cref{lem:leximin}.

Otherwise, each of $B$ and $D$ contains fewer goods of one kind than $A$. Since the numbers of goods in $A$ are between those in $B$ and $D$, one of these parts, say $B$, contains fewer high goods and at least as many low goods, and $D$ contains fewer low goods and at least as many high goods. Suppose that $A$ contains $x$ more high goods than $B$ and $y$ more low goods than $D$. The bundle $T_1$ contains at least $x$ high goods or at least $y$ low goods, since otherwise it would be worth at most $v(A)$. In the first case, we can turn $A$ into a bundle with the same numbers of high and low goods as $B$ by replacing $x$ high goods by a certain number of low goods. We perform the same replacement in $T_1$ instead. The resulting bundle is worth $v(T_1)-v(A)+v(B)>v(B)$. The other bundles $T_2,\dots,T_k$ are also worth more than $v(A)\ge v(B)$, and together, the $k$ bundles now contain as many high and low goods as $B\cup S$. Hence, $B\cup S$ can be partitioned into $k$ bundles that are all worth more than $v(B)$, which contradicts \cref{lem:leximin}. The second case is analogous, with $D$ instead of $B$.
\end{proof}

\begin{proof}[Proof of \cref{thm:twovalues}]
The cases $n=1$ and $m=0$ are immediate. We first assume that all values are positive.

\paragraph{Choosing the requests.}
For each agent $i$, let $H_i$ be the number of her high goods, and let $X_i$ be a leximin partition of $M$ into $n$ bundles according to $v_i$. We represent each bundle in $X_i$ by the point $(x,y)$, where $x$ is the number of high goods and $y$ is the number of all goods in the bundle. Consider the convex hull of these $n$ points, and let $f_i(x)$ be the smallest $y$ such that $(x,y)$ belongs to the convex hull. The average of the $n$ points is $(H_i/n,m/n)$, so $f_i(H_i/n)\le m/n$. The function $f_i$ is piecewise linear, and its breakpoints correspond to bundles in $X_i$. Let $[L_i,U_i]$ be an interval that contains $H_i/n$ such that $f_i$ is linear on $[L_i,U_i]$, and $(L_i,f_i(L_i))$ and $(U_i,f_i(U_i))$ correspond to bundles in $X_i$, possibly the same bundle. We claim that for every integer $h\in[L_i,U_i]$, every bundle with at least $h$ high goods and at least $\lceil f_i(h)\rceil$ goods in total is EGMMS-feasible for $i$. By the groupwise version of \cref{lem:dominance}, it suffices to consider a bundle with exactly $h$ high goods and $\lceil f_i(h)\rceil$ goods in total. If $h\in\{L_i,U_i\}$, then the claim follows from the leximin property. Otherwise, the number $f_i(h)-h$ is a weighted average of the numbers of low goods in the two bundles corresponding to $L_i$ and $U_i$, with the same weights as for the high goods. Rounding it up yields an integer between these two numbers, and the value of the bundle is at least the weighted average of the values of the two bundles. Hence, the claim follows from \cref{lem:between}.

Our goal is to choose an integer $h_i\in[L_i,U_i]$ for each agent $i$. To this end, consider the linear program
\[
\text{minimize}\ \sum_{i\in N}f_i(x_i)\quad\text{subject to}\quad L_i\le x_i\le U_i\ \text{ for all }i\in N,\quad \sum_{i\,:\,H_i>0}\frac{x_i}{H_i}\le1.
\]
Setting $x_i=H_i/n$ for all $i$ is feasible and shows that the optimal value is at most $m$. Let $(x_1,\dots,x_n)$ be an optimal solution that is a vertex of the feasible region. There is at most one agent $i$ with $L_i<x_i<U_i$, since otherwise we could increase one of two such variables and decrease the other one, or vice versa, without violating the last constraint. All other $x_i$ and $f_i(x_i)$ are integers. We obtain $h_i$ from $x_i$ by rounding the one possible non-integer variable up or down, in the direction in which $f_i$ does not increase. We claim that
\begin{equation}\label{eq:twohall}
\sum_{i\in N}\lceil f_i(h_i)\rceil\le m,\quad\text{and}\quad \sum_{i\,:\,H_i\le H}h_i\le H\quad\text{for every integer }H\ge0.
\end{equation}
The first inequality holds because $\sum_{i\in N}f_i(h_i)\le m$ and at most one of the summands is not an integer. For the second one, we have $\sum_{i:H_i\le H}x_i\le H\cdot\sum_{i:0<H_i\le H}x_i/H_i\le H$, where we use that $x_i=0$ if $H_i=0$. Since $H$ is an integer and at most one variable is rounded, the inequality still holds after rounding.

\paragraph{Assigning the goods.}
It remains to find disjoint bundles such that the bundle of each agent $i$ contains at least $h_i$ of her high goods and $\lceil f_i(h_i)\rceil$ goods in total. Then, we can distribute all other goods arbitrarily by the groupwise version of \cref{lem:dominance}, and the resulting allocation is EGMMS because each agent receives an EGMMS-feasible bundle by our first claim. For each agent $i$, we create $h_i$ requests for one of her high goods and $\lceil f_i(h_i)\rceil-h_i\ge0$ requests for an arbitrary good. By Hall's theorem, all requests can be satisfied by different goods if every nonempty set of requests can be satisfied by at least as many goods as there are requests in the set. This is true if the set contains a request for an arbitrary good, since there are at most $m$ requests by \eqref{eq:twohall}. Otherwise, let $H$ be the largest value of $H_i$ among the agents $i$ with a request in the set. At least $H$ goods satisfy some request in the set, and by \eqref{eq:twohall}, the set contains at most $H$ requests.

\paragraph{Zero values.}
If $a_i>b_i=0$, then we change $b_i$ to $a_i/(m+1)$. All low goods together are then worth less than $a_i$, so if a bundle is worth more than another one with respect to the original valuation, then this is also the case with respect to the new one. Hence, if some $k$ parts could be repartitioned into $k$ bundles that are all worth more than $A_i$ originally, then this would also be true for the new valuation. It follows that the partition that we obtain for the new valuation also works for the original one. Finally, an agent with $a_i=0$ is satisfied with every bundle, so we may change her valuation arbitrarily.

\paragraph{Running time.}
We can compute a leximin partition for each agent by dynamic programming. Since a set of goods is described by its numbers of high and low goods, it suffices to consider each $k\in[n]$ and each pair of such numbers. We try all possibilities for one of the $k$ bundles, and use a leximin partition of the other goods into $k-1$ bundles. The convex hulls, an optimal vertex of the linear program, and the assignment of the goods can also be found in polynomial time. Finally, the proofs of \cref{lem:between,lem:dominance} show how to obtain a partition of $M\setminus A_i$ for each agent $i$.
\end{proof}

The allocation that we construct also satisfies \emph{epistemic EFX} (EEFX), even if we require that the envy of an agent disappears when a good of value $0$ is removed. Indeed, suppose first that all values are positive. If $v_i(C\setminus\{g\})>v_i(A_i)$ for some part $C$ in the partition of agent $i$ and some good $g\in C$, then $A_i\cup\{g\}$ and $C\setminus\{g\}$ are both worth more than $v_i(A_i)$, which contradicts EPMMS. If an agent has value $0$ for some goods, then such a strict inequality would also hold after we have changed her valuation as above, so we obtain the same contradiction. Note that for general additive valuations, EPMMS only implies the version of EEFX in which goods of positive value are removed.

\paragraph{Relation to PMMS and MMS.}
PMMS concerns groups of two agents, and MMS concerns the group of all agents. \citet[Proposition~B.1]{FeldmanEtAl2026} showed that the two notions together do not imply EGMMS for additive valuations, and left open the question for bivalued valuations. We show that the implication does not hold there either, even when the two values are the same for all agents.

\begin{proposition}\label[proposition]{prop:separation}
There is an instance with four agents who all have values $3$ and $5$, and an allocation in this instance that is both PMMS and MMS, but not EGMMS. In fact, if we multiply the maximin shares in the definition of EGMMS by a factor, then the largest factor for which this allocation satisfies the resulting condition is $15/16$.
\end{proposition}

\begin{proof}
From the perspective of agent~$1$, there are six high goods and eleven low goods. We write $(x,y)$ for a bundle that contains $x$ high goods and $y$ low goods for her, and consider an allocation in which agents $1,2,3,4$ receive the bundles $(3,0)$, $(3,1)$, $(0,5)$, and $(0,5)$, respectively. Each of the agents $2,3,4$ assigns value $5$ to her own goods and value $3$ to all other goods. Hence, she is envy-free, so in every group of agents that contains her, her bundle is worth at least the average value of the bundles, and therefore at least her maximin share. Agent~$1$ receives a value of $15$, which equals her MMS since the total value is $63$ and all values are integers. The bundles $(0,5)$ are also worth $15$ to her, so her bundle is $1$-satisfactory toward them. Finally, consider a partition of the union of the bundles $(3,0)$ and $(3,1)$ into two parts. Either one of the parts contains at most two high goods and is worth at most $13$, or each part contains three high goods and one of them is worth $15$. Thus, the maximin share is at most $15$, and the allocation is PMMS.

We now determine which partitions of the goods outside her bundle into three parts satisfy all pairwise comparisons of agent~$1$. If a part contains $0$, $1$, $2$, or $3$ high goods, then it can contain at most $5$, $3$, $2$, or $1$ low goods, respectively. Indeed, with one more low good, the union of this part and her bundle could be divided into two bundles worth at least $16$ each, as shown in the following table.
\[
\begin{array}{c|cccc}
\text{Part}&(0,6)&(1,4)&(2,3)&(3,2)\\ \hline
\text{First bundle}&(2,2)&(2,2)&(3,1)&(3,1)\\
\text{Second bundle}&(1,4)&(2,2)&(2,2)&(3,1)
\end{array}
\]
The three parts together contain three high goods. Hence, the numbers of high goods in the three parts are $3,0,0$, or $2,1,0$, or $1,1,1$, and the parts contain at most $11$, $10$, or $9$ low goods in total, respectively. Since there are eleven low goods, only the first case is possible, and the parts are $(3,1)$, $(0,5)$, and $(0,5)$, as in the actual allocation. However, the union of her bundle and the parts $(3,1)$ and $(0,5)$ can be divided into three bundles $(2,2)$, each of which is worth $16$. Therefore, the allocation is not EGMMS.

It remains to determine the factor. With the partition from the actual allocation, agent~$1$ attains a factor of at most $15/16$ by the previous paragraph. The same is true for every partition that violates a pairwise comparison, since the corresponding maximin share is an integer larger than $15$. Conversely, with the partition from the actual allocation, the maximin share for every group of three agents containing agent~$1$ is at most $16$, since the total value of the group is at most $48$. For all other groups, her bundle is worth at least her maximin share. This proves the claimed factor.
\end{proof}

\subsection{Chores}\label{sec:chores}

Consider now a set $M$ of $m$ chores, with a nonnegative additive cost $c_i$ for each agent $i$. Let $\nu_i(k,S)$ denote the smallest possible value of the largest cost of a bundle for agent $i$ when $S$ is divided into $k$ bundles. In the definitions of EPMMS and EGMMS we replace $v_i(A_i)\ge\mu_i(k,S)$ by $c_i(A_i)\le\nu_i(k,S)$.

\citet[Lemma~1]{BeiEtAl2026} showed that the existence of PMMS allocations for chores can be reduced to that for goods. In their construction, each chore becomes a good, where a lower cost leads to a higher value, and additional goods ensure that all agents receive the same number of goods. We show that this construction also works in the epistemic setting. This is not immediate, because the parts in an agent's own partition are not allocated to anyone, and could therefore have different sizes.

\begin{theorem}\label{thm:chores}
For every instance with chores and additive costs, we can construct in polynomial time an instance with goods, additive valuations, and the same agents such that an EPMMS allocation exists for one if and only if it exists for the other. The same equivalence holds for EGMMS.
\end{theorem}

\begin{proof}
The empty instance and the case of one agent are immediate. Otherwise, we use the construction of \citet{BeiEtAl2026}. Let $L=1+\max_i c_i(M)$. We turn each chore $g$ into a good of value $L-c_i(g)$ to agent $i$, and add $(n-1)m$ dummy goods worth $L$ each. For every agent, any bundle with more goods is worth more than any bundle with fewer goods.

Consider a union $S$ of $k$ bundles of size $m$ each, and let $S'$ be the corresponding set of chores. We call a partition of $S$ into $k$ bundles \emph{balanced} if each bundle has size $m$. Any other partition of $S$ into $k$ bundles contains a bundle of size at most $m-1$, which is worth less than every bundle in a balanced partition. Moreover, every partition of $S'$ into $k$ bundles can be completed to a balanced partition of $S$ using the dummy goods in $S$, since there are at most $m$ chores in total. Hence,
\begin{equation}\label{eq:chores}
 \mu_i(k,S)=mL-\nu_i(k,S').
\end{equation}
Suppose first that we are given an EPMMS (or EGMMS) allocation of the chores. We add dummy goods to the bundles so that every bundle has size $m$. For each agent, we also distribute the dummy goods outside her bundle over the $n-1$ parts in her partition so that each of them has size $m$. By \eqref{eq:chores}, the resulting allocation of the goods is EPMMS (or EGMMS, respectively).

Conversely, suppose that we are given such an allocation $(A_1,\dots,A_n)$ of the goods together with a partition for each agent. For each agent $i$, no part in her partition has size at least $|A_i|+2$, since otherwise its union with $A_i$ could be divided into two bundles with more goods than $A_i$, a contradiction. Hence, $nm\le |A_i|+(n-1)(|A_i|+1)$, so $|A_i|\ge m$. As this holds for every agent and there are $nm$ goods, we have $|A_i|=m$ for every agent $i$.

We claim that the corresponding allocation of the chores satisfies the desired condition. If the chores in $A_i$ have a total cost of $0$ for agent $i$, then any partition of the other chores into $n-1$ parts works. Otherwise, $A_i$ contains a good that corresponds to a chore with positive cost. If some part in the partition of agent $i$ contains $m+1$ goods, then one of them is a dummy good, and exchanging these two goods yields two bundles that are both worth more than $A_i$: one of them has the same size as $A_i$ and a larger value, and the other one contains $m+1$ goods. This is a contradiction, so all $n-1$ parts have size $m$. The claim now follows from \eqref{eq:chores}.
\end{proof}

Agents with identical costs have identical valuations in this construction. Hence, \cref{thm:four,thm:types} give the following consequence.

\begin{corollary}\label[corollary]{cor:chores}
Every instance with chores and additive costs that has at most four agents, or in which all agents except for at most one are of at most two types, admits an EPMMS allocation.
\end{corollary}

In contrast, EFX and PMMS cannot always be satisfied for chores, even when there are four agents of two types \citep{HeTao2026,BeiEtAl2026}.

We remark that the reduction does not preserve approximations, because the term $mL$ in \eqref{eq:chores} is large compared to the costs.

\section{Overview for Any Number of Agents}\label{sec:overview}

We now turn our attention to arbitrary instances. In this section, we explain the ideas behind our result informally. The formal proof is given in \cref{sec:main}.

\subsection{The Lone-Divider Approach}\label{sec:divider}

We first describe the lone-divider approach in the form used by \citet{AkramiRathi2025} and \citet{FeldmanNissan2026}. The approach proceeds in stages. At the beginning of a stage, some bundles have already been allocated, and $t$ agents remain. One remaining agent, called the \emph{divider}, partitions the remaining goods into $t$ bundles, all of which she accepts. By \cref{lem:matching}, we can then allocate some of these bundles to agents who accept them in such a way that all other agents reject the allocated bundles, and proceed to the next stage. Hence, at every stage, \emph{each remaining agent rejects every allocated bundle}. The approach yields an $\alpha$-EPMMS allocation provided that a remaining agent can always find a partition into bundles that she accepts. For $\alpha\leq2(\sqrt2-1)$, this is easy to see.

Suppose that the divider $i$ uses a leximin partition $X$ of the remaining goods. We examine under what condition she accepts all bundles in $X$. By \cref{lem:cut,lem:leximin}, each bundle in $X$ is even $1$-satisfactory toward every other bundle in $X$. The only possible difficulty therefore comes from the allocated bundles. Suppose that some bundle in $X$ is not $\alpha$-satisfactory toward some allocated bundle. Let $Z$ be a most valuable allocated bundle for agent $i$, and let $a_0$ be the smallest value of a bundle in $X$. By \cref{lem:cut}(iii), we have $v_i(Z)>q\,a_0$. We know that agent $i$ rejects $Z$, so $Z$ must in turn not be $\alpha$-satisfactory toward some other bundle. This cannot be an allocated bundle, since none of them is worth more than $Z$. Hence it is a bundle $C$ in $X$, and
\begin{equation}\label{eq:twosteps}
v_i(C)>q\,v_i(Z)>q^2a_0.
\end{equation}
On the other hand, removing any good of positive value from $C$ leaves a value of at most $a_0$. Otherwise, moving this good to the least valuable bundle of $X$ would contradict \cref{lem:leximin}. Since $C$ contains at least two goods of positive value, removing the less valuable of two such goods shows that $v_i(C)\le2a_0$. This contradicts \eqref{eq:twosteps} if $q^2\ge2$, i.e., $\alpha\le2(\sqrt2-1)$, and we recover the result of \citet{FeldmanNissan2026}. They also gave an example in which for any larger $\alpha$, a remaining agent may no longer have a partition into bundles that she accepts \citep[Theorem~3.2]{FeldmanNissan2026}. Going beyond this factor therefore requires us to choose the allocated bundles more carefully.

For larger $\alpha$, the argument shows what a problematic bundle looks like. If $C$ contains $k$ goods of positive value, then summing up the inequalities for the removal of each good yields $v_i(C)\le\frac{k}{k-1}a_0$. For $\alpha=0.904$, we have $q^2\approx1.470$, so \eqref{eq:twosteps} leaves only the cases $k=2$ and $k=3$. Moreover, removing a good from $C$ leaves a value of at most $a_0$, so each positive good in $C$ is worth more than $(q^2-1)a_0\approx0.470a_0$. Hence, the only difficulty is caused by two or three large goods in the same bundle.

\paragraph{Why values are not sufficient.}
For MMS, the value of a bundle determines whether it is satisfactory. Suppose that for each agent we would like to specify a threshold such that every bundle worth at least the threshold is $\alpha$-feasible for her and all thresholds can be met simultaneously. For any fixed $\alpha>2/3$, this is impossible even for identical valuations. Suppose that there are $n$ goods of value $2(n-1)$ and $2n$ goods of value $1$. The total value is $2n^2$, so in any allocation meeting the thresholds, at least one agent has a threshold of at most $2n$. However, consider the bundle $A$ that contains all $2n$ goods of value $1$. In every partition of the other goods into $n-1$ sets, some set contains at least two goods of value $2(n-1)$. We can divide $A$ and these two goods into two parts of value $3n-2$ each, so $A$ is not $\alpha$-feasible for any $\alpha>\frac{2n}{3n-2}$, and this bound approaches $2/3$ as $n$ grows. Hence, we have to take into account which goods a bundle contains.

\subsection{Choosing Which Bundles to Allocate}

The following example shows that such difficulties can be the result of an unfortunate choice at an earlier stage.

\begin{example}\label[example]{ex:separate}
Let $n=3$ and $m=7$. Agent~$1$ has values $4,2,2,1,1,1,1$ for the goods $g_1,\dots,g_7$, and agents~$2$ and~$3$ both have values $15,15,15,7,7,4,3$. Let $\alpha>0.84$. If agent~$1$ is the divider, one of her leximin partitions is $(\{g_1\},\{g_2,g_3\},\{g_4,g_5,g_6,g_7\})$, where every bundle has value $4$.

Agents~$2$ and $3$ reject the bundle $\{g_4,g_5,g_6,g_7\}$, which is worth $21$ to them. Indeed, in any partition of the other three goods into two sets, one set contains two of these goods. Together with the bundle, this set can be divided into two parts that are worth at least $15+7+3=25$ each, and $21<\alpha\cdot25$. Suppose that the bundle is allocated to agent~$1$. Then agents~$2$ and $3$ have to share the goods $g_1,g_2,g_3$, so one of them receives at most one good. However, they also reject every bundle with one good. To see this, consider the bundle $\{g_1\}$ of value $15$ and any partition of the other six goods into two sets. We claim that one of the two sets, together with $g_1$, can be divided into two parts that are worth at least $18$ each. The claim suffices since $15<\alpha\cdot18$. If each set contains one good of value $15$, then one of them additionally contains goods worth at least $11$, and therefore at least two such goods, which we can assign to different parts. If one set contains both goods of value $15$ along with another good, we can form the parts $\{15,15\}$ and $\{15,w\}$ for some $w\ge3$. Finally, if the sets have values $\{15,15\}$ and $\{7,7,4,3\}$, then we use the parts $\{15,3\}$ and $\{7,7,4\}$. By \cref{lem:dominance}, this rules out every singleton and the empty bundle. Hence, no $\alpha$-EPMMS allocation can be reached after this first choice.
\end{example}

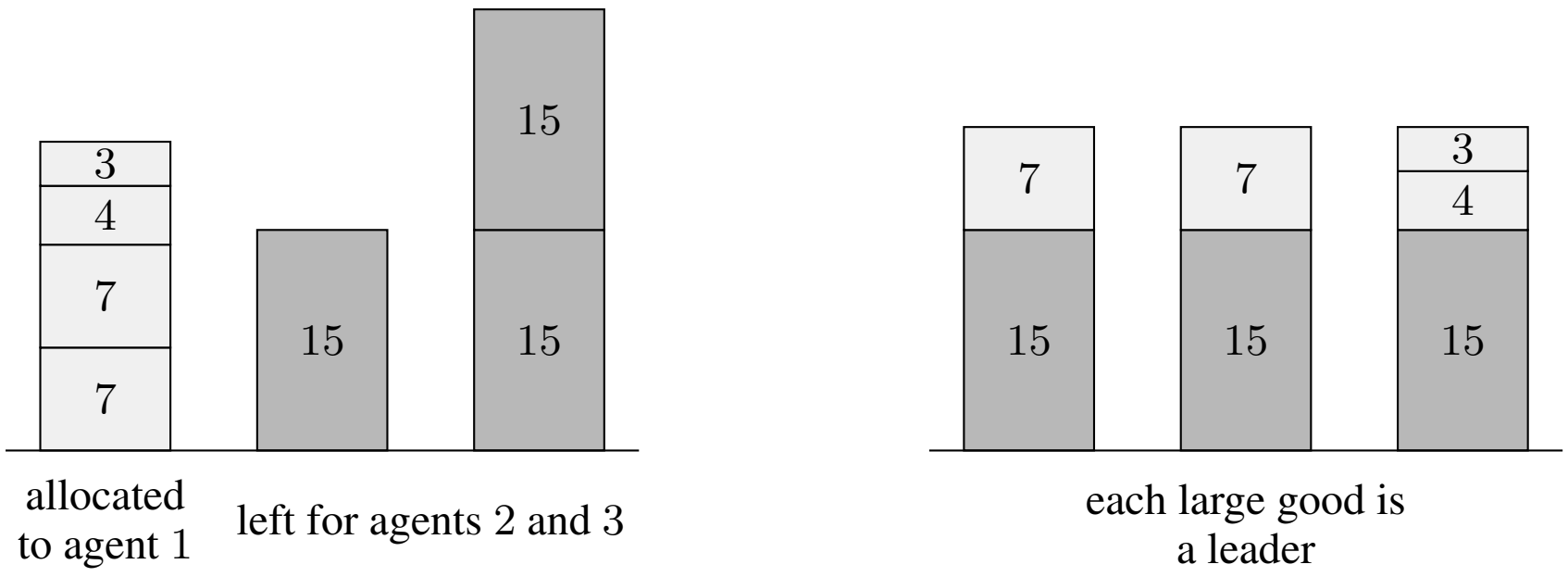
\begin{figure}[t]
\centering
\begin{tikzpicture}[x=0.62cm,y=0.105cm,every node/.style={font=\footnotesize}]
\tikzset{big/.style={draw,fill=black!28},small/.style={draw,fill=black!6}}
\begin{scope}
\draw[small] (0,0) rectangle node{$7$} (1.5,7); \draw[small] (0,7) rectangle node{$7$} (1.5,14); \draw[small] (0,14) rectangle node{$4$} (1.5,18); \draw[small] (0,18) rectangle node{$3$} (1.5,21);
\draw[big] (2.5,0) rectangle node{$15$} (4,15); \draw[big] (5,0) rectangle node{$15$} (6.5,15); \draw[big] (5,15) rectangle node{$15$} (6.5,30);
\draw (-0.4,0)--(6.9,0);
\node[align=center] at (0.75,-5) {allocated\\[-1pt] to agent $1$}; \node[align=center] at (4.5,-5) {left for agents $2$ and $3$};
\end{scope}
\begin{scope}[xshift=6.6cm]
\foreach \x in {0,2.5,5} {\draw[big] (\x,0) rectangle node{$15$} (\x+1.5,15);}
\draw[small] (0,15) rectangle node{$7$} (1.5,22); \draw[small] (2.5,15) rectangle node{$7$} (4,22); \draw[small] (5,15) rectangle node{$4$} (6.5,19); \draw[small] (5,19) rectangle node{$3$} (6.5,22);
\draw (-0.4,0)--(6.9,0);
\node[align=center] at (3.25,-5) {each large good is\\[-1pt] a leader};
\end{scope}
\end{tikzpicture}
\caption{The instance in \cref{ex:separate} from the point of view of agents $2$ and $3$. On the left, once the four small goods are allocated together, one of the two agents receives at most a single large good, which she rejects. On the right, each large good leads a different bundle.}
\label{fig:separate}
\end{figure}

In \cref{ex:separate}, the bundle $\{g_4,g_5,g_6,g_7\}$ should not have been allocated at the first stage, because it leaves too many large goods for the remaining agents. More generally, it is undesirable to allocate a bundle without any large good, since the large goods then accumulate. We therefore use the following rule. We call the most valuable good in a bundle its \emph{leader}. Since we may assume that all agents rank the goods in the same order, the leader does not depend on the agent. At each stage with $t$ remaining agents, we consider all families of $t$ disjoint bundles such that each bundle is accepted by at least one of these agents, and choose a family whose leaders are as good as possible, giving first priority to the second worst leader. We leave the bundle with the worst leader unallocated unless the entire family can be allocated. For example, the bundles on the right-hand side of \cref{fig:separate} are all accepted by agent~$2$, and their leaders $g_1,g_2,g_3$ are the best possible ones. The bundles of the family do not have to be accepted by the same agent, and some goods may be left over.

The following example shows that we cannot require the leaders to always be the $n$ best goods.

\begin{example}\label[example]{ex:topn}
Consider two agents who both have values $3,3,2,2,2$. The partition into $\{3,3\}$ and $\{2,2,2\}$ shows that the maximin share for all goods is $6$. If the two goods of value $3$ are placed in different bundles, then the values of the two bundles are odd numbers with sum $12$, so one of the agents receives a value of at most $5$. Hence, no factor better than $5/6$ can be guaranteed if the $n$ best goods are always placed in different bundles.
\end{example}

\subsection{Improving an Earlier Choice}\label{sec:lookback}

We now explain why this rule works. Suppose that at some stage, no family of the required form exists. Let $i$ be any remaining agent. She rejects all allocated bundles, and every partition of the remaining goods contains a bundle that she rejects. Our goal is to show that at some earlier stage, the chosen family was not the best one. Since agent $i$ was already present at that stage, we are allowed to use bundles that she accepts in order to improve the family. We proceed in three steps.
\begin{itemize}
\item \emph{Taking back bundles.} Some allocated bundles may have a leader of low value to agent $i$. We take these bundles back one by one, in increasing order of their leaders, and consider partitions of all goods that are then available. Since we take back the bundle with the worst leader first, the rule for choosing the family still implies that agent $i$ does not accept all bundles of such a partition, provided that at most one of the bundles has a leader that is no better than the last one that was taken back. We need this exception in order to add the bundle that has just been taken back to the previous partition without rearranging the other goods. We verify in \cref{app:structure} that all other parts of the previous partition still have a sufficiently good leader. At the end, the leaders of all bundles that are still allocated have a reasonably large value (\cref{lem:structure}).
\item \emph{Counting large goods.} We consider a leximin partition of the available goods for agent $i$. Let us give a good one or two points depending on its value. We show that every bundle in the partition has at least two points, and that every bundle that causes agent $i$ to reject an allocated bundle has at least three. On the other hand, consider the stage at which a certain bundle $F$ with at most one point was allocated. Nearly all goods with points were still unallocated at that stage, and the number of bundles chosen at that stage is limited. Hence, some chosen bundle contained at least three points, i.e., two or three large goods, while $F$ contained at most one.
\item \emph{Improving the choice.} We move one large good from this bundle to $F$, and complete the rest of the bundle with small goods of $F$. If agent $i$ accepts the resulting bundle, then the chosen family is improved. To show that she accepts it, we have to distribute all other goods over $n-1$ sets that are not too valuable. This can be a problem only when one of the goods that we use belongs to a pair in her partition, and the other good in the pair is very large. In this case, we use the pair itself as one of the new bundles, and continue with the good that it displaces. This leads to sequences of bundles in which each bundle passes a good on to the next one. A second counting argument shows that at least one of these sequences ends with an improvement.
\end{itemize}

\section{Any Number of Agents}\label{sec:main}

In this section, we prove our main result.

\begin{theorem}\label{thm:main}
Every instance with additive valuations admits a $0.904$-EPMMS allocation.
\end{theorem}

Throughout the section, let $\alpha=0.904$, and define
\[
\varepsilon=\frac1\alpha-1=\frac{12}{113},\quad q=1+2\varepsilon=\frac{137}{113},\quad\text{and}\quad \gamma=q^2-1=\frac{6000}{12769}.
\]
Thus, $\varepsilon\approx0.1062$, $q\approx1.2124$, and $\gamma\approx0.4699$. Note that $q=\frac2\alpha-1$, as in \cref{sec:preliminaries}. As explained in \cref{sec:overview}, we shall pay particular attention to goods worth at least $\gamma$. For orientation, \cref{tab:numbers} lists the approximate values of some expressions that occur repeatedly. While most of the inequalities leave some room, the factor cannot be increased substantially without changing the argument. For example, the last case in the proof of \cref{lem:few} requires that $2\gamma+\frac52\varepsilon\gamma>2(1-\gamma)$, which no longer holds for $\alpha=0.905$. We do not claim, however, that $0.904$ is the limit of our approach.

\begin{table}[t]
\centering
\begin{tabular}{@{}cccccccccc@{}}
\toprule
$q^2$ & $q^2/2$ & $2\gamma$ & $1-\gamma$ & $\varepsilon q$ & $\gamma+\varepsilon q$ & $2\gamma+\varepsilon q$ & $1-\varepsilon q$ & $q-1+\varepsilon q$ & $q-\gamma$\\
\midrule
$1.4699$ & $0.7349$ & $0.9398$ & $0.5301$ & $0.1287$ & $0.5986$ & $1.0685$ & $0.8713$ & $0.3411$ & $0.7425$\\
\bottomrule
\end{tabular}
\caption{Approximate values of expressions that are used in \cref{sec:main}.}
\label{tab:numbers}
\end{table}

Before we go on to the formal proof, we sketch its structure. In \cref{sec:choice}, we specify how a family of bundles is chosen at each stage, and consider a stage at which no suitable family exists. In \cref{sec:takeback}, we take back some of the allocated bundles until a remaining agent $i$ has a partition of the available goods with convenient properties (\cref{lem:points,lem:structure}). \cref{sec:propose,sec:earlier} provide the two tools that we use to find an improvement of an earlier choice: the former describes how we show that agent $i$ accepts a certain bundle, and the latter how we find large goods in the family chosen at an earlier stage. The main consequence is \cref{lem:pair}, which states that if agent $i$'s partition contains a bundle with two very valuable goods, then each allocated bundle must also contain valuable goods. In \cref{sec:few}, we use this lemma to show that the most valuable allocated bundle $B$ contains only one large good (\cref{lem:few}). Finally, in \cref{sec:B,sec:onepoint,sec:sequences}, we improve the family that was chosen when $B$ was allocated, which yields the desired contradiction. \cref{tab:terms} summarizes the terms that will be introduced along the way.

\begin{table}[t]
\centering
\small
\begin{tabular}{@{}llp{0.63\linewidth}@{}}
\toprule
Term & Section & Meaning\\
\midrule
Family & \ref{sec:choice} & $t$ disjoint bundles, each accepted by one of the $t$ remaining agents\\
Fixed bundle & \ref{sec:takeback} & allocated bundle that has not been taken back\\
Available good & \ref{sec:takeback} & good that does not belong to a fixed bundle\\
Part & \ref{sec:takeback} & bundle in agent $i$'s partition $X$ of the available goods\\
Marked good & \ref{sec:takeback} & good that is better than the leaders of all bundles taken back\\
Current bundle & \ref{sec:propose} & part or fixed bundle\\
Other bundles at $F$ & \ref{sec:earlier} & bundles in the family chosen when $F$ was allocated, except for $F$ itself and the fixed bundles in this family that come before $F$\\
Harmful part & \ref{sec:few} & part because of which agent $i$ rejects $B$, the most valuable fixed bundle\\
Divisible bundle & \ref{sec:few} & fixed bundle with one point that can be split into two sets worth at most $2\gamma$ and $\gamma$, respectively\\
Heavy pair & \ref{sec:B} & part with two goods that are each worth more than $\gamma+\varepsilon q$, and more than $1.5529$ together\\
Bound good & \ref{sec:B} & good worth at least $\gamma$ but less than $0.68$ that forms a part together with one good worth at least $0.68$\\
\bottomrule
\end{tabular}
\caption{Terms used in the proof of \cref{thm:main}.}
\label{tab:terms}
\end{table}

Suppose for contradiction that the theorem does not hold, and consider an instance without an $\alpha$-EPMMS allocation in which the number of agents $n$ is as small as possible. We have $n\ge2$, since a single agent can receive all goods. By \cref{lem:ordered}, we may assume that all agents rank the goods in the same order, all values are positive, and no agent assigns the same value to two different bundles. There are more than $n$ goods, since otherwise we could give each agent at most one good. By the minimality of $n$ and \cref{lem:reduction}, every agent rejects every bundle with a single good. By \cref{lem:dominance}, every agent also rejects the empty bundle.

We say that a good is \emph{better} than another one if it comes earlier in the common ranking. The best good in a bundle is called the \emph{leader} of the bundle, and the second-best good is called its \emph{second good}.

\subsection{Choosing the Bundles}\label{sec:choice}

We allocate bundles in stages. Consider a stage with $t$ remaining agents. A \emph{family} consists of $t$ disjoint nonempty bundles of unallocated goods such that each bundle is accepted by at least one remaining agent. The same agent may accept several of the bundles, and some unallocated goods may not belong to any of them. By the assumptions above, each bundle in a family contains at least two goods. If a family exists, we choose one according to the following priorities, in this order.
\begin{enumerate}[label=\textup{(P\arabic*)},leftmargin=3em]
\item If $t\ge2$, the second worst leader is as good as possible. Subject to this, the list of leaders from worst to best is lexicographically best.
\item The total number of goods in the family is as small as possible. Subject to this, when we compare the sets of goods in two families, we consider the best good that belongs to exactly one of the two sets, and prefer the set that contains this good.
\item The sorted list of second goods from worst to best is lexicographically best.
\item If the bundles are listed from the worst leader to the best leader, then the resulting list of second goods is lexicographically best.
\end{enumerate}

The purpose of (P1) is to distribute the large goods over different bundles. We give priority to the second worst leader because the bundle with the worst leader will not be allocated, and because this allows for one exception when we compare the family with other partitions later on. By (P2), we do not use more goods than necessary. The last two priorities are only relevant for replacements that change neither the leaders nor the set of goods: (P3) applies if some second good improves, and (P4) if two bundles exchange their second goods.

We then apply \cref{lem:matching} to the remaining agents and the chosen family, where $\hat B$ is the bundle with the worst leader. If all bundles in the family can be allocated, then every agent receives a bundle that she accepts, and by \cref{lem:dominance} we can add the leftover goods to an arbitrary bundle and obtain an $\alpha$-EPMMS allocation. Since we assumed that this is impossible, only some of the bundles are allocated, the bundle with the worst leader is not one of them, and we proceed to the next stage. As a consequence, we eventually reach a stage in which at least one agent remains, but no family exists. We call this the \emph{final stage}. At every stage, each remaining agent rejects every allocated bundle.

The following lemma summarizes how we will use the priorities.

\begin{lemma}\label[lemma]{lem:exchange}
Consider the family chosen at some stage.
\begin{enumerate}[label=\textup{(\roman*)},leftmargin=2em]
\item Every unallocated good that does not belong to the family is worse than every good in the family.
\item Suppose that we replace some bundles in the family by the same number of disjoint bundles that only contain goods from the replaced bundles and are each accepted by some remaining agent. Suppose also that when the leaders of the replaced bundles and the leaders of the new bundles are sorted, each new leader is at least as good as the corresponding old one. Then the leaders are unchanged, the new bundles contain all the replaced goods, and the sorted list of second goods cannot improve lexicographically. Moreover, it cannot be the case that the new bundles have the same second goods as the replaced ones, and the only change in the assignment of second goods to leaders is that two leaders have exchanged their second goods, where the worse one of these leaders has received the better second good.
\end{enumerate}
\end{lemma}

\begin{proof}
For (i), if an unallocated good $g$ outside the family is better than a good $g'$ in the family, then we replace $g'$ by $g$. By \cref{lem:dominance}, the new bundle is still accepted. No leader becomes worse, the number of goods does not change, and the new set of goods is preferred in (P2), a contradiction. For (ii), the condition on the leaders carries over from the replaced bundles to the entire family. If some leader improves, then the new family is preferred in (P1). Otherwise, it is preferred in (P2) if it contains fewer goods. If it contains the same number of goods, then the set of goods is unchanged, and the assertions about second goods follow from (P3) and (P4).
\end{proof}

For the rest of the proof, we fix an agent $i$ who remains at the final stage. All values refer to her valuation, and we use the same symbol for a good or a bundle and its value to agent $i$. We write $+$ and $-$ for adding goods to a bundle and removing goods from it. For example, for a bundle $A$ and a good $g\in A$, the expression $A-g$ stands for the bundle $A\setminus\{g\}$ as well as for its value.

\subsection{Taking Back Bundles}\label{sec:takeback}

For the purpose of the analysis, we now take back some of the allocated bundles, in increasing order of the values of their leaders. At any point, the bundles that are still allocated are called \emph{fixed}, and the goods that do not belong to a fixed bundle are called \emph{available}. We consider partitions of the available goods into bundles that we call \emph{parts} in order to distinguish them from the fixed bundles. The number of parts is always chosen so that the parts and the fixed bundles together form a partition of $M$ into $n$ bundles. A good is \emph{marked} if it is better than the leaders of all bundles that have been taken back. In particular, all goods are marked at the beginning. We call a partition of the available goods into this number of parts \emph{valid} if at most one part does not contain a marked good.

\begin{lemma}\label[lemma]{lem:valid}
In every valid partition, agent $i$ rejects at least one part.
\end{lemma}

\begin{proof}
Suppose that agent $i$ accepts all parts of a valid partition. Since she rejects the empty bundle, all parts are nonempty. If no bundle has been taken back, then the parts form a family at the final stage, a contradiction. Otherwise, consider the earliest stage at which a bundle $D$ that has been taken back was allocated, and let $t$ be the number of remaining agents at the beginning of this stage. The bundles that were allocated before this stage are all fixed, and there are $n-t$ of them. Hence, the parts together with the bundles that were allocated at this stage or later and are still fixed form $t$ disjoint bundles of goods that were unallocated at the beginning of this stage. Each of them is accepted by an agent who was present, namely, by agent $i$ or by its recipient. They therefore form a family for this stage, so $t\ge2$ as the family chosen at this stage was not allocated entirely.

Let $g$ be the best leader of a bundle that has been taken back. All fixed bundles have a leader better than $g$, and so do all parts except at most one. Hence, the second worst leader of the new family is better than $g$. On the other hand, the family that was chosen at this stage contained $D$ and another bundle with a leader worse than that of $D$, because the bundle with the worst leader was not allocated. Its second worst leader is therefore not better than $g$. This contradicts (P1).
\end{proof}

We will consider leximin partitions among all valid partitions. In all situations that we consider, there exists a valid partition in which all parts are nonempty. If no bundle has been taken back, then we can use the bundles in the previously chosen family that were not allocated, and add all leftover goods to one of them. If the first stage is already the final one, then we can use any partition into $n$ nonempty bundles. Afterwards, whenever we take back a bundle, we can add it to the previous partition as a new part. We show in \cref{app:structure} that the resulting partition is valid, even though the set of marked goods changes. Let $X$ be a leximin valid partition with smallest value $a$. For every part $V$ in $X$ with at least two goods, removing its least valuable good leaves a value of at most $a$. Otherwise, we could move this good to a part of value $a$, which keeps the partition valid because $V$ retains its leader, and contradicts \cref{lem:leximin}. Therefore,
\begin{equation}\label{eq:remove}
\text{every proper subset of a part in $X$ is worth at most }a.
\end{equation}

Next, we formalize the idea of counting large goods. The scaling in the following lemma will be chosen so that the most valuable fixed bundle is worth $q$. If agent $i$ rejects this bundle, then by \cref{lem:cut}(iii), some part must be worth more than $q\cdot q=q^2$.

\begin{lemma}\label[lemma]{lem:points}
Let $X$ be a leximin valid partition with smallest value $a<1$, and suppose that all available goods worth at least $\gamma$ are marked. Let $C$ be a part in $X$ that contains at least two goods and is worth more than $q^2$, let $z$ be its least valuable good, and let $y=C-z$. Then $C$ consists of two or three goods that are each worth more than $\gamma$, and $q^2/2<y\le a$. Moreover, every part in $X$ has at least one of the following properties.
\begin{enumerate}[label=\textup{(\alph*)},leftmargin=2em]
\item its leader is worth at least $y$,
\item it contains two goods worth at least $z$, or
\item it contains three goods worth more than $\gamma$.
\end{enumerate}
If $z\ge1-\gamma$, then $C$ consists of two goods, and every part in $X$ has property (a) or (b).
\end{lemma}

\begin{proof}
By \eqref{eq:remove}, we have $y\le a<1$, and each good in $C$ is worth at least $C-a>q^2-1=\gamma$. In particular, all goods in $C$ are marked. Since $3\gamma>1$, it also follows from \eqref{eq:remove} that $C$ contains at most three goods. As $z$ is the least valuable good, $y\ge z$ and therefore $y>q^2/2$.

Let $V$ be a part that has neither property (a) nor property (b). Then $V\ne C$. Let $\ell$ be the leader of $V$ and let $R=V-\ell$. Hence, $\ell<y$, and every good in $R$ is worth less than $z$. We first show that $R\ge z$. Otherwise, we could replace $V$ and $C$ by $y+R$ and $\ell+z$. Both of these are worth more than $V=\ell+R$, which is less than $C=y+z$, and both contain a marked good from $C$. This contradicts \cref{lem:leximin}. In particular, $R$ contains at least two goods.

Let $j$ be the least valuable good in $V$, and suppose for contradiction that $j\le\gamma$. Since $y+z>q^2$ and $y>2-q^2\approx0.530$, we have $R-j\ge R/2\geq z/2>(q^2-y)/2>1-y$. We claim that there is a set $T\subseteq R-j$ with $1-y<T<z$. If some good in $R-j$ is worth more than $1-y$, then we can let $T$ consist of this good. Otherwise, we add goods of $R-j$ one by one until the value exceeds $1-y$. The resulting value is at most $2(1-y)<q^2-y<z$. Now, $V-T\ge y$, since otherwise we could replace $V$ and $C$ by $y+T$ and $(V-T)+z$, which are both worth more than $V$. It follows that $V\ge y+T>1$, so $V$ is not a least valuable part. Let $X_0$ be a least valuable part, and replace $C$, $V$, and $X_0$ by $y+T$, $z+(V-T-j)$, and $X_0+j$. The first bundle is worth more than $1$, the second one is worth at least $z+y-j>q^2-\gamma=1$, and the third one is worth more than $a$. The first two bundles contain a marked good. If $X_0$ does not contain a marked good, then it is the only such part in $X$. Hence, the new partition is valid, which contradicts \cref{lem:leximin}. We conclude that $j>\gamma$, so $V$ has property (c).

Finally, let $z\ge1-\gamma$. If $C$ had three goods, then $y\ge2z\ge2(1-\gamma)>1$, a contradiction. Suppose that a part $V$ has neither property (a) nor property (b). By the first part of the proof, $V$ contains three goods $g,g',g''$ worth more than $\gamma$, so $V>1$. If we replace $C$, $V$, and a least valuable part $X_0$ by $y+g$, $z+g'$, and $X_0+(V-g-g')$, then all three values are larger than $a$, and the new partition is valid for the same reason as before, a contradiction.
\end{proof}

In the situation of \cref{lem:points}, we use the \emph{thresholds} $(y,z)$ if $z\ge1-\gamma$, and $(2\gamma,\gamma)$ otherwise. A good receives two points if it is worth at least the first threshold, one point if it is worth less than the first but at least the second threshold, and no points otherwise. If $z<1-\gamma$, then $y>q^2-(1-\gamma)=2\gamma$. Hence, \cref{lem:points} implies that in both cases,
\begin{equation}\label{eq:points}
\text{every part in $X$ has at least two points, and $C$ has at least three points.}
\end{equation}

The next lemma describes the partition that we will use for the remainder of the proof.

\begin{lemma}\label[lemma]{lem:structure}
It is possible to take back a (possibly empty) set of bundles such that at least one bundle remains fixed, and if we scale the valuation of agent $i$ so that the most valuable fixed bundle is worth $q$, then every leximin valid partition $X$ satisfies the following.
\begin{enumerate}[label=\textup{(\roman*)},leftmargin=2em]
\item The smallest value $a$ of a part is less than $1$, and every good is worth at most $1$.
\item All available goods worth at least $\gamma$ are marked, and every part contains a marked good. The leader of every fixed bundle is worth at least $\min\{\gamma a,0.428\}$.
\item The goods in two parts cannot be repartitioned into two bundles that are both worth more than the less valuable one of the two parts.
\item There is a part that contains at least two goods and is worth more than $q^2$.
\end{enumerate}
\end{lemma}

We prove \cref{lem:structure} in \cref{app:structure}. The idea is to take back the bundle with the least valuable leader as long as this leader is worth less than $\min\{\gamma a,0.428\}$, and to show by induction that all properties except for the last sentence of (ii) are maintained. The main step is to show that the smallest value of a part remains below $1$ after rescaling. If this is not the case, then the goods of the bundle that has just been taken back must be spread over the parts in such a way that each part is quite valuable. We show that we can remove these goods again and redistribute the remaining ones so that the original partition was not leximin.

From now on, we fix a set of bundles that have been taken back, a scaling, and a leximin valid partition $X$ as in \cref{lem:structure}. Let $X_0$ be a least valuable part in $X$, so $X_0=a<1$. By (ii), each bundle that has been taken back has a leader worth less than $\gamma$, since its leader is available and unmarked.

\subsection{Proposing a Bundle}\label{sec:propose}

In the remainder of the proof, we repeatedly show that agent $i$ accepts certain bundles. We now describe how we do this. We call the parts in $X$ and the fixed bundles the \emph{current bundles}. They form a partition of $M$ into $n$ bundles. For two bundles $A$ and $C$, which may have goods in common, we say that $C$ is \emph{safe} for $A$ if there do not exist partitions $(A_1,A_2)$ of $A$ and $(C_1,C_2)$ of $C$ such that
\begin{equation}\label{eq:unsafe}
C_1>A_1+\varepsilon A\quad\text{and}\quad C_2>A_2+\varepsilon A.
\end{equation}
If $C$ is not safe for $A$, we consider such partitions, and say that $C_1$ is \emph{opposite} $A_1$ and $C_2$ is \emph{opposite} $A_2$. Two goods in $A$ are \emph{separated} if one of them belongs to $A_1$ and the other one to $A_2$. By \cref{lem:cut}(ii), agent $i$ accepts $A$ if the goods outside $A$ can be partitioned into $n-1$ sets that are all safe for $A$. The definition immediately implies the following.
\begin{enumerate}[label=\textup{(S\arabic*)},leftmargin=3em]
\item If $C\le qA$ or $|C|\le1$, then $C$ is safe for $A$. In particular, all fixed bundles are safe for $A$ if $A\ge1$.
\item If $C$ is safe for $A$, then every subset of $C$ is safe for $A$, and $C$ is safe for every superset of $A$.
\item If a part $C$ in $X$ is not safe for $A$ and $C_1$ is opposite $A_1$, then $A_1+\varepsilon A<1$. Indeed, $C_2$ is nonempty, so $C_1$ is worth less than $1$ by \eqref{eq:remove}. In particular, no subset of $A$ worth at least $1-\varepsilon A$ can lie entirely on one side.
\end{enumerate}

When we \emph{propose} a bundle $A$, we proceed in two steps. First, we show that all current bundles are safe for $A$, even though some of them may contain goods in $A$. Second, we have to reduce the number of sets to $n-1$ and take into account that the goods in $A$ are no longer available. To this end, we remove the goods in $A$ from the current bundles, dissolve one of the bundles, and add its other goods to the remaining sets. By (S2), we only need to check the sets that receive additional goods.

\subsection{Going Back to an Earlier Stage}\label{sec:earlier}

We order the fixed bundles according to the stage at which they were allocated, where bundles that were allocated at the same stage are ordered arbitrarily. Let $F$ be a fixed bundle, and consider the family that was chosen at the stage at which $F$ was allocated. By the \emph{other bundles at $F$}, we mean all bundles in this family except for $F$ itself and the fixed bundles in this family that come before $F$ in our order. The following lemma allows us to transfer information from the current partition to this earlier family.

\begin{lemma}\label[lemma]{lem:count}
Let $F$ be a fixed bundle, and suppose that each good in the parts and in the fixed bundles after $F$ receives a nonnegative integer number of points, where every good with at least one point is worth at least $\gamma$ and is better than the second good of $F$. Then all goods with at least one point belong to the other bundles at $F$. Moreover, if the parts and the fixed bundles after $F$ have more than two points on average, then some other bundle at $F$ has at least three points.
\end{lemma}

\begin{proof}
Let $g$ be a good with at least one point. At the stage at which $F$ was allocated, $g$ was still unallocated. Otherwise it would belong to a bundle that was allocated earlier and has been taken back, but the leaders of such bundles are worth less than $\gamma$. Since $g$ is better than the second good of $F$, \cref{lem:exchange}(i) implies that $g$ belongs to the family chosen at this stage. As $g$ does not belong to $F$ or to a fixed bundle before $F$, it belongs to one of the other bundles at $F$.

For the second claim, let $t$ be the number of remaining agents at the beginning of this stage, so $n-t$ bundles had been allocated before. The number of other bundles at $F$ is $t-1$ minus the number of fixed bundles that were allocated at this stage and come before $F$. The number of parts and fixed bundles after $F$ is $n-1$ minus the number of all fixed bundles before $F$. The latter number is at least as large as the former, since at most $n-t$ fixed bundles were allocated at earlier stages. Hence, the other bundles at $F$ have more than two points on average as well.
\end{proof}

Agent $i$ was present at the stage at which $F$ was allocated. Therefore, if she accepts certain bundles, then we can use them to replace bundles in the family chosen at this stage. Likewise, if we replace a good in $F$ by a better one, then by \cref{lem:dominance} the recipient of $F$ still accepts the resulting bundle.

The next lemma is the main tool for the last part of the proof. It shows that a part that consists of two valuable goods has implications for all fixed bundles.

\begin{lemma}\label[lemma]{lem:pair}
Suppose that some part in $X$ consists of two goods $y>z$ such that at least one of the following holds.
\begin{enumerate}[label=\textup{(\Roman*)},leftmargin=2.5em]
\item $y+z>q^2$ and $z\ge1-\gamma$, or
\item $y>0.79$ and $z>0.59$, and every part in $X$ contains a good worth at least $2\gamma$ or two goods worth at least $\gamma$.
\end{enumerate}
Then every fixed bundle has a leader worth at least $y$ or a second good worth at least $z$.
\end{lemma}

The proof of \cref{lem:pair} can be found in \cref{app:pair}. It is an application of the method that we have just described. If the statement does not hold, then we consider the last fixed bundle $F$ that violates it. By \cref{lem:count}, some other bundle at $F$ contains two valuable goods $h$ and $d$. We use one of them to improve $F$, and propose a bundle that consists of the other one and a good from $F$. If agent $i$ does not accept this bundle, then another part must consist of two goods that are even more valuable than $h$ and $d$, and we can repeat the argument with this part.

\subsection{Bundles with Few Points}\label{sec:few}

Let $B$ be the most valuable fixed bundle, so $B=q$. Agent $i$ rejects $B$, and all other fixed bundles are safe for $B$. Hence, some part in $X$ is not safe for $B$. We call such a part \emph{harmful}. The next lemma describes harmful parts and the bundle $B$.

\begin{lemma}\label[lemma]{lem:harmful}
Every harmful part consists of two goods, one worth more than $2\gamma$ and the other one worth more than $\gamma$ but less than $1-\gamma$, or of three goods that are each worth more than $\gamma$ but less than $1-\gamma$. The leader of $B$ is worth less than $1-\varepsilon q$, and the second good of $B$ is worth less than $\gamma$.
\end{lemma}

\begin{proof}
Let $C$ be a harmful part, and consider partitions of $B$ and $C$ as in \eqref{eq:unsafe}. By (S1), we have $C>q^2$ and $|C|\ge2$, so \cref{lem:points} applies to $C$. Let $z$ and $y=C-z$ be as in the lemma. By (S3), every good in $B$ is worth less than $1-\varepsilon q$.

Suppose that $C$ consists of two goods and $z\ge1-\gamma$. By \eqref{eq:unsafe}, every good in $B$ is worth less than the good in $C$ that it is opposite to, so the leader of $B$ is worth less than $y$. Moreover, any good in $B$ worth at least $z$ must be opposite $y$, and since $2z\ge2(1-\gamma)>1\geq y$, there is at most one such good. Hence, the second good of $B$ is worth less than $z$. This contradicts \cref{lem:pair}(I). Hence, if $C$ consists of two goods, then $\gamma<z<1-\gamma$ and $y>q^2-(1-\gamma)=2\gamma$. If $C$ consists of three goods, then each of them is worth more than $\gamma$, and since any two of them are worth less than $1$ in total, each of them is worth less than $1-\gamma$.

Finally, suppose that $B$ contains two goods worth at least $\gamma$. They are separated by (S3), since $2\gamma+\varepsilon q>1$. Therefore, $C_1$ and $C_2$ are both worth more than $\gamma+\varepsilon q>1-\gamma$. However, one of them consists of a single good worth less than $1-\gamma$, a contradiction.
\end{proof}

For the rest of the proof, we use the thresholds $(2\gamma,\gamma)$, i.e., a good receives two points if it is worth at least $2\gamma$, and one point if it is worth at least $\gamma$ but less than $2\gamma$. By \cref{lem:harmful,eq:points}, every part in $X$ has at least two points, and every harmful part has at least three. In particular, $X_0$ contains a good worth at least $2\gamma$ or two goods worth at least $\gamma$, so $2\gamma\le a<1$. By \cref{lem:structure}(ii), the leader of every fixed bundle is therefore worth at least $\min\{2\gamma^2,0.428\}=0.428$. Moreover, condition (II) of \cref{lem:pair} now only requires that $y>0.79$ and $z>0.59$.

We now consider fixed bundles $F\ne B$ with at most one point. Such a bundle can sometimes be used to show that agent $i$ accepts $B$. Suppose that $F$ has exactly one point. We call $F$ \emph{divisible} if it can be partitioned into a set $F_1$ worth at most $2\gamma$ and a set $F_2$ worth at most $\gamma$. If $C$ is a harmful part, then by \cref{lem:harmful} its least valuable good $z$ is worth less than $1-\gamma$, and $C-z\le1$. Hence, we can replace $C$ and $F$ by $z+F_1$ and $(C-z)+F_2$. These are worth at most $(1-\gamma)+2\gamma=q^2$ and $1+\gamma=q^2$, respectively, so they are both safe for $B$ by (S1). If there were at least as many divisible fixed bundles other than $B$ as harmful parts, we could replace every harmful part in this way, and agent $i$ would accept $B$. Therefore, the number of divisible fixed bundles other than $B$ is smaller than the number of harmful parts.

We now show that all other fixed bundles with at most one point can be ruled out, at least if they were allocated after $B$. We will use the following simple observation.

\begin{lemma}\label[lemma]{lem:rest}
Let $F$ be a fixed bundle whose leader is worth less than $2\gamma$ and whose second good is worth less than $\gamma$. Let $H$ be a set that consists of one good worth at least $2\gamma$, or of two goods worth at least $\gamma$. If $H$ is contained in a current bundle $C$, then $C-H\le1-\gamma$. If moreover $C=X_0$, then $C-H\le1-2\gamma$.
\end{lemma}

\begin{proof}
If $C$ is a fixed bundle, then $C-H\le q-2\gamma<1-\gamma$. The last statement holds because $X_0<1$. Let $C$ be a part. Suppose first that $H$ consists of two goods. If $C\ne H$, then for a good $g\in H$ we have $C-g\le1$ by \eqref{eq:remove}, and so $C-H\le1-\gamma$. Suppose now that $H=\{h\}$. If $C$ consists of $h$ and another good $g$ worth more than $1-\gamma$, then $h+g>q^2$, and both goods are worth at least $1-\gamma$. By \cref{lem:pair}(I), $F$ has a leader worth at least $2\gamma$ or a second good worth at least $1-\gamma$, a contradiction. Suppose that $C$ contains at least three goods. Since $4\gamma>1$, \eqref{eq:remove} implies that $h$ is the leader of $C$. Hence, the least valuable good in $C$ is worth at most half of $C-h$, and removing it leaves a value of at most $1$. Therefore, $C-h\le2(1-h)\le2(1-2\gamma)<1-\gamma$.
\end{proof}

\begin{lemma}\label[lemma]{lem:few}
The bundle $B$ has exactly one point. Moreover, every fixed bundle after $B$ has at least two points, or has exactly one point and is divisible.
\end{lemma}

\begin{proof}
Let $F$ be the last fixed bundle that is $B$, has no points, or has exactly one point and is not divisible. We will show that the last two cases are impossible. Then $F=B$, and $B$ has at least one point. Since $B$ has at most one point by \cref{lem:harmful}, this proves the lemma.

Let $p$ and $r$ be the leader and the second good of $F$. In all cases, $p<2\gamma$ and $r<\gamma$. By the choice of $F$, every fixed bundle after $F$ has at least two points, or is divisible, different from $B$, and has one point. Recall that there are fewer divisible fixed bundles other than $B$ than harmful parts, and that each harmful part has at least three points. Hence, the parts and the fixed bundles after $F$ have more than two points on average. By \cref{lem:count}, some other bundle at $F$ has at least three points. It therefore contains a set $H$ and a good $d\notin H$ worth at least $\gamma$ such that $H=\{h\}$ with $h\ge2\gamma$, or $H=\{b,c\}$ with $b>c>d$, where we choose the first two or the first three goods of the bundle. In both cases, $H\ge2\gamma$. Each of these goods belongs to a part or to a fixed bundle after $F$, since all earlier fixed bundles are disjoint from the other bundles at $F$.

\paragraph{Case 1. $F$ has no points.}
Then $p<\gamma$, and $p\ge0.428$, as this holds for the leader of every fixed bundle. We replace $F$ by $F-p+d$, which is accepted by the recipient of $F$, and replace the other bundle by $A=H+p$. The leader of $F$ improves, and the leader of the other bundle does not change. By \cref{lem:exchange}(ii), it suffices to show that agent $i$ accepts $A$. We have $A\ge2\gamma+0.428>1.36$ and $qA>1.65$.

We first show that all current bundles are safe for $A$. This is clear for fixed bundles. A part with at least three goods is worth at most $3/2$ by \eqref{eq:remove}. If a part consists of two goods, then its value is at most $\max\{q^2,1+(1-\gamma)\}<1.54$, since otherwise \cref{lem:pair}(I) would apply to it and contradict $p,r<\gamma$.

We now remove the goods in $A$ and dissolve $F$, so we have to distribute the goods in $F-p$, whose total value is at most $q-0.428<0.79$. If $H$ is contained in a single current bundle, then by \cref{lem:rest} we can add all goods in $F-p$ to the rest of this bundle, which results in a value of at most $(1-\gamma)+0.79<qA$. Otherwise, $H=\{b,c\}$, and $b$ and $c$ belong to different current bundles. After removing $b$ and $c$, each of these two bundles is worth at most $1$. We add goods in $F-p$ to the first one as long as the added value is at most $0.65$. If some goods are left over, then the added value is more than $0.65-\gamma>0.18$, so the remaining goods are worth less than $0.61$ and can be added to the second bundle. Since $1.65<qA$, the resulting sets are safe for $A$.

\paragraph{Case 2. $F$ has exactly one point and is not divisible.}
Then $\gamma\le p<2\gamma$ and $r<\gamma$. If a subset $S$ of $F-p$ satisfied $F-2\gamma\le S\le\gamma$, then $F-S$ and $S$ would show that $F$ is divisible. Hence, every subset of $F-p$ is worth less than $F-2\gamma$ or more than $\gamma$. Since $F-p>F-2\gamma$, we have $F-p>\gamma$. Add goods in $F-p$ from best to worst until the value is at least $F-2\gamma$, and therefore more than $\gamma$. A single good is not sufficient, because $r<\gamma$. If at least three goods were added, then all of them except for the last one would be worth less than $F-2\gamma\le q-2\gamma<0.273$ in total, and the last one, which is the least valuable, would be worth less than $0.137$. However, $0.273+0.137<\gamma$. Hence, exactly two goods are added. Since $r$ is the better one, and is itself worth less than $F-2\gamma$, we obtain $\frac\gamma2<r<F-2\gamma<0.273$, and therefore $F>2\gamma+r>\frac52\gamma>1.174$.

Both $F$ and the bundle that we are going to propose are worth more than $\frac52\gamma$. For such bundles we will use the following observation: if $A>\frac52\gamma$, and $C$ is a part such that $C_1$ and $C_2$ in \eqref{eq:unsafe} are both worth more than $0.594$, then $C$ consists of two goods. Indeed, $C>qA>1.424$. If $C$ contained at least four goods, then $C\le\frac43$ by \eqref{eq:remove}. If $C$ contained three goods, then each of them would be worth at least $C-1>0.424$, so each of them would be worth less than $1-0.424=0.576$. However, one of $C_1$ and $C_2$ would consist of a single good.

\smallskip
\emph{The leader of $F$.} We claim that $p<0.508$. Suppose that this is not the case. Then $F-p\le q-0.508<\frac32\gamma$, and since $r>\frac\gamma2$, we have $F-p-r<\gamma$. Hence, this subset of $F-p$ is worth less than $F-2\gamma$, so $r>2\gamma-p$. Together with $F>2\gamma+r$, this yields $p>4\gamma-F\ge4\gamma-q>0.667$. Agent $i$ rejects $F$, so some part $C$ is not safe for $F$. Let $F_1$ and $F_2$ be as in \eqref{eq:unsafe}, where $p\in F_1$. If $F_2\le\gamma$, then $F_2<F-2\gamma$ because $F_2$ is a subset of $F-p$. Hence, $F_1>2\gamma$, which contradicts (S3) because $2\gamma+\varepsilon F>2\gamma+\frac52\varepsilon\gamma>1$. Hence, $F_2>\gamma$. Consequently, $C_1>0.667+\frac52\varepsilon\gamma>0.79$ and $C_2>\gamma+\frac52\varepsilon\gamma>0.594$. By the observation above, $C$ consists of two goods. The more valuable one is worth more than $p$, and the other one is worth more than $0.594>r$. This contradicts \cref{lem:pair}(II).

\smallskip
\emph{Improving the family.} We replace $F$ by $F-r+d$, which is accepted by the recipient of $F$, and replace the other bundle by $A=H+r$. We check that this is an improvement in the sense of \cref{lem:exchange}(ii). If $d$ is better than $p$, then the leader of $F$ improves. Otherwise, the leaders remain the same. If not all goods of the two old bundles are used, then the number of goods decreases. Otherwise, if $H=\{b,c\}$, then the second goods $r$ and $c$ are replaced by $d$ and $c$, where $d$ is better than $r$, and if $H=\{h\}$, then the second goods $r$ and $d$ are exchanged, and the bundle with the worse leader $p$ receives the better good $d$. It remains to show that agent $i$ accepts $A$. Since $H\ge2\gamma$ and $r>\frac\gamma2$, we have $A>\frac52\gamma$ and $qA>1.424$.

We first show that all current bundles are safe for $A$. Suppose that a part $C$ is not safe for $A$. Since $2\gamma+\varepsilon A>1$, (S3) implies that $H=\{b,c\}$ and that $b$ and $c$ are separated. The good $r$ is on the same side as one of them. Therefore, one of $C_1$ and $C_2$ is worth more than $\gamma+\frac\gamma2+\varepsilon A>0.79$, and the other one is worth more than $\gamma+\varepsilon A>0.594$. By the observation above, $C$ consists of two goods, and since $p<0.508$ and $r<\gamma$, this contradicts \cref{lem:pair}(II).

Next, we remove the goods in $A$ and dissolve $F$. We distribute $p$ and the goods in $F-p-r$. The latter goods are worth less than $q-\gamma-\frac\gamma2<0.508$ in total. Let $S$ be an inclusion-maximal subset of $F-p-r$ with $S\le0.424$, and let $S'=F-p-r-S$. If $S'$ is nonempty, then $S>0.424-0.273$ since every good in $S'$ is worth at most $r<0.273$. Hence, $S'<0.508-(0.424-0.273)=0.357$. Recall also that $p<0.508$.

Suppose first that $H$ is contained in a current bundle $C$. If $C=X_0$, then we add all of these goods to $C-H$, and obtain a value of at most $(1-2\gamma)+(q-r)<1.1$ by \cref{lem:rest}. Otherwise, we add $S$ to $X_0$, and $p$ and $S'$ to $C-H$, which results in values of at most $1.424$ and $(1-\gamma)+0.508+0.357<1.424$, respectively.

Suppose now that $H=\{b,c\}$, where $b$ and $c$ belong to different current bundles $C_b$ and $C_c$. If one of these is $X_0$, then we add $p$ and $S'$ to the rest of $X_0$, which is worth at most $1-\gamma$, and $S$ to the rest of the other bundle, which is worth at most $1$. The same bounds as before apply. Otherwise, we add $S$ to $X_0$, $S'$ to $C_b-b$, and $p$ to $C_c-c$. The first two sets are worth at most $1.424$. For the third set, we distinguish several cases.
\begin{itemize}
\item If $C_c$ is a fixed bundle, then the set is worth at most $q-\gamma+0.508<1.424$.
\item If $C_c-c$ is empty, then the set consists of a single good. If $C_c-c$ consists of one good $g$, suppose that $\{g,p\}$ is not safe for $A$. Since $g\le1$ and $p<0.508$, and $2\gamma+\varepsilon A>1$, the goods $b$ and $c$ are separated, so $p>\gamma+\varepsilon A>0.594$, a contradiction.
\item Suppose that $C_c$ is a part and $C_c-c$ contains $k\ge2$ goods. By \eqref{eq:remove}, removing any of these goods from $C_c-c$ leaves a value of at most $1-\gamma$. If $k\ge3$, then summing up these inequalities yields $C_c-c\le\frac{k}{k-1}(1-\gamma)\le\frac32(1-\gamma)<0.8$, and the set is worth less than $1.424$. If $k=2$, then the set consists of three goods that are each worth less than $0.531$, and any two of them are worth at most $2(1-\gamma)$. If the set were not safe for $A$, then either $b$ and $c$ are separated and a single good is worth more than $\gamma+\varepsilon A>0.594$, or they are not separated and a proper subset is worth more than $2\gamma+\varepsilon A>2(1-\gamma)$. Both are impossible.
\end{itemize}
Hence, agent $i$ accepts $A$, which completes the proof.
\end{proof}

\subsection{The Most Valuable Fixed Bundle}\label{sec:B}

By \cref{lem:few}, $B$ has exactly one point, whereas every fixed bundle after $B$ has at least two points or is divisible. For the rest of the proof, we therefore focus on the stage at which $B$ was allocated. Let $p$ and $r$ denote the leader and the second good of $B$. By \cref{lem:harmful,lem:few}, we have $\gamma\le p<1-\varepsilon q<0.8713$ and $r<\gamma$. All points are with respect to the thresholds $(2\gamma,\gamma)$. As in the proof of \cref{lem:few}, the parts and the fixed bundles after $B$ have more than two points on average, so some other bundle at $B$ has at least three points. Since $r<\gamma$, \cref{lem:count} also implies that every good worth at least $\gamma$ that belongs to a part or to a fixed bundle after $B$ is contained in one of the other bundles at $B$, and conversely each good in these bundles belongs to a part or to a fixed bundle after $B$, by the definition of the other bundles at $B$. In the rest of the proof, we show how to improve the family that was chosen when $B$ was allocated.

We need a suitable group of small goods in $B$. There exists a set $T\subseteq B-p$ with $0.3411<q-1+\varepsilon q<T<1-\gamma-\varepsilon q<0.4015$. To see this, consider a harmful part $C$ and partitions as in \eqref{eq:unsafe}, where $p\in B_1$. Then $C_1>p+\varepsilon q\ge\gamma+\varepsilon q>1-\gamma$, so by \cref{lem:harmful}, $C_2$ consists of a single good worth less than $1-\gamma$. Let $T=B_2$. We have $T<C_2-\varepsilon q<1-\gamma-\varepsilon q$, and $q-T=B_1<C_1-\varepsilon q<1-\varepsilon q$. It follows that $B-T<1-\varepsilon q<0.8713$ and $B-p-T<q-\gamma-0.3411<0.4015$.

The first claim shows that we can replace a group of small goods in $B$ by a large good.

\begin{claim}\label{cl:BS}
Let $S\subseteq B-p$ with $S\le\gamma$, and let $d$ be a good worth at least $\gamma$ in another bundle at $B$. Then agent $i$ accepts $B-S+d$.
\end{claim}

\begin{proof}[Proof of \cref{cl:BS}]
Let $A=B-S+d$, and note that $A\ge q$. Suppose that a part $C$ is not safe for $A$. Then $C>q^2$. Since $p+d+\varepsilon q\ge2\gamma+\varepsilon q>1$, $p$ and $d$ are separated, so $C_1$ and $C_2$ are both worth more than $\gamma+\varepsilon q>1-\gamma$. If $C$ contained at least three goods, then one of $C_1$ and $C_2$ would consist of one good and the other one of at least two. By \cref{lem:points}, $C$ consists of three goods worth more than $\gamma$, and each of them is worth less than $1-\gamma$ by \eqref{eq:remove}, a contradiction. Hence, $C$ consists of two goods that are worth more than $1-\gamma$, and the one opposite $p$ is worth more than $p$. This contradicts \cref{lem:pair}(I), because $r<\gamma$. Now remove $d$ from its current bundle, dissolve $B$, and add $S$ to the bundle that contained $d$. The rest of this bundle is worth at most $1$, so the resulting set is worth at most $1+\gamma=q^2\le qA$.
\end{proof}

\begin{claim}\label{cl:hd}
No other bundle at $B$ contains a good $h\ge2\gamma$ and another good worth at least $\gamma$.
\end{claim}

\begin{proof}[Proof of \cref{cl:hd}]
Suppose that such a bundle exists, and let $h$ and $d$ be its leader and its second good. Add goods in $B-p$ from best to worst until the value is at least $\gamma/2$, and let $S$ be the resulting set. This is possible since $B-p\ge q-(1-\varepsilon q)>\gamma/2$. We have $r\in S$ and $\gamma/2\le S<\gamma$, because $r<\gamma$. Replace the two bundles by $B-S+d$ and $A=h+S$. By \cref{cl:BS}, agent $i$ accepts the first bundle. If $d$ is better than $p$, then a leader improves. Otherwise, either the number of goods decreases, or the second goods $r$ and $d$ are exchanged, where $d$ goes to the bundle with the worse leader $p$. By \cref{lem:exchange}(ii), it remains to show that agent $i$ accepts $A$.

We have $A\ge\frac52\gamma$ and $qA>1.424$. Since $h+\varepsilon A>1$, all parts are safe for $A$ by (S3). Remove the goods in $A$ and dissolve $B$. Let $C$ be the current bundle that contains $h$. If $C=X_0$, then we add $B-S$ to $X_0-h$, and obtain a value of at most $(1-2\gamma)+(q-\frac\gamma2)<1.1$. Otherwise, $C-h\le1-\gamma$ by \cref{lem:rest}. Let $S_1$ be an inclusion-maximal subset of $B-p-S$ with $S_1\le0.424$. We add $S_1$ to $X_0$, and the other goods in $B-S$, including $p$, to $C-h$. If $p$ is the only such good, then the resulting set is worth less than $(1-\gamma)+0.8713<1.424$. If there is another such good, then its value is at most $r$, so $S_1>0.424-r$. Since $r\le S$, the goods that we add to $C-h$ are worth less than $q-S-(0.424-r)\le q-0.424<0.789$, and $(1-\gamma)+0.789<1.424$.
\end{proof}

By \cref{cl:hd}, every good in another bundle at $B$ with at least three points is worth less than $2\gamma$, so such a bundle contains as many goods worth at least $\gamma$ as it has points. We now consider bundles that consist of two such goods $b$ and $c$ together with $T$. Let $b$ and $c$ be any goods worth at least $\gamma$ in the other bundles at $B$, and let $A=b+c+T$. Then $A>2\gamma+0.3411>1.28>q$ and $qA>1.5529$. Suppose that a part $C$ is not safe for $A$. By (S3), $b$ and $c$ are separated, so $C_1$ and $C_2$ are both worth more than $\gamma+\varepsilon A>\gamma+\varepsilon q$. By \eqref{eq:remove}, a part with at least three goods is worth at most $3/2$. Therefore, $C$ is a \emph{heavy pair}, by which we mean a part that consists of two goods $y>z$ with $z>\gamma+\varepsilon q$ and $y+z>1.5529$. If there is a heavy pair, then \cref{lem:pair}(I) and $r<\gamma$ imply that $y\le p<0.8713$, so
\begin{equation}\label{eq:heavy}
z>0.681,\quad y>0.776,\quad y+z\le2p<1.743.
\end{equation}

\begin{claim}\label{cl:b68}
Let $b$ and $c$ be two goods worth at least $\gamma$ in the other bundles at $B$, and suppose that $b\ge0.68$. Then agent $i$ accepts $b+c+T$. As a consequence, every other bundle at $B$ with at least three points has a leader worth less than $0.68$.
\end{claim}

\begin{proof}[Proof of \cref{cl:b68}]
Let $A=b+c+T$. Then $qA>q(0.68+\gamma+0.3411)>1.807$, so every heavy pair is safe for $A$ by \eqref{eq:heavy}, and hence all current bundles are safe for $A$. Remove the goods in $A$ and dissolve $B$. We have to distribute $p$ and the goods in $B-p-T$. If $b$ and $c$ belong to the same current bundle, then we add all these goods to the rest of this bundle, which is worth at most $1-\gamma$ by \cref{lem:rest}. Since $B-T<0.8713$, the resulting value is at most $(1-\gamma)+0.8713<1.807$. Otherwise, we add $B-p-T$ to the rest of the bundle that contained $c$, which results in a value of at most $1+0.4015$. We add $p$ to $C-b$, where $C$ is the bundle that contained $b$. It suffices to show that $C-b\le0.93$, since $0.93+0.8713<1.807$. This is clear if $C$ is a fixed bundle. If $C$ is a part with at least three goods, then $C-b\le2(1-b)\le0.64$ as in the proof of \cref{lem:rest}. If $C$ is a part that consists of $b$ and a good worth more than $0.93$, then \cref{lem:pair}(I) implies that $p>0.93$ or $r\ge0.68$, a contradiction.

For the second statement, suppose that another bundle at $B$ has at least three points and a leader $b\ge0.68$, and let $c$ and $d$ be the next two goods in this bundle, which are both worth at least $\gamma$. Replace $B$ and this bundle by $B-T+d$ and $b+c+T$, which are accepted by agent $i$. The leaders do not become worse. If they and the number of goods remain the same, then the second goods $r$ and $c$ are replaced by $d$ and $c$. Since $d$ is better than $r$, this contradicts \cref{lem:exchange}(ii).
\end{proof}

When $b$ and $c$ are both worth less than $0.68$, a difficulty can arise when we add $p$ to the rest of the bundle that contained $c$. We say that a good $c$ with $\gamma\le c<0.68$ is \emph{bound} to a good $t$ if $t\ge0.68$ and $\{c,t\}$ is a part in $X$. In this case, agent $i$ accepts $\{c,t\}$. Its value is more than $1$, so all fixed bundles are safe for it, and all other parts are safe for it by \cref{lem:structure}(iii).

\begin{claim}\label{cl:later}
No fixed bundle after $B$ contains a good $c\ge\gamma$ and another good $t\ge0.68$.
\end{claim}

\begin{proof}[Proof of \cref{cl:later}]
Suppose that $E$ is such a bundle. Since $2\cdot0.68>q$, $t$ is the leader of $E$, and $t\le q-\gamma<0.743$. The second good of $E$ is worth at most $q-0.68<0.533$. Agent $i$ rejects $E$, and $E\ge0.68+\gamma$, so there is a part $C>q(0.68+\gamma)>1.394$ that is not safe for $E$. By (S3), $t$ and $c$ are separated. Hence, one of $C_1$ and $C_2$ is worth more than $0.68+\varepsilon(0.68+\gamma)>0.802$, and the other one is worth more than $\gamma+\varepsilon(0.68+\gamma)>0.59$. If $C$ consists of two goods, then this contradicts \cref{lem:pair}(II). Since $C>\frac43$, $C$ cannot contain four or more goods by \eqref{eq:remove}. Suppose that $C$ contains three goods. Then one of them is worth more than $0.59$. Every other good in $C$ is worth less than $\gamma$, since $0.59+\gamma>1$. As $C$ has at least two points, its leader is worth at least $2\gamma$. The two other goods are each worth at most $1-2\gamma$, so $C\leq 1+(1-2\gamma)<1.394$, a contradiction.
\end{proof}

\begin{claim}\label{cl:bc}
Suppose that there is no heavy pair, and let $b$ and $c$ be two goods worth at least $\gamma$ but less than $0.68$ in the other bundles at $B$. If $c$ is not bound, or if $b\in X_0$, then agent $i$ accepts $b+c+T$.
\end{claim}

\begin{proof}[Proof of \cref{cl:bc}]
Let $A=b+c+T$. Since there is no heavy pair, all current bundles are safe for $A$. Remove the goods in $A$ and dissolve $B$. Recall that every set worth at most $1.5529$ is safe for $A$. If $b$ and $c$ belong to the same current bundle, then we add $B-T$ to the rest of this bundle as in the proof of \cref{cl:b68}. If one of them belongs to $X_0$, then we add $p$ to the rest of $X_0$, which is worth at most $1-\gamma$, and $B-p-T$ to the rest of the bundle that contained the other one. The resulting values are at most $(1-\gamma)+0.8713$ and $1+0.4015$.

Assume now that $b$ and $c$ belong to different current bundles, neither of which is $X_0$, and that $c$ is not bound. We add $B-p-T$ to the rest of the bundle that contained $b$, as before. Let $C$ be the bundle that contained $c$. We add $p$ to $C-c$, after possibly moving some goods from $C-c$ to $X_0$. This is sufficient if at most $0.68$ of the value of $C-c$ remains, since $0.68+0.8713<1.5529$, and if the goods that we move to $X_0$ are worth at most $0.552$.
\begin{itemize}
\item If $C$ is a part with at most two goods, then $C-c<0.68$ because $c$ is not bound, and we do not move any good.
\item If $C$ is a part with at least three goods, then we move one good $g$ from $C-c$. By \eqref{eq:remove}, $g+c\le1$ and $C-g\le1$, so $g\le1-\gamma<0.552$ and $C-c-g\le1-\gamma<0.68$.
\item If $C$ is a fixed bundle, then $C-c\le q-\gamma<0.743$, and every good in $C-c$ is worth less than $0.68$ by \cref{cl:later}. Suppose that $C-c>0.68$. If some good in $C-c$ is worth more than $0.552$, then we move all other goods, which are worth less than $0.743-0.552$ in total. Otherwise, we move goods one by one until the moved value is at least $C-c-0.68<0.063$, starting with a good worth at least $0.063$ if there is one. The moved value is at most $\max\{0.552,2\cdot0.063\}=0.552$.\qedhere
\end{itemize}
\end{proof}

\subsection{Fixed Bundles with One Point}\label{sec:onepoint}

Recall that by \cref{lem:few}, every fixed bundle after $B$ has at least one point. The next two claims concern the bundles with exactly one point.

\begin{claim}\label{cl:f68}
Every fixed bundle after $B$ with exactly one point has a leader worth at least $0.68$.
\end{claim}

\begin{proof}[Proof of \cref{cl:f68}]
Let $E$ be such a bundle with leader $f$, and suppose that $f<0.68$. All other goods in $E$ are worth less than $\gamma$. If there were a heavy pair, then \cref{lem:pair}(I) and \eqref{eq:heavy} would imply that $f>0.776$ or that the second good of $E$ is worth more than $0.681$. Hence, there is no heavy pair. Consider another bundle at $B$ with at least three points, and let $b>c>d$ be its first three goods, which are worth at least $\gamma$ and, by \cref{cl:b68}, less than $0.68$. As in the proof of \cref{cl:b68}, replacing $B$ and this bundle by $B-T+d$ and $b+c+T$ would improve the family. We will show that agent $i$ accepts $A=b+c+T$, which is a contradiction.

By \cref{cl:bc}, we may assume that $c$ is bound to some good $t$, and that $b\notin X_0$. Since $\{c,t\}$ is worth more than $1$, it is different from $X_0$, and it does not contain $b$ because $t\ge0.68$. As in the proof of \cref{cl:bc}, all current bundles are safe for $A$, and after removing the goods in $A$ and dissolving $B$, we have to distribute $p$ and the goods in $B-p-T$, where every set worth at most $1.5529$ is safe for $A$. The goods in $E-f$ are each worth less than $\gamma$, and $E-f\le q-\gamma<0.743$. We can partition them into two sets $E'$ and $E''$ worth at most $0.552$ each. Indeed, if $E-f>0.552$, then we let $E'$ consist of a single good worth at least $E-f-0.552$ if there is one, and otherwise add goods to $E'$ until this value is reached, which results in a value of at most $2(0.743-0.552)<0.552$.

If $b\in E$, then $b=f$ since $f$ is the only good in $E$ worth at least $\gamma$. In this case, we form the sets $X_0+E'$, $E''+p$, and $t+(B-p-T)$, which are worth at most $1.552$, $0.552+0.8713$, and $1+0.4015$, respectively. If $b\notin E$, then we form the sets $X_0+E'$, $\{f,p\}$, $t+E''$, and $(C-b)+(B-p-T)$, where $C$ is the current bundle that contained $b$. They are worth at most $1.552$, $0.68+0.8713$, $1.552$, and $1+0.4015$, respectively. In both cases, all sets are safe for $A$.
\end{proof}

\begin{claim}\label{cl:fc}
Let $E$ be a fixed bundle after $B$ with exactly one point and leader $f$, and let $c$ be a bound good. Then agent $i$ accepts $\{f,c\}$.
\end{claim}

\begin{proof}[Proof of \cref{cl:fc}]
Let $A=\{f,c\}$, and let $t$ be the good to which $c$ is bound. By \cref{cl:f68}, $A\ge0.68+\gamma$. Suppose that a part $C$ is not safe for $A$. The proof of \cref{cl:later} shows that $C$ consists of two goods, where one of them is worth more than $0.802$, and the other one is worth more than $0.59$. The good opposite $f$ is worth more than $f$. Since the second good of $E$ is worth less than $\gamma$, this contradicts \cref{lem:pair}(II). Hence, all current bundles are safe for $A$.

Remove $f$ and $c$ from their current bundles and dissolve $E$. We have to distribute the goods in $E-f$, which are worth at most $q-0.68<0.533$. Let $S$ be an inclusion-maximal subset of $E-f$ with $S\le0.394$. We add $S$ to $X_0$, which results in a value of at most $1.394<qA$. We add the set $S'$ of the other goods to $t$. Suppose that $S'$ is nonempty and that $t+S'$ is not safe for $A$. By the choice of $S$, removing any good from $S'$ leaves a value of less than $0.533-0.394=0.139$. Consider the two sides in \eqref{eq:unsafe}. If $f$ and $c$ are separated, then both sides of $t+S'$ are worth more than $\gamma+\varepsilon A>0.59$, but the side without $t$ is worth less than $0.533$. If they are not separated, then some proper subset of $t+S'$ is worth more than $(1+\varepsilon)A>1.27$, but a proper subset is worth at most $\max\{t+0.139,0.533\}\le1.139$. Both are impossible.
\end{proof}

\subsection{Sequences of Bundles}\label{sec:sequences}

We are now ready to complete the proof of \cref{thm:main}. Let $\mathcal L$ denote the set of other bundles at $B$ with at least three points. Recall that $\mathcal L$ is nonempty. By \cref{cl:hd,cl:b68}, each bundle in $\mathcal L$ with $k$ points contains exactly $k$ goods worth at least $\gamma$, and these are worth less than $0.68$.

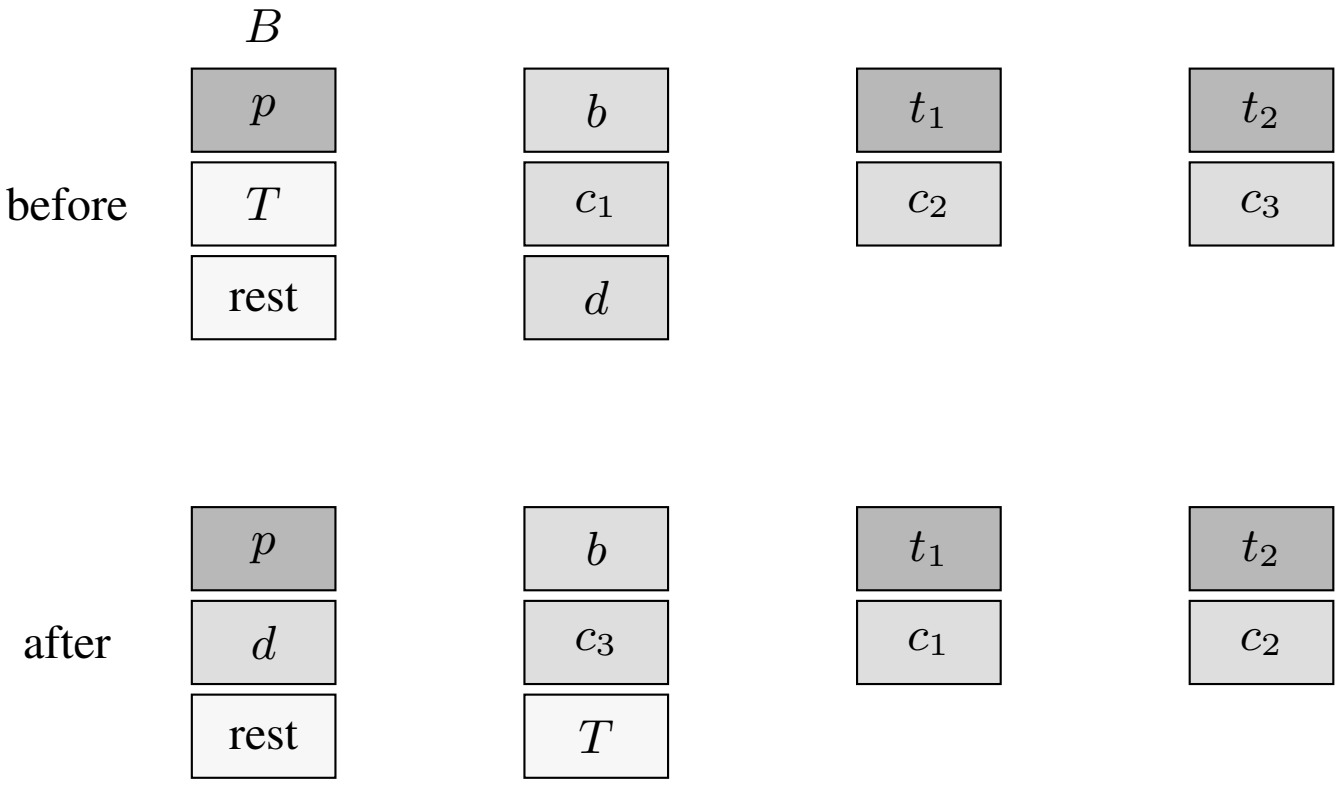
\begin{figure}[t]
\centering
\begin{tikzpicture}[x=1cm,y=0.62cm,every node/.style={font=\footnotesize}]
\tikzset{g/.style={draw,minimum width=0.95cm,minimum height=0.55cm,inner sep=1pt},lg/.style={g,fill=black!28},md/.style={g,fill=black!13},sm/.style={g,fill=black!3}}
\node at (-1.3,1) {before};
\node[lg] at (0,2) {$p$};\node[sm] at (0,1) {$T$};\node[sm] at (0,0) {rest};
\node[md] at (2.2,2) {$b$};\node[md] at (2.2,1) {$c_1$};\node[md] at (2.2,0) {$d$};
\node[lg] at (4.4,2) {$t_1$};\node[md] at (4.4,1) {$c_2$};
\node[lg] at (6.6,2) {$t_2$};\node[md] at (6.6,1) {$c_3$};
\node at (0,2.9) {$B$};
\begin{scope}[yshift=-2.9cm]
\node at (-1.3,1) {after};
\node[lg] at (0,2) {$p$};\node[md] at (0,1) {$d$};\node[sm] at (0,0) {rest};
\node[md] at (2.2,2) {$b$};\node[md] at (2.2,1) {$c_3$};\node[sm] at (2.2,0) {$T$};
\node[lg] at (4.4,2) {$t_1$};\node[md] at (4.4,1) {$c_1$};
\node[lg] at (6.6,2) {$t_2$};\node[md] at (6.6,1) {$c_2$};
\end{scope}
\end{tikzpicture}
\caption{A sequence that starts with $c_1$ and ends with a good $c_3$ that does not have a partner. The leaders of the four bundles remain the same. Among the second goods, the second good of $B$, which is worth less than $\gamma$, is replaced by $d$.}
\label{fig:sequence}
\end{figure}

Let $b>c>d$ be the first three goods of a bundle in $\mathcal L$. If agent $i$ accepts $b+c+T$, then we can improve the family by using $b+c+T$ and $B-T+d$ as in \cref{cl:b68}. By \cref{cl:bc}, if there is no heavy pair, the remaining difficulty is that $c$ may be bound to a good $t$. We will also see that a heavy pair forces every such $c$ to be bound. Our idea is to use the pair $\{t,c\}$, which agent $i$ accepts, as a bundle of its own. The good $t$ belongs to another bundle in the chosen family, so this bundle loses its leader $t$. If this bundle contains a second good $c'\ge\gamma$, then we can continue with $c'$ in place of $c$. This is illustrated in \cref{fig:sequence}.

\paragraph{Partners.}
The pairs need to be chosen with some care, because a good $t\ge2\gamma$ may form a bundle in the family without any other good worth at least $\gamma$. Let $j$ be the number of fixed bundles after $B$ with exactly one point. We assign to each bound good $c$ a \emph{partner} as follows. Suppose that $c$ is bound to $t$. If $t<2\gamma$, then the partner of $c$ is $t$. For the bound goods with $t\ge2\gamma$, we use the leaders of the $j$ fixed bundles with exactly one point as partners, one for each bound good, until we run out of such bound goods or of such leaders. If there are bound goods left, then their partner is again the good $t$ to which they are bound.

The partners of different goods are different, since all parts and fixed bundles are disjoint. Each partner is worth at least $0.68$ by the definition of bound goods and \cref{cl:f68}, and agent $i$ accepts the pair consisting of a bound good and its partner by \cref{cl:fc} and the remark before \cref{cl:later}. Moreover, all bound goods and partners are worth at least $\gamma$, so they belong to the other bundles at $B$.

\paragraph{Sequences.}
For each bundle in $\mathcal L$ and each good $c_1$ in this bundle that is worth at least $\gamma$ and is not its leader, we construct a sequence $c_1,c_2,\dots$ of goods as follows. Suppose that we have reached $c_k$. If $c_k$ is not bound, then the sequence ends. Otherwise, let $t_k$ be the partner of $c_k$, and consider the other bundle at $B$ that contains $t_k$. This bundle does not belong to $\mathcal L$ because $t_k\ge0.68$, so it contains at most two goods worth at least $\gamma$. If it contains a good $c_{k+1}\neq t_k$ with $\gamma\le c_{k+1}<0.68$, then we continue with $c_{k+1}$. Otherwise, the sequence ends.

Since different goods have different partners, every good is preceded by at most one good in these sequences. The first goods belong to bundles in $\mathcal L$, whereas all later goods belong to bundles not in $\mathcal L$. Hence, no good appears twice, neither within the same sequence nor in two different sequences, and all sequences are finite. There are three ways in which a sequence can end with a good $c_k$.
\begin{enumerate}[label=\textup{(E\arabic*)},leftmargin=3em]
\item $c_k$ is not bound,
\item $c_k$ has a partner $t_k$, and the bundle that contains $t_k$ contains another good worth at least $0.68$, or
\item $c_k$ has a partner $t_k$, and the bundle that contains $t_k$ does not contain another good worth at least $\gamma$.
\end{enumerate}

\paragraph{Some sequence does not end with (E3).}
We count the number of sequences that end with (E3). Let $\Delta$ be the sum of $2$ minus the number of points over all other bundles at $B$ with fewer than two points, and let $s$ be the sum of the number of points minus $2$ over all parts in $X$. By \cref{lem:few}, the $j$ fixed bundles after $B$ with exactly one point are divisible, so there are more than $j$ harmful parts. Together with \eqref{eq:points}, this implies that $s>j$. All points of the parts and of the fixed bundles after $B$ belong to the other bundles at $B$, and by \cref{lem:few}, the parts and the fixed bundles after $B$ have at least $s-j$ points more than twice their number. Since the number of other bundles at $B$ is not larger, which was shown in the proof of \cref{lem:count}, we have
\begin{equation}\label{eq:excess}
\sum_{L\in\mathcal L}(\text{number of points of }L-2)\ge\Delta+s-j.
\end{equation}
Consider a sequence that ends with (E3), and let $t_k$ be the corresponding partner. Different such sequences have different partners, and these belong to different bundles, since the bundle that contains $t_k$ does not contain another good worth at least $\gamma$. If $t_k<2\gamma$, then this bundle has exactly one point, and therefore contributes $1$ to $\Delta$. If $t_k\ge2\gamma$, then $c_k$ is bound to $t_k$ itself, since the leader of a fixed bundle with exactly one point is worth less than $2\gamma$. The part $\{c_k,t_k\}$ has three points and contributes $1$ to $s$. At most $s$ bound goods are bound to a good worth at least $2\gamma$, and if any of these has kept its original partner, then $j$ of them have been assigned a different one. Hence, there are at most $s-j$ sequences of the latter type. Overall, at most $\Delta+s-j$ sequences end with (E3).

On the other hand, a bundle in $\mathcal L$ with $k$ points is the starting point of $k-1$ sequences, i.e., one more than its contribution to the left-hand side of \eqref{eq:excess}. Since $\mathcal L$ is nonempty, there are more than $\Delta+s-j$ sequences. Therefore, some sequence $c_1,\dots,c_k$ ends with (E1) or (E2).

\paragraph{The final improvement.}
Let $L\in\mathcal L$ be the bundle that contains $c_1$, let $b$ be the leader of $L$, and let $d$ be another good in $L$ worth at least $\gamma$ that is different from $b$ and $c_1$. Such a good exists because $L$ contains at least three goods worth at least $\gamma$. For each $\ell<k$, the bundle that contains $t_\ell$ also contains $c_{\ell+1}$, and $t_\ell$ is its leader. We replace this bundle by $\{t_\ell,c_\ell\}$, which agent $i$ accepts. These bundles are all different, and their leaders do not change.

\smallskip
\emph{The sequence ends with (E1).} We additionally replace $L$ and $B$ by $b+c_k+T$ and $B-T+d$. Agent $i$ accepts the latter bundle by \cref{cl:BS}. For the former one, we apply \cref{cl:bc}, where we have to check that there is no heavy pair. Suppose that there is a heavy pair $\{y,z\}$ as in \eqref{eq:heavy}. By \cref{lem:points} and \cref{lem:pair}(I), every part and every fixed bundle has a leader worth at least $y>0.776$ or contains two goods worth at least $z>0.681$. The good $c_k$ belongs to a part or to a fixed bundle after $B$, and is worth at least $\gamma$ but less than $0.68$. Since $0.776+\gamma>q$ and $2\cdot0.681+\gamma>q$, this is impossible for a fixed bundle. Since $0.776+\gamma>1$ and $2\cdot 0.681>1$, it is also impossible for a part with at least three goods by \eqref{eq:remove}. Therefore, $c_k$ belongs to a part with at most two goods. The leader of this part is worth at least $y$, which means that $c_k$ is bound, a contradiction.

We claim that the new family contradicts \cref{lem:exchange}(ii). All goods in the new bundles belong to the replaced bundles. The leaders do not become worse, since the new bundles contain $b$, $p$, and $t_1,\dots,t_{k-1}$, respectively. If some leader improves or the number of goods decreases, we are done. Otherwise, no good is left over, so $L=\{b,c_1,d\}$, and the bundle that contains $t_\ell$ is $\{t_\ell,c_{\ell+1}\}$ for each $\ell<k$. The second goods of the replaced bundles are the better one of $c_1$ and $d$, as well as $r$ and $c_2,\dots,c_k$. The second goods of the new bundles are $c_1,\dots,c_k$ and $d$. Thus, $r$ has been replaced by the worse one of $c_1$ and $d$, which is better than $r$.

\smallskip
\emph{The sequence ends with (E2).} Let $h\ge0.68$ be the other good in the bundle that contains $t_k$. We additionally replace this bundle, $L$, and $B$ by $\{t_k,c_k\}$, $b+h+T$, and $B-T+d$. Agent $i$ accepts the first bundle by the choice of partners, the second by \cref{cl:b68}, and the third by \cref{cl:BS}. The bundle that contains $t_k$ has not been replaced before, since it contains two goods worth at least $0.68$. The leaders of the old bundles $L$, $B$, and the bundle that contains $t_k$ are $b$, $p$, and the better one of $t_k$ and $h$, respectively. The three new bundles contain $t_k$, $h$, and $p$, respectively. Since $b<0.68$, both $t_k$ and $h$ are better than $b$. Therefore, no leader becomes worse, and at least one of them improves. This again contradicts \cref{lem:exchange}(ii), and completes the proof of \cref{thm:main}.\qed

\section{Goods with Similar Values}\label{sec:smooth}

In \cref{sec:main}, the difficulties arose from bundles that contain a few goods of large value. We now show that if the values of goods with similar ranks are close to one another, then a simple algorithm attains a factor that approaches $1$.

For an agent $i$, sort the goods in nonincreasing order of value, and append goods of value $0$ so that the number of goods is a multiple of $n$. We divide the sorted goods into blocks of $n$ consecutive goods. For $\sigma\in[0,1)$, we say that the valuation of agent $i$ is \emph{$\sigma$-smooth} if within each block, the largest and the smallest value differ by at most $\sigma\cdot v_i(M)/n$. For example, if every good is worth at most $\sigma\cdot v_i(M)/n$, then the valuation is $\sigma$-smooth. However, a $\sigma$-smooth valuation may also contain goods of large value, as long as there are several of them. For instance, the valuation is $0$-smooth if it consists of $n$ identical copies of each good.

\begin{theorem}\label{thm:smooth}
Let $n\ge2$ and $\sigma\in[0,1)$. Every instance in which all agents have $\sigma$-smooth additive valuations admits an $\alpha$-EPMMS allocation for
\[
\alpha=\frac{1-\frac{n-1}n\sigma}{1+\frac{n-2}{2n(n-1)}\sigma}\ge1-\sigma.
\]
Such an allocation can be computed in polynomial time.
\end{theorem}

In particular, the factor is better than the one in \cref{thm:main} whenever $\sigma<0.096$. For two agents, it is equal to $1-\sigma/2$. \citet{BarmanKarPathak2024} also considered approximations that depend on a parameter of the instance. Their parameter measures how much the values of different agents for the same good differ, and their factor for PMMS is at most $5/6$. In contrast, we compare the values of the same agent for different goods, and the agents may disagree arbitrarily on which goods are valuable.

In this setting, the lone-divider approach from \cref{sec:overview} is sufficient. The divider gives each bundle exactly one good from each block, so her values for the bundles are almost equal. Moreover, each agent can evaluate a bundle based on its value alone. Since every agent eventually receives exactly one good from each block, the remaining goods consist of $n-1$ goods from each block, and they can again be divided almost equally from her point of view. We first show that such almost equal partitions exist. The procedure is similar to the one that \citet{BiswasBarman2018} used for EF1 under cardinality constraints.

\begin{lemma}\label[lemma]{lem:balance}
Let $v$ be an additive valuation, and consider a collection of disjoint sets of $k$ goods each, where within each set, the values differ by at most $\delta$. Then the union of these sets can be partitioned into $k$ bundles such that each bundle contains exactly one good from each set, and the values of any two bundles differ by at most $\delta$. In particular, the value of each bundle differs from the average value of the $k$ bundles by at most $\frac{k-1}k\delta$.
\end{lemma}

\begin{proof}
We start with $k$ empty bundles and consider the sets one after another. For each set, we add its most valuable good to the currently least valuable bundle, its second most valuable good to the second least valuable bundle, and so on. Consider two bundles with values $p\le p'$ before this step, to which goods of values $s\ge s'$ are added, respectively. Then $(p+s)-(p'+s')\le s-s'\le\delta$ and $(p'+s')-(p+s)\le p'-p$. Hence, if the values of any two bundles differ by at most $\delta$ before the step, then this is also the case after the step. For the last statement, observe that the difference between the value of a bundle and the average value is equal to the average of its differences from the values of all $k$ bundles. One of these differences is $0$, and the absolute values of the others are at most $\delta$.
\end{proof}

\begin{proof}[Proof of \cref{thm:smooth}]
The inequality $\alpha\ge1-\sigma$ holds because $(1-\sigma)\left(1+\frac{n-2}{2n(n-1)}\sigma\right)\le1-\sigma+\frac\sigma n=1-\frac{n-1}n\sigma$. By \cref{lem:ordered}(i), we may assume that the instance has an identical ranking, since the ordered version of the instance has the same sorted values. We may also append goods that every agent values at $0$, as these do not influence whether a bundle is $\alpha$-feasible. Thus, the goods are divided into blocks of $n$ consecutive goods that are the same for all agents. An agent who values all goods at $0$ accepts every bundle, so we may replace her valuation by that of another agent and assume that $v_i(M)>0$ for every agent $i$. By scaling the valuations, we may further assume that $v_i(M)=n$ for every agent $i$. Hence, the values of an agent for the goods in a block differ by at most $\sigma$.

\paragraph{Allocation.}
We proceed in stages. When $t$ agents remain, we require that exactly $t$ goods from each block remain, and that each remaining agent values the set $R$ of remaining goods at least $t$. Both conditions hold at the beginning. At each stage, an arbitrary remaining agent, called the divider, partitions $R$ into $t$ bundles with one good from each block such that her values for any two bundles differ by at most $\sigma$. This is possible by \cref{lem:balance}. For the purpose of this proof, say that a remaining agent $i$ \emph{likes} a bundle if it is worth at least $\frac1tv_i(R)-\frac{t-1}t\sigma$ to her. By the last statement of \cref{lem:balance}, the divider likes all $t$ bundles.

We apply \cref{lem:matching} with ``likes'' instead of ``accepts'' and an arbitrary bundle $\hat B$, and allocate a nonempty set of bundles to agents who like them. Each allocated bundle contains one good from each block, so the first condition is maintained. Each agent $i$ who does not receive a bundle values every allocated bundle at most $\frac1tv_i(R)$, so her average value per remaining agent does not decrease, and the second condition is maintained as well. At the end, each agent $i$ has a bundle $A_i$ that contains exactly one good from each block, and since $v_i(R)\ge t$ and $t\le n$ at the stage at which she receives it, we have $v_i(A_i)\ge1-\frac{n-1}n\sigma$.

\paragraph{EPMMS.}
Fix an agent $i$. The set $M\setminus A_i$ contains exactly $n-1$ goods from each block. By \cref{lem:balance}, we can partition it into $n-1$ sets such that each of them is worth at most $\frac{n-2}{n-1}\sigma$ more than the average to agent $i$. Let $C$ be one of these sets. Since $v_i(A_i)\ge1-\frac{n-1}n\sigma$, we have
\[
v_i(C)\le\frac{n-v_i(A_i)}{n-1}+\frac{n-2}{n-1}\sigma\le1+\left(\frac1n+\frac{n-2}{n-1}\right)\sigma.
\]
Since $\frac1n+\frac{n-2}{n-1}=\frac{n-2}{n(n-1)}+\frac{n-1}n$, the right-hand side is equal to $\left(\frac2\alpha-1\right)\left(1-\frac{n-1}n\sigma\right)$, which is at most $\left(\frac2\alpha-1\right)v_i(A_i)$ by the same bound on $v_i(A_i)$. Therefore, $A_i$ is $\alpha$-satisfactory toward $C$ by \cref{lem:cut}(iii), and $\alpha$-feasible for agent $i$.

All steps, including those in \cref{lem:ordered,lem:matching}, can be carried out in polynomial time.
\end{proof}

In the proof of \cref{thm:smooth}, the agents choose bundles based only on their values. This does not work in general. For instance, in \cref{ex:separate}, the bundle $\{7,7,4,3\}$ is rejected even though its value of $21$ is close to the average value of $22$. For smooth valuations, values are sufficient because every bundle contains exactly one good from each block.

\section{Pareto Optimality}\label{sec:efficiency}

In this section, we investigate which approximations of EPMMS are compatible with economic efficiency. An allocation is \emph{Pareto optimal} (PO) if no other allocation makes every agent at least as well off and some agent strictly better off. It is \emph{fractionally Pareto optimal} (fPO) if this holds even when the goods may be divided, with the value of a fraction of a good proportional to its size.

\subsection{Pareto Optimality and Value Thresholds}

If we start with the allocation in \cref{thm:main} and make Pareto improvements until none is possible, then it is not clear whether the guarantee is preserved. By \cref{lem:dominance}, an agent remains satisfied if each good in her bundle is replaced by one she values at least as much. However, a Pareto improvement only gives us a comparison of the total values of the two bundles. We show that for a smaller factor, the initial allocation can be chosen in such a way that every Pareto improvement preserves the guarantee.

\begin{theorem}\label{thm:po}
Every instance with additive valuations admits a Pareto optimal $2/3$-EPMMS allocation.
\end{theorem}

Recall from \cref{sec:divider} that a guarantee above $2/3$ cannot be obtained by specifying a value threshold for each agent. For the factor $2/3$, however, such thresholds exist. In fact, an agent accepts every bundle worth at least her MMS, although we may have to lower some of the thresholds in order to meet all of them simultaneously.

\begin{proposition}\label[proposition]{prop:thresholds}
Let $n\ge2$. Every bundle worth at least an agent's MMS is $2/3$-feasible for her. Moreover, there exist thresholds $s_1,\ldots,s_n$ such that
\begin{enumerate}[label=\textup{(\roman*)},leftmargin=2em]
\item every bundle worth at least $s_i$ to agent $i$ is $2/3$-feasible for her, and
\item some allocation gives every agent $i$ a bundle worth at least $s_i$ to her.
\end{enumerate}
The factor $2/3$ is best possible in both statements.
\end{proposition}

\begin{proof}
Fix an agent $i$ and a bundle $A$. We first show that $A$ is $2/3$-feasible for agent $i$ if she can partition $M\setminus A$ into $n-1$ parts such that
\begin{equation}\label{eq:efx}
v_i(C\setminus\{g\})\le v_i(A)\quad\text{for every part $C$ and every good $g\in C$ of positive value to agent $i$.}
\end{equation}
If $C$ contains at least two goods of positive value, then a least valuable such good is worth at most as much as the rest of $C$. Thus, $v_i(C)\le2v_i(A)$, and so $\mu_i(A\cup C)\le\frac32v_i(A)$. If $C$ contains at most one good of positive value, then $A$ is even $1$-satisfactory toward $C$ by \cref{lem:cut}(iii). This is the same argument that shows that EFX implies $2/3$-PMMS \citep{AmanatidisBirmpasMarkakis2018}, applied to the partition of agent $i$.

\paragraph{An agent who receives her MMS.}
We give a leximin version of the argument of \citet[Theorem~2]{CaragiannisEtAl2023}. Suppose that $v_i(A)\ge\mu_i(n,M)$ and consider a leximin partition of $M\setminus A$ into $n-1$ parts according to $v_i$. If \eqref{eq:efx} does not hold, then $v_i(C\setminus\{g\})>v_i(A)$ for some part $C$ and some good $g\in C$ of positive value. If a least valuable part is worth at most $v_i(A)$, then moving $g$ from $C$ to this part contradicts \cref{lem:leximin}. Otherwise, moving $g$ from $C$ to $A$ yields a partition of $M$ into $n$ bundles that are all worth more than $v_i(A)\ge\mu_i(n,M)$, again a contradiction.

\paragraph{Meeting all thresholds.}
Since MMS allocations do not always exist \citep{KurokawaProcacciaWang2018}, we cannot simply use the MMS as the threshold of each agent. Instead, we use a result of \citet[Definition~2.18, Theorem~4.1 and Proposition~1.1]{AkramiShare2026}. The \emph{strong EEFX share} of an agent is the smallest value of a bundle such that for every bundle $A$ of at least this value, the agent can partition $M\setminus A$ as in \eqref{eq:efx}. If each agent assigns different values to any two different bundles, then there is an allocation that gives each agent at least her strong EEFX share. In this case, these shares satisfy (i) and (ii).

It remains to handle ties. Consider an agent $i$ who rejects some bundle at factor $2/3$, and let $B$ be a most valuable such bundle for her. Since goods of value $0$ do not affect any comparison, we may assume that $B$ contains all of them. As agent $i$ accepts $M$, there are goods outside $B$, and all of them have positive value to her. Let $s_i$ be the smallest value of a bundle that is larger than $v_i(B)$. For an agent $i$ who accepts all bundles, let $s_i=0$. By the choice of $B$, these thresholds satisfy (i).

For (ii), we slightly increase the values of the goods in order to break ties. For an agent with a bundle $B$ as above, we consider an ordering of the goods in which all goods in $B$ come first, and increase the value of the $j$th good by a small multiple of $2^{-j}$. For the other agents, we do the same with an arbitrary ordering. Then, each agent assigns different values to any two different bundles. If the increases are sufficiently small, then a bundle that was originally worth more than another one is still worth more, and an agent with a bundle $B$ as above still rejects $B$ at factor $2/3$. We apply the result above to the new instance. An agent $i$ who rejects $B$ cannot partition $M\setminus B$ as in \eqref{eq:efx}, so her strong EEFX share is larger than the new value of $B$. Hence, she receives a bundle $S$ whose new value is larger than that of $B$. This implies that $v_i(S)\ge v_i(B)$. If $v_i(S)=v_i(B)$, then some good in $B$ does not belong to $S$, because all goods outside $B$ have positive value. The increase of this good is larger than the total increase of all goods outside $B$, so the new value of $S$ would be smaller than that of $B$, a contradiction. Therefore, $v_i(S)>v_i(B)$, and so $v_i(S)\ge s_i$, which proves (ii).

\paragraph{Optimality.}
Consider the example with identical valuations in \cref{sec:divider}, which has $n$ goods of value $2(n-1)$ and $2n$ goods of value $1$. The MMS of every agent is $2n$, since the goods can be divided into $n$ bundles that each contain one good of value $2(n-1)$ and two goods of value $1$. The bundle that contains all $2n$ goods of value $1$ is also worth $2n$, but as we have shown in \cref{sec:divider}, it is not $\alpha$-feasible for any fixed $\alpha>2/3$ if $n$ is sufficiently large. Hence, the first statement does not hold for any factor larger than $2/3$. Moreover, every threshold that satisfies (i) for such a factor is larger than $2n$, so the sum of the $n$ thresholds is larger than the total value $2n^2$, and (ii) cannot be satisfied.
\end{proof}

\begin{proof}[Proof of \cref{thm:po}]
The statement is trivial for one agent. For $n\ge2$, consider all allocations that give every agent $i$ a bundle worth at least $s_i$ to her, where $s_1,\dots,s_n$ are the thresholds in \cref{prop:thresholds}. All of them are $2/3$-EPMMS. Among these allocations, choose one that maximizes the sum of the agents' values for their bundles. If another allocation made every agent at least as well off and some agent strictly better off, then it would also meet all thresholds and have a larger sum, a contradiction.
\end{proof}

\cref{prop:thresholds} does not rule out a Pareto optimal allocation with a better factor, since it only concerns value thresholds. Indeed, in the example used in its proof, giving each agent one large good and two small goods makes all bundles equally valuable to every agent. This allocation is PMMS, and it is also PO since the valuations are identical.

\subsection{Fractional Pareto Optimality}

We now turn our attention to fractional Pareto optimality. In this case, we can determine the best possible factor exactly.

\begin{theorem}\label{thm:fpo}
Every instance with additive valuations admits an fPO allocation that is envy-free up to one good \textup{(EF1)} and satisfies $1/2$-PMMS, and hence $1/2$-EPMMS. For every $\alpha\in(1/2,1]$, there is an instance with two agents and three goods of positive value to both agents that admits no fPO $\alpha$-EPMMS allocation.
\end{theorem}

\begin{proof}
\citet{BKV2018} showed that an allocation satisfying both EF1 and fPO always exists. Take such an allocation. If agent $i$ envies agent $j$, EF1 means that some $g\in A_j$ satisfies $v_i(A_j\setminus\{g\})\le v_i(A_i)$. In any bipartition of $A_i\cup A_j$, the part without $g$ is therefore worth at most $2v_i(A_i)$ to $i$ \citep{AmanatidisBirmpasMarkakis2018}. If agent $i$ does not envy agent $j$, then $A_i$ is $1$-satisfactory toward $A_j$ by \cref{lem:cut}(iii). Hence, the allocation is $1/2$-PMMS. It is also $1/2$-EPMMS, since each agent can use the actual allocation as her partition.

For the upper bound, we use a variant of the examples of \citet{FreemanEtAl2019} and \citet[Theorem~3]{HosseiniEtAl2026}. Fix $0<\varepsilon<\min\{1,2\alpha-1\}$ and consider the following values.
\[
\begin{array}{c|ccc}
 &g_1&g_2&g_3\\\hline
1&1+\varepsilon&2&1-\varepsilon\\
2&1-\varepsilon&2&1+\varepsilon
\end{array}
\]
Both agents have MMS $2$, as seen by separating $g_2$ from the other two goods. With two agents, EPMMS is equivalent to MMS.

The ratios $v_1(g)/v_2(g)$ strictly decrease from left to right. Hence, in every fPO allocation, agent~$1$ receives $\{g_1,\dots,g_j\}$ for some $j\in\{0,1,2,3\}$. Otherwise, agent~$1$ could give a small fraction of one of her goods to agent~$2$ in exchange for a fraction of a good that comes earlier in the order, so that agent~$2$ is equally well off and agent~$1$ is strictly better off. If $j\in\{0,3\}$, then one agent receives nothing. If $j\in\{1,2\}$, then one agent receives a single good worth $1+\varepsilon<2\alpha$ to her.
\end{proof}

In the instance in this proof, giving $g_2$ to one agent and $\{g_1,g_3\}$ to the other yields a PO allocation in which both agents receive their MMS. Indeed, in any Pareto improvement both agents would have to receive a good, and the agent receiving a singleton would have to receive $g_2$. Both agents would then still receive a value of $2$, so neither of them would be better off.

\paragraph{Goods worth one to every agent.}
A simple sufficient condition allows us to obtain even GMMS together with fPO. The idea is to maximize the sum of the agents' values for their bundles, and to use goods of a common value to make these values nearly equal. Such goods play a similar role to money, which is known to allow for envy-freeness when the sum of the agents' values is maximized \citep{HalpernShah2019,Aziz2021}. Since the goods are indivisible, we cannot make the values exactly equal. However, an averaging argument similar to that of \citet{BarmanEtAl2018GMMS} for binary valuations shows that the resulting allocation is still GMMS.

\begin{proposition}\label[proposition]{prop:unit}
Suppose that, after multiplying each agent's values by a positive constant of her own, all values are integers and $L$ goods are worth one each to every agent. Using the scaled values, assign each other good to an agent who values it most, and let $u_i$ be the resulting value of agent $i$ for her bundle. If $L\ge n\max_{i\in N}u_i-\sum_{i\in N}u_i$, then this partial allocation extends to an allocation that is both GMMS and fPO.
\end{proposition}

\begin{proof}
To raise the value of every agent to $\max_{i\in N}u_i$, we need $n\max_{i\in N}u_i-\sum_{i\in N}u_i\le L$ goods of value $1$. We allocate the $L$ goods in this way, and divide those that are left over as evenly as possible. Each good is allocated to an agent who values it most, so the sum of the agents' scaled values is as large as possible, even among fractional allocations. Hence, the allocation is fPO.

Fix an agent $i$ and a group of $k$ agents including her. She values the bundle of each other agent at most as much as this agent does, and hence at most $v_i(A_i)+1$. Therefore, the goods of the group are worth at most $k\,v_i(A_i)+k-1$ to her in total. Since all values are integers, every partition of these goods into $k$ parts has a part worth at most $v_i(A_i)$ to her. This proves GMMS.
\end{proof}

\section{Conclusion}

In this paper, we have shown that an EPMMS allocation always exists when there are four agents, when there are at most $n+6$ goods for $n$ agents, and when all agents except for at most one are of at most two types. For personalized bivalued valuations, we have established the existence of allocations that satisfy the stronger notion of EGMMS. Moreover, we have proved that a $0.904$ approximation of EPMMS can be attained for every instance with additive valuations. The main idea behind the latter result is to give priority to the leaders of the bundles at each stage, and to exploit that if the process cannot be completed, then an earlier choice could have been improved. Overall, our results indicate that the epistemic relaxation is easier to satisfy than PMMS itself, which cannot always be attained even for three agents. We have also extended several of our exact results to chores and established approximation guarantees compatible with economic efficiency, including a tight factor of $1/2$ under fractional Pareto optimality.

\bibliographystyle{plainnat}
\bibliography{bib}
\appendix
\section{Proofs of Lemmas~\ref{lem:dominance} and~\ref{lem:ordered}}\label[appendix]{app:ordered}

\begin{proof}[Proof of \cref{lem:dominance}]
Let $v$ be the valuation of agent $i$, and let $\varphi:A\to A'$ be an injection such that $v(\varphi(g))\ge v(g)$ for every $g\in A$. For any number $s$, the bundle $A'$ contains at least as many goods of value at least $s$ as $A$, so $M\setminus A'$ contains at most as many such goods as $M\setminus A$. Hence, by matching the goods in $M\setminus A'$ and $M\setminus A$ in nonincreasing order of value, we obtain an injection $\psi:M\setminus A'\to M\setminus A$ such that $v(g)\le v(\psi(g))$ for every $g\in M\setminus A'$.

Let $(C_1,\dots,C_{n-1})$ be a partition of $M\setminus A$ that shows that $A$ is $\alpha$-feasible, and for each $k$, let $C'_k=\{g\in M\setminus A':\psi(g)\in C_k\}$. Consider a partition of $A'\cup C'_k$ into two parts that are both worth at least $\mu(A'\cup C'_k)$, where $\mu$ denotes the maximin share with respect to $v$. We replace each good $\varphi(g)$ with $g\in A$ by $g$, remove the other goods in $A'$, and replace each good $g\in C'_k$ by $\psi(g)$. The two resulting parts are disjoint subsets of $A\cup C_k$. The total decrease in value caused by the goods in $A'$ is $v(A')-v(A)$, so the value of each part decreases by at most this amount. Hence $\mu(A\cup C_k)\ge\mu(A'\cup C'_k)-(v(A')-v(A))$. It follows that
\[
v(A')=v(A)+(v(A')-v(A))\ge\alpha\,\mu(A\cup C_k)+\alpha\,(v(A')-v(A))\ge\alpha\,\mu(A'\cup C'_k),
\]
where we use that $\alpha\le1$ and $v(A')\geq v(A)$. Thus, the partition $(C'_1,\dots,C'_{n-1})$ shows that $A'$ is $\alpha$-feasible.
\end{proof}

\begin{proof}[Proof of \cref{lem:ordered}]
(i) Let $(B_1,\dots,B_n)$ be an $\alpha$-EPMMS allocation of the ordered version. In the original instance, we proceed in rounds $r=1,\dots,m$. In round $r$, the agent $i$ with $g_r\in B_i$ receives a most valuable good for her among the goods that have not been allocated. Let $(A_1,\dots,A_n)$ be the resulting allocation. Since only $r-1$ goods have been allocated before round $r$, the good that agent $i$ receives in this round is worth at least her $r$th largest value, which is her value for $g_r$ in the ordered version. If we identify the goods in the original instance with those in the ordered version by sorting them according to the values of agent $i$, then \cref{lem:dominance} implies that $A_i$ is $\alpha$-feasible for agent $i$.

(ii) By (i), it suffices to consider instances with an identical ranking $g_1,\dots,g_m$. Given such an instance, for each positive integer $k$, consider the instance in which the value of each agent for $g_r$ is increased by $2^{-r}/k$ for every $r\in[m]$. This instance has an identical ranking and positive values. Moreover, consider two different bundles $S$ and $S'$ and an agent $i$. The total increases of the values of $S$ and $S'$ are distinct constants divided by $k$, by uniqueness of the finite binary expansions, so the new values of $S$ and $S'$ are equal for at most one $k$. Hence, for all but finitely many $k$, the new instance satisfies the assumptions in (ii), and therefore admits an $\alpha$-EPMMS allocation. There are finitely many choices of an allocation together with partitions that show that each agent's bundle is $\alpha$-feasible. Hence, some choice works for infinitely many values of $k$. Since the values of all bundles and all maximin shares are continuous in the values of the goods, the required inequalities also hold in the limit, i.e., in the given instance.
\end{proof}

\section{Proof of Lemma~\ref{lem:structure}}\label[appendix]{app:structure}

We use the notation from \cref{sec:main}. We consider a process in which bundles are taken back one by one, in increasing order of the values of their leaders, and scale the valuation whenever there are fixed bundles so that the most valuable one is worth $q$. We maintain the following two properties, where $X$ is a leximin valid partition for the current set of fixed bundles.
\begin{enumerate}[label=\textup{(Q\arabic*)},leftmargin=3em]
\item at least one bundle is fixed, and the smallest value $a$ of a part in $X$ is less than $1$.
\item all available goods worth at least $\gamma$ are marked.
\end{enumerate}

\paragraph{The beginning.}
Suppose that no bundle has been taken back. Then all goods are marked, so (Q2) holds, and a valid partition is one with at most one empty part. Since a partition without empty parts exists and is preferred to any partition with an empty part, $X$ is a leximin partition among all partitions of the available goods into this number of parts. By \cref{lem:cut}(i) and \cref{lem:leximin}, each part is $\alpha$-satisfactory toward all other parts. By \cref{lem:valid}, agent $i$ rejects some part $V$. Hence, $V$ is not $\alpha$-satisfactory toward some fixed bundle. In particular, there is at least one fixed bundle, and we scale the most valuable one to $q$. By \cref{lem:cut}(iii), $q>qV\ge qa$, so (Q1) holds.

\paragraph{Consequences of the properties.}
We show that (Q1) and (Q2) imply all statements of \cref{lem:structure} except for the last sentence of (ii).

For (i), suppose that some good $g$ is worth more than $1$. First, suppose that $g$ belongs to a part. By \eqref{eq:remove}, this part is $\{g\}$. It is $\alpha$-satisfactory toward all fixed bundles, which are worth at most $q<qg$. If it were not $\alpha$-satisfactory toward another part, then by \cref{lem:cut}(ii) a proper subset of the other part would be worth more than $g>1$, contradicting \eqref{eq:remove}. Thus, agent $i$ accepts a bundle with a single good, a contradiction. Next, suppose that $g$ belongs to a fixed bundle $F$. By the same reasoning, $F$ is $\alpha$-satisfactory toward all other fixed bundles and all parts, so agent $i$ accepts $F$. This is a contradiction because she rejects all allocated bundles.

For (iv), agent $i$ rejects the most valuable fixed bundle, which is worth $q$ and hence $\alpha$-satisfactory toward all other fixed bundles. Therefore, it is not $\alpha$-satisfactory toward some part $C$, and (iv) follows from \cref{lem:cut}(iii). We can now apply \cref{lem:points} to $X$ and $C$, and use the corresponding thresholds. Both thresholds are at least $\gamma$, so every good with at least one point is marked. By \eqref{eq:points}, every part contains a marked good, which shows the first sentence of (ii).

For (iii), every part contains a marked good. After repartitioning any two parts, at least one of the two new parts must still contain a marked good. The resulting partition is therefore valid, so \cref{lem:leximin} gives (iii).

\paragraph{Taking back the next bundle.}
If the leader of every fixed bundle is worth at least $\min\{\gamma a,0.428\}$, then all statements of \cref{lem:structure} hold and we stop. Otherwise, let $D$ be the fixed bundle with the least valuable leader $p$, so $p<\gamma a<\gamma$ and $p<0.428$. We take back $D$. For now, we do not change the scaling. Since $p$ is the best leader among all bundles that have been taken back, the marked goods are now those that are better than $p$. All goods worth at least $\gamma$ are still marked, and by \eqref{eq:points}, every part in $X$ contains a good worth at least $\gamma$. Thus each old part still contains a marked good, and if we add $D$ as a new part, then we obtain a valid partition in which all parts are nonempty. Let $X'$ be a leximin valid partition after taking back $D$, and let $a'$ be the smallest value of a part in $X'$. Let $q\lambda$ be the value of the most valuable bundle that is still fixed, where $\lambda=0$ if there is no such bundle.

We claim that $a'<\lambda$. Suppose for now that this is true. Then $\lambda>0$, so at least one bundle is still fixed. After scaling all values by the factor $1/\lambda$, the most valuable fixed bundle is worth $q$ and the smallest value of a part is less than $1$, so (Q1) holds. For (Q2), we have to show that $p<\gamma \lambda$, since then all goods worth at least $\gamma$ after scaling are better than $p$. This holds if $\lambda=1$, since $p<\gamma$. If $\lambda<1$, then $D$ was the most valuable fixed bundle, so $D=q$. If we add $D$ as a part to $X$, we obtain a valid partition with smallest value $\min\{a,q\}=a$, so $a'\ge a$ and $p<\gamma a\le\gamma a'<\gamma \lambda$.

Since there are finitely many bundles, this process ends. It remains to prove the claim.

\paragraph{Proof that $a'<\lambda$.}
Suppose for contradiction that $a'\ge \lambda$. By \cref{lem:valid}, agent $i$ rejects some part $R$ in $X'$. All fixed bundles are worth at most $q\lambda\le qa'\le qR$, so $R$ is $\alpha$-satisfactory toward them. Hence, there is another part $H$ in $X'$ such that $R$ is not $\alpha$-satisfactory toward $H$. By \cref{lem:cut}, we have $H>qR$, and the goods in $R+H$ can be partitioned into two sets $U$ and $W$ that are both worth more than $(1+\varepsilon)R$. By \cref{lem:leximin}, replacing $R$ and $H$ by $U$ and $W$ does not yield a valid partition. This is only possible if some other part $Y$ in $X'$ does not contain a marked good, $R$ and $H$ both contain a marked good, and all marked goods in $R+H$ belong to the same set, say $W$. Thus, no good in $U\cup Y$ is marked, i.e., every such good is worth at most $p$.

Among the unmarked goods in $H$, let $d$ be the least valuable and $h$ the most valuable. Since all marked goods are better, $d$ is also the least valuable good in $H$. Since $R$ contains a marked good, we have $U\cap R<R-p$, and so $U\cap H>(1+\varepsilon)R-(R-p)>p$. Hence, $U$ contains at least two goods in $H$, and $h\ne d$. By \eqref{eq:remove} for $X'$, we have $H-d\le a'\le R$, and therefore $p\ge h>d\ge H-R>2\varepsilon R$.

To summarize, $R$ is a part that agent $i$ rejects, and $H$ is a part that causes the rejection. All marked goods in these two parts belong to $W$, and $Y$ is the only part without a marked good.

\paragraph{Case 1. $R<q$.}
We count points with the thresholds that we used for $X$. Let $k$ be the number of parts in $X$. By \eqref{eq:points}, the goods in these parts have at least $2k+1$ points. All goods with at least one point are still marked. The partition $X'$ has $k+1$ parts, one of which is $Y$, which has no points. Hence, some part $N$ in $X'$ has at least three points. We claim that $N$ contains a good $g$ and a disjoint set $G$ of marked goods such that
\[
g\ge\gamma,\quad G>\tfrac{q^2}2,\quad g+G\ge3\gamma,\quad\text{and either }g+G>q^2\text{ or }G\ge2\gamma.
\]
If the thresholds are $(y,z)$ with $z\ge1-\gamma$, then $N$ contains two goods worth at least $z$ and $y$, respectively, where $y+z>q^2>3\gamma$ and $y>q^2/2$, or three goods worth at least $z$, where $2z\ge2(1-\gamma)>2\gamma$. If the thresholds are $(2\gamma,\gamma)$, then $N$ contains two goods worth at least $\gamma$ and $2\gamma$, or three goods worth at least $\gamma$. In all cases, the four conditions are satisfied.

We have $N\ne R$ and $N\ne H$. Indeed, all marked goods in $R$ and in $H$ belong to $W$, and both $R$ and $H$ contain a marked good, which is worth more than $p$. Hence, the marked goods in each of these parts are worth less than $W-p$. Since $d\le p$, we have
\[
W-p<(R+H)-(1+\varepsilon)R-p\leq(1-\varepsilon)R+d-p\le(1-\varepsilon)R<(1-\varepsilon)q<3\gamma.
\]

Suppose that some set $S\subseteq U$ satisfies
\begin{equation}\label{eq:interval}
R-G<S<g+U-R.
\end{equation}
Then we can replace $N$, $R$, and $H$ by $(N-g)+S$, $g+(U-S)$, and $W$. All of these are worth more than $R$, and contain a marked good. This contradicts \cref{lem:leximin}. Hence, there is no such set. Note that the upper end of this range is larger than $g+\varepsilon R$. In particular, each single good in $U$ is worth at most $p<\gamma\le g$, so it must be worth at most $R-G$.

Suppose first that $g\le0.543$. By the choice of $g$ and $G$, we have $G>q^2-0.543$ or $G\ge2\gamma$, and since $R<q$, we have $R-G<0.286$. On the other hand, the difference between the two ends of the range in \eqref{eq:interval} is $g+G+U-2R>3\gamma-(1-\varepsilon)R>3\gamma-(1-\varepsilon)q>0.325$. Since every good in $U$ is worth at most $0.286$ and $U>R-G$, adding goods of $U$ one by one yields a set $S$ that satisfies \eqref{eq:interval}, a contradiction.

Suppose now that $g>0.543$. Let $u_1$ and $u_2$ be two goods in $U\cap H$. Both are worth at least $d>2\varepsilon R$, so $u_1+u_2>4\varepsilon R$. Since $(1-4\varepsilon)R<(1-4\varepsilon)q<q^2/2<G$, we have $u_1+u_2>R-G$, and so $u_1+u_2\ge g+U-R$. The other goods in $U$ are therefore worth at most $R-g$ in total. Since $(1-\varepsilon)R<(1-\varepsilon)q<2\cdot0.543<2g$, we have $R-g<g+\varepsilon R$, and as these goods do not satisfy \eqref{eq:interval}, they are in fact worth at most $R-G$ in total. Hence, $u_1+u_2\ge U-(R-G)>G+\varepsilon R$. On the other hand, $u_1,u_2\le R-G$. Combining the two bounds yields $(2-\varepsilon)R>3G$, so $R>1.16$ and $u_1+u_2>\frac{q^2}2+1.16\,\varepsilon>0.857$. However, $u_1+u_2\le2p<0.856$, a contradiction.

\paragraph{Case 2. $R\ge q$.}
We have $d>2\varepsilon R\ge2\varepsilon q>0.257$. Moreover, since $H>qR\ge q^2$, \eqref{eq:remove} implies that $a'\ge H-d>q^2-d=1+\gamma-d$.
We will show that we can remove the goods in $D$ from $X'$ and distribute goods in $Y$ over the other parts so that each of them is worth at least $1$. This yields a partition of the goods in $X$ into $k$ parts, where $k$ is the number of parts in $X$. All parts in $X'$ other than $Y$ contain a marked good, and this good does not belong to $D$. Hence the new partition is valid with respect to the marks before $D$ was taken back, and its smallest value is at least $1>a$. This contradicts the choice of $X$.

We use the following observation. Let $P\ne H$ be a part in $X'$, and let $S\subseteq P$ and $S'\subseteq H$ be sets of goods that are not marked. Then
\begin{equation}\label{eq:swap}
\text{if }S<S',\text{ then }P-S\ge H-S'.
\end{equation}
Otherwise, we could replace $P$ and $H$ by $P-S+S'$ and $H-S'+S$, which are both worth more than $P$, contradicting \cref{lem:leximin}.

Consider a part $P\notin\{H,Y\}$ in $X'$, let $u_P$ be the total value of the goods in $P\cap D$, and suppose that $P-u_P<1$. Let $n_P$ be the smallest integer with $P-u_P+n_Ph\ge1$. We say that $P$ \emph{needs} $n_P$ goods, because it is sufficient to add $n_P$ goods worth at least $h$ to $P$ after removing the goods in $D$. We claim that
\begin{equation}\label{eq:loss}
u_P\ge h,\quad u_P\ge h+d\ \text{ if }n_P\ge2,\quad u_P>(n_P-1)h+(a'-1).
\end{equation}
Since $h\le p<\gamma$, we have $H-h>q^2-\gamma=1$. If $u_P<h$, then \eqref{eq:swap} implies that $P-u_P\ge H-h>1$, a contradiction. If $u_P<h+d$, then \eqref{eq:swap} implies that $P-u_P\ge H-h-d>1-d>1-h$, so $n_P=1$. The last inequality holds because $1>P-u_P+(n_P-1)h\geq a'-u_P+(n_P-1)h$.

The part $H$ is special because $H>1+h$. If $H$ does not contain any good in $D$, then it can even give $h$ to another part. If $H$ contains $n_H\ge1$ goods in $D$, then since each of them is worth at most $h$, it needs only $n_H-1$ goods worth at least $h$. Thus, if we define $n_H=0$ in the former case, then it is sufficient to find $n_H+\sum_{P\ne H,Y}n_P-1$ goods worth at least $h$ in $Y-D$. Here, we let $n_P=0$ if $P-u_P\ge1$. Recall that $D\le q$, and note that each good in $H\cap D$ is worth at least $d$ by the choice of $d$. We call a good in $Y$ \emph{big} if it is worth at least $h$, and \emph{small} otherwise.

\smallskip
\emph{Case 2a. $Y$ contains at least three big goods.} Let $n_Y$ be the number of big goods in $Y\cap D$. Since at least $3-n_Y$ big goods are available in $Y-D$, it is sufficient to show that $n_Y+n_H+\sum_{P\ne H,Y}n_P\le4$. Suppose that this sum is at least $5$. We derive a lower bound on the value of $D$. Each of the $n_Y+n_H$ goods is worth at least $d$. By \eqref{eq:loss}, each part $P$ with $n_P\in\{1,2\}$ loses goods worth at least $n_Pd$. If there are two parts with $n_P\ge3$, then by \eqref{eq:loss} and $a'-1>\gamma-d$, they lose goods worth more than $2(2h+a'-1)>4d+2(\gamma-d)=2\gamma+2d>q$ in total. If there is exactly one such part, then $D>4d+(a'-1)>3d+\gamma>q$. If there is no such part, then $D\ge5d>q$. This is a contradiction in all cases.

\smallskip
\emph{Case 2b. $Y$ contains at most two big goods.} We first show that $Y>H-\frac h2>q$. The second inequality holds since $H-\frac h2>q^2-0.214>q$. Suppose that $Y\le H-\frac h2$. For every set $S$ of small goods in $Y$ with $S<h$, \eqref{eq:swap} implies that $Y-S\ge H-h$, so $S\le\frac h2$. In particular, every small good is worth at most $\frac h2$. If the small goods were worth more than $\frac h2$ in total, then adding them one by one would yield a set worth more than $\frac h2$ and at most $h$. Since two different bundles do not have the same value, its value is less than $h$, a contradiction. Hence, the small goods are worth at most $\frac h2\leq0.214<d$ in total, and by \eqref{eq:swap}, the big goods are worth at least $H-d>1$. As each of them is worth at most $p<0.428$, there are at least three of them, a contradiction.

We consider the parts $P\notin\{H,Y\}$ with $P-u_P<1$ one after another. For each of them, we add small goods in $Y-D$ one by one until its value is at least $1$, or until there are no small goods left. We claim that the goods that we add to $P$ are always worth at most $u_P$ in total. Suppose that we have added a set $S\subseteq Y$ with $S\le u_P$, that the value of the part is still less than $1$, and that the next good $g$ satisfies $S+g>u_P$. If we exchanged $S+g$ and $P\cap D$ between $Y$ and $P$ in $X'$, then the new value of $P$ would be larger than before. By \cref{lem:leximin}, the new value of $Y$ is at most $P$, i.e., $Y-S-g+u_P\le P$. Therefore, $P-u_P+S\ge Y-g$. Since $g<h$, \eqref{eq:swap} yields $Y-g\ge H-h>1$, which contradicts the assumption that the value of the part is less than $1$.

Suppose first that all parts $P\notin\{H,Y\}$ reach a value of at least $1$ in this way. By our claim, the goods that remain in $Y$ are worth at least $Y-D+u_H$, where $u_H$ is the value of the goods in $H\cap D$. Since $Y>q\ge D$, this is more than $u_H$. We add these goods to $H$, which is then worth at least as much as before.

Suppose now that there are no small goods left when we consider some part $P'$, and that the value of $P'$ is still less than $1$. Let $\beta\le2$ be the number of big goods in $Y-D$, which are worth at most $\beta p$ in total. Let $S'$ be the set of small goods that have been added to $P'$, and let $u=u_{P'}-S'\geq0$. The goods in $D$ that belong to $H$ or to a part that has not been considered yet are worth at most
\begin{equation}\label{eq:budget}
D-(Y\cap D)-\bigl(Y-(Y\cap D)-\beta p\bigr)-u=D-Y+\beta p-u<\beta p-u,
\end{equation}
because the goods added to each previous part, as well as $S'$, are worth at most as much as the goods in $D$ that this part has lost. Let $n'$ be the number of goods worth at least $h$ that $P'$ still needs. As in \eqref{eq:loss}, we have $u>(n'-1)h+(a'-1)$. No part $P$ that has not been considered yet satisfies $n_P\ge3$, since otherwise $u+u_P>2h+2(a'-1)>2\gamma>2p\ge\beta p$ by \eqref{eq:loss} and $a'-1>\gamma-d$, contradicting \eqref{eq:budget}. Suppose that the total number of goods that $P'$ and the parts that have not been considered yet need, where we count $n_H$ for $H$, is at least $\beta+2$. Since every further good that is needed corresponds to a loss of at least $d$, \eqref{eq:budget} implies that $\beta p>(\beta+1)d+(a'-1)>\beta d+\gamma$. However, $\beta(p-d)\le2(0.428-0.257)<\gamma$, a contradiction. Hence, this number is at most $\beta+1$. As before, the $\beta$ big goods in $Y-D$ are sufficient, where $H$ provides one additional good or needs one good less. This completes the proof of \cref{lem:structure}.\qed

\section{Proof of Lemma~\ref{lem:pair}}\label[appendix]{app:pair}

We use the notation from \cref{sec:main} up to \cref{sec:earlier}. Let $\{y,z\}$ be a part as in the lemma, where $y>z$. By \eqref{eq:remove}, $y\le a<1$. In case (I), we have $y>q^2/2>0.7349$ and $z\ge1-\gamma>0.53$, and the same bounds hold in case (II).

\subsection{Preparations}

We say that a bundle \emph{meets} a pair of numbers $(s,w)$ with $s\geq w$ if its leader is worth at least $s$ or its second good is worth at least $w$.

\begin{claim}\label{cl:parts}
Every part meets $(y,z)$. In particular, the leader of $X_0$ is worth at least $y$. Every part with at least three goods has a leader $\ell\ge y$, and its other goods are worth at most $2(a-\ell)\le2(1-y)<0.531$ in total.
\end{claim}

\begin{proof}[Proof of \cref{cl:parts}]
In case (I), the first statement follows from \cref{lem:points}. In case (II), consider a part $V$ with leader $\ell<y$ and no second good worth at least $z$, and let $R=V-\ell$. If $R<z$, then $y+R$ and $\ell+z$ are both worth more than $V$, contradicting \cref{lem:structure}(iii). Hence $R\ge z$, and $R$ contains at least two goods. If $\ell\ge2\gamma$, then by \eqref{eq:remove}, removing the least valuable good, which is worth at most $R/2$, leaves at most $1$, so $R\le2(1-2\gamma)<z$, a contradiction. Otherwise, $V$ contains two goods $g,g'\ge\gamma$, and $V\ge\gamma+z>1$. Replace $\{y,z\}$, $V$, and $X_0$ by $y+g$, $z+g'$, and $X_0+(V-g-g')$. All of these are worth more than $a$, and all of them contain a marked good. This contradicts \cref{lem:leximin}.

Since $2z>1>a$, $X_0$ cannot contain two goods worth at least $z$, so the leader is worth at least $y$. For the same reason, \eqref{eq:remove} implies that the second good of a part with at least three goods is worth less than $z$. Hence its leader $\ell$ is worth at least $y$, and removing the least valuable good shows that the other goods are worth at most $2(a-\ell)$.
\end{proof}

By \cref{cl:parts}, we have $a\ge y$. Our proof proceeds by proposing pairs of goods. If agent $i$ does not accept such a pair, then the reason will be a part that consists of two even more valuable goods $s>w$, and we would like to repeat the argument with this part in place of $\{y,z\}$. For this, we need a pair of numbers that plays the role of $(y,z)$, i.e., a pair that every part meets. Besides $(y,z)$, we therefore consider the following pairs of numbers. For each part that consists of two goods $s>w$ with $s\ge0.52q\approx0.630$ and $w\ge0.52$, we consider $(s,w)$ if $s\le y$ or $2s+w>2$, and $(y,w)$ otherwise. We refer to all these pairs of numbers, including $(y,z)$, as \emph{tests}. If we consider $(y,w)$ for such a part, then $s>y$ and $2s+w\le2$, so $w\le2-2s<2-2y<y$. Hence, in every test, the first number is at least as large as the second one.

\begin{claim}\label{cl:tests}
Every part meets every test.
\end{claim}

\begin{proof}[Proof of \cref{cl:tests}]
For $(y,z)$, this is \cref{cl:parts}. Let $(s,w)$ or $(y,w)$ be the test that belongs to the part $\{s,w\}$. Let $V$ be a part. If its leader is worth at least $s$ or its second good is worth at least $w$, then $V$ meets the test. Suppose that this is not the case, let $\ell<s$ be the leader of $V$, and let $R=V-\ell$. If $R<w$, then $s+R$ and $\ell+w$ are both worth more than $V$, contradicting \cref{lem:structure}(iii). Hence, $R\ge w$, and $V$ contains at least three goods. By \cref{cl:parts}, $\ell\ge y$, so $s>y$. If the test is $(y,w)$, then $V$ meets it. Otherwise, we have $2s+w>2$. Let $g$ be the least valuable good in $V$, and replace $\{s,w\}$, $V$, and $X_0$ by $s+(R-g)$, $\ell+w$, and $X_0+g$. Since $R-g\ge R/2\ge w/2$, the first bundle is worth more than $1$. The second one is worth at least $y+0.52>1$, and the third one is worth more than $a$. These three parts are different from each other since $V\geq \ell+w>1$ and $s+w>1$. All new bundles contain a marked good, which contradicts \cref{lem:leximin}.
\end{proof}

For a given test, we let a good have two points if it is worth at least the first number, and one point if it is worth less than the first but at least the second number. Then, a bundle meets the test if and only if it has at least two points. The part that belongs to the test has at least three points.

Suppose for contradiction that some fixed bundle does not meet $(y,z)$, and let $F$ be the last such bundle. We will show that every fixed bundle after $F$ meets all tests, and then derive a contradiction by considering $F$. To treat these two steps simultaneously, let $E$ be $F$ or a fixed bundle after $F$, and assume that all fixed bundles after $E$ meet all tests. Let $f$ and $r$ be the leader and the second good of $E$. The parts and the fixed bundles after $E$ have more than two points on average with respect to any test. Hence, by \cref{lem:count}, for every test whose second number is larger than $r$, some other bundle at $E$ has at least three points.

Next, we describe when a current bundle is not safe for a proposed bundle $A$ that contains two valuable goods.

\begin{claim}\label{cl:unsafe}
Let $A=b+c$, where $b>c\ge0.52$. If some current bundle is not safe for $A$, then there is a test $(s,w)$ with $s>b$ and $w>c+\varepsilon A>0.52q$ such that $\{s,w\}$ is a part.
\end{claim}

\begin{proof}[Proof of \cref{cl:unsafe}]
Since $A>1$, some part $C$ is not safe for $A$, and $b$ and $c$ are separated by (S3). Both $C_1$ and $C_2$ are worth more than $c+\varepsilon A\geq0.52(1+2\varepsilon)=0.52q>0.531$. If $C$ contained at least three goods, then by \cref{cl:parts}, the side that does not contain the leader would be worth less than $0.531$. Hence, $C$ consists of two goods $s>w$ with $s>b+\varepsilon A$ and $w>c+\varepsilon A$. Since $2y+0.52q>2$, the corresponding test is $(s,w)$.
\end{proof}

\subsection{Pairs of Goods in the Other Bundles}

\begin{claim}\label{cl:pairs}
Let $b>c\ge0.52$ be two goods in the other bundles at $E$. Then agent $i$ accepts $\{b,c\}$, or there is a test whose first number is at least $b$ and whose second number is larger than $c$.
\end{claim}

\begin{proof}[Proof of \cref{cl:pairs}]
Let $A=\{b,c\}$, so $A\ge1.04$. Assume that there is no test with the stated properties. By \cref{cl:unsafe}, all current bundles are safe for $A$. The goods $b$ and $c$ belong to parts or to fixed bundles after $E$. We remove them from their current bundles. It suffices to merge two of the $n$ remaining sets so that the resulting set is safe for $A$, possibly after moving some other goods to $X_0$.

We first consider a fixed bundle $V$ after $E$ that contains a good $g\in\{b,c\}$. Since $V$ meets $(y,z)$ and $y+0.52>q$, either $g$ is the leader of $V$ and $g\ge y$, or $V=g+g'+S$, where $g,g'\ge z$ and $S\le q-2z<0.153$. In the latter case, we say that $V$ is of the \emph{second type}, and claim that $g'\le g''$, where $g''$ is the other good in $\{b,c\}$. Suppose for contradiction that $g'>g''$. Agent $i$ rejects $V$. Since $V\ge2z>1$, all fixed bundles are safe for $V$, and some part $C$ is not. By (S3), $g$ and $g'$ are separated. As in the proof of \cref{cl:unsafe}, it follows that $C$ consists of two goods $s>w$, that $(s,w)$ is a test, and that $s>\max\{g,g'\}\ge b$ and $w>\min\{g,g'\}\ge c$, contradicting our assumption.

\smallskip
\emph{Both goods belong to the same current bundle $V$.} Since $b+c>1$, we have $V\ne X_0$, and by \eqref{eq:remove}, if $V$ is a part, then $V=\{b,c\}$ and there is nothing left to distribute. If $V$ is a fixed bundle, then it is of the second type since $y+0.52>q$, and the rest $S$ can be added to $X_0$, because $1+0.153<1.04q$.

\smallskip
Assume from now on that the goods belong to different current bundles $V_b$ and $V_c$. We refer to $V_b-b$ and $V_c-c$ as \emph{rests}. A rest is worth at most $1$ if the bundle is a part, and at most $q-0.52<0.7$ if it is a fixed bundle. If $b\ge y$, then $qA\ge q(y+0.52)>1.521$.

\smallskip
\emph{One of the goods belongs to $X_0$.} It must be the leader of $X_0$, which is worth at least $y$, because $y+0.52>1$. We merge the two rests, which are worth at most $(1-y)+1<1.521$.

\smallskip
\emph{One of the goods belongs to a fixed bundle and is worth at least $y$.} We merge the two rests, which are worth at most $(q-y)+1<1.521$.

\smallskip
\emph{One of the goods belongs to a part with at least three goods.} Again, it must be the leader of this part by \eqref{eq:remove}, so it is worth at least $y$, and by \cref{cl:parts} its rest $R$ is worth less than $0.531$. If the other rest is worth at most $0.7$, then we merge the two rests, which are worth less than $1.521$ in total. By \cref{cl:parts}, the only remaining case is that the other rest consists of a single good $g$. Suppose that $R+g$ is not safe for $A$. If $b$ and $c$ are separated, then both sides of $R+g$ are worth more than $0.52+\varepsilon A>0.531$, a contradiction. Otherwise, some proper subset of $R+g$ is worth more than $(1+\varepsilon)A>1.38$. However, removing a good from $R$ leaves at most $1-y$ by \eqref{eq:remove}, so every proper subset of $R+g$ is worth at most $\max\{(1-y)+1,0.531\}<1.38$.

\smallskip
\emph{Both goods belong to fixed bundles of the second type.} Let $V_b=b+b'+S_b$ and $V_c=c+c'+S_c$. We move $S_b$ to $X_0$, which is possible since $1+0.153<1.04q$, and merge $b'$ with $c'+S_c$. By our claim on fixed bundles of the second type, we have $b'\le c$, so the value of the resulting set is at most $V_c\le q$.

\smallskip
\emph{One good belongs to a fixed bundle of the second type, and the other one to a part with two goods.} Let $V=g+g'+S$ be the fixed bundle and let $\{g'',e\}$ be the part, so $\{g,g''\}=\{b,c\}$ and $g'\le g''$ by our claim. We move $S$ to $X_0$ as before and merge $g'$ and $e$. Suppose that $\{g',e\}$ is not safe for $A$. Since both goods are worth at most $1$, $b$ and $c$ are separated. Then one of $g'$ and $e$ is worth more than $b$, and the other one is worth more than $c+\varepsilon A$. If $g''=c$, then $g'\le c$, a contradiction. If $g''=b$, then $g'\le b$, so $e>b+\varepsilon A>0.52q$. Consider the test that belongs to the part $\{e,b\}$. Its second number is $b>c$. Its first number is $e>b$, unless $e>y$ and $2e+b\le2$. In this case, the first number is $y>2-2y>2-2e\ge b$. This contradicts our assumption.

\smallskip
\emph{Both goods belong to parts with two goods.} Let these parts be $\{b,e\}$ and $\{c,e'\}$. We merge $e$ and $e'$. If $\{e,e'\}$ is not safe for $A$, then as before, $b$ and $c$ are separated, and both $e$ and $e'$ are worth more than $c+\varepsilon A>0.52q$. Consider the test that belongs to the part $\{b,e\}$. Its second number is $\min\{b,e\}>c$. Its first number is $\max\{b,e\}\ge b$, or it is $y$. The latter can only happen if $2\max\{b,e\}+\min\{b,e\}\le2$, and if $b>y$ we would have $2\max\{b,e\}+\min\{b,e\}\ge2b+0.52q>2$. Thus $b\le y$. This contradicts our assumption.

If a good forms a part by itself, then its rest is empty, and merging is trivial. This covers all cases.
\end{proof}

\begin{claim}\label{cl:three}
There is no number $w>r$ with $w\ge0.52$ such that some other bundle at $E$ contains three goods worth at least $w$.
\end{claim}

\begin{proof}[Proof of \cref{cl:three}]
Suppose that such a number exists. Let $w$ be the largest one, so $w$ is the value of the third-best good $g$ of some other bundle $L$ at $E$. Let $L_1,\dots,L_k$ be the other bundles at $E$ that contain at least two goods worth at least $w$, and let $s_1>\dots>s_{2k}$ be the first two goods of each of these bundles. For each $j\in[k]$, we consider the pair $\{s_j,s_{2k+1-j}\}$.

Suppose that agent $i$ does not accept one of these pairs. By \cref{cl:pairs}, there is a test whose first number is at least $s_j$ and whose second number $w'$ is larger than $s_{2k+1-j}\ge w$. At most $j$ of the goods $s_1,\dots,s_{2k}$ reach the first number, and at most $2k-j$ of them reach the second number. Hence, these goods have at most $2k$ points. By the choice of $w$, all other goods in $L_1,\dots,L_k$ are worth at most $w<w'$. Every other bundle at $E$ that is not among $L_1,\dots,L_k$ has at most one good worth at least $w$, and therefore at most two points. Hence, the other bundles at $E$ have at most two points on average. On the other hand, since $w'>r$, the parts and the fixed bundles after $E$ have more than two points on average, and all of these points belong to the other bundles at $E$ by \cref{lem:count}, whose number is not larger. This is a contradiction.

Therefore, agent $i$ accepts all $k$ pairs. We replace $L_1,\dots,L_k$ by these pairs and $E$ by $E-r+g$. The leaders of the pairs are $s_1,\dots,s_k$, so no leader becomes worse. The good $g$ is better than $r$, and the number of goods decreases because $L$, which is one of the bundles $L_1,\dots,L_k$, contains at least three goods. This contradicts \cref{lem:exchange}(ii).
\end{proof}

Consider a test $(s,w)$ with $w>r$. As we have seen, some other bundle at $E$ has at least three points. All tests have a second number of at least $0.52$, so by \cref{cl:three}, the bundle does not contain three goods worth at least $w$. This means that
\begin{equation}\label{eq:hd}
\text{the first two goods $h$ and $d$ of some other bundle at $E$ satisfy $h\ge s$ and $d\ge w$.}
\end{equation}
We will use such bundles in the following way. We replace $E$ and this bundle by two new bundles, one of which is obtained from $E$ by replacing $f$ or $r$ by a better good, and the other one consists of $h$ or $d$ together with $f$ or $r$ and possibly other goods in $E$. All other goods in the bundle of $h$ and $d$ are left over, so if there are any, then the number of goods decreases. We call $(h,d)$ a \emph{top pair} if $h$ and $d$ are the first two goods of some other bundle at $E$.

\subsection{Bundles That Do Not Meet a Test}

\begin{claim}\label{cl:secondlarge}
If $r\ge0.52$, then $E$ meets every test. Moreover, if $f\ge0.52$, then there is no top pair $(h,d)$ with $h\ge0.52q$ and $d>f$.
\end{claim}

\begin{proof}[Proof of \cref{cl:secondlarge}]
Suppose that $r\ge0.52$ and $E$ does not meet some test. By \eqref{eq:hd}, there is a top pair $(h,d)$ with $h>f$, $h\ge0.52q$, and $d>r$. Among all such pairs, choose one with the largest $h$. We replace $E$ by $E-r+d$, and the other bundle by $A=\{h,r\}$.

We show that agent $i$ accepts $A$. If some current bundle is not safe for $A$, then \cref{cl:unsafe} yields a test $(s,w)$ with $s>h$ and $w>r$, and \eqref{eq:hd} yields a top pair that contradicts the choice of $h$. Remove $h$ and $r$ from their current bundles, and dissolve $E$. We add $E-r$ to the rest $R$ of the current bundle that contained $h$. If this bundle is a fixed bundle, then $R\le q-h\le h$. If it is $X_0$ or a part with at least three goods, then $R\le\max\{1-h,0.531\}\le h$. Here we use that the leader of the latter part is worth at least $y$, so $h$ must be the leader. If it is a part $\{h,e\}$ with $e>h$, then the corresponding test is $(e,h)$ because $2y+0.52q>2$. Since $e>h$ and $h>r$, \eqref{eq:hd} again contradicts the choice of $h$. Hence $R\le h$, and the resulting set is worth at most $h+q-r\le q(h+r)$, where the last inequality holds because $2\varepsilon h+(1+q)r\ge2\varepsilon\cdot0.52q+(1+q)\cdot0.52>q$.

If $d$ is better than $f$, then a leader improves. Otherwise, the leaders $f<h$ remain the same, and either the number of goods decreases or the second goods $r$ and $d$ are exchanged, where the bundle with the worse leader $f$ receives the better good $d$. This contradicts \cref{lem:exchange}(ii).

For the second statement, suppose that $f\ge0.52$ and there is a top pair $(h,d)$ with $h\ge0.52q$ and $d>f$. Choose one with the largest $h$, and replace the two bundles by $E-f+d$ and $\{h,f\}$. The same argument with $f$ in place of $r$ shows that agent $i$ accepts $\{h,f\}$. The leaders $f$ and $h$ are replaced by $d$ and $h$, where $d$ is better than $f$, a contradiction.
\end{proof}

\begin{claim}\label{cl:after}
Every fixed bundle after $F$ meets every test.
\end{claim}

\begin{proof}[Proof of \cref{cl:after}]
We proceed from the last fixed bundle backwards. Let $E$ be a fixed bundle after $F$ such that all fixed bundles after $E$ meet every test, and suppose that $E$ does not meet some test. By \cref{cl:secondlarge}, $r<0.52$. By the choice of $F$, $E$ meets $(y,z)$, and since $z>0.52$, we have $f\ge y$. By \eqref{eq:hd}, there is a top pair $(h,d)$ with $h>f$ and $d\ge0.52$. Among all such pairs, choose one with the largest $d$. By \cref{cl:secondlarge}, $d<f$. We replace $E$ by $E-f+h$ and the other bundle by $A=\{f,d\}$. We have $qA\ge q(y+0.52)>1.521$.

If some current bundle is not safe for $A$, then \cref{cl:unsafe} yields a test $(s,w)$ with $s>f$ and $w>d$, and \eqref{eq:hd} contradicts the choice of $d$. Remove $f$ and $d$ from their current bundles, and dissolve $E$. We add $E-f$ to the rest of the current bundle that contained $d$. The resulting set is worth at most $(q-y)+1<1.521$. Hence, agent $i$ accepts $A$. The leaders $f<h$ remain the same, and either the number of goods decreases, or the bundle with leader $f$ now has the second good $d$ instead of $r$, where $d$ is better than $r$. In the latter case, the second goods are exchanged. This contradicts \cref{lem:exchange}(ii).
\end{proof}

By \cref{cl:after}, we can let $E=F$ from now on. Since $F$ does not meet $(y,z)$, we have $f<y$, and \cref{cl:secondlarge} implies that $r<0.52$. By \eqref{eq:hd}, there is a top pair $(h,d)$ with $h\ge y$ and $d\ge z$.

\subsection{The Case \texorpdfstring{$f<z$}{f<z}}

Among all top pairs $(h,d)$ with $h\ge y$, $d>f$, and $d\ge0.52$, choose one with the largest $h$. We replace $F$ by $F-f+d$ and the other bundle by $A=\{h,f\}$. The leaders $f$ and $h$ are replaced by $d$ and $h$, so it suffices to show that agent $i$ accepts $A$ in order to obtain a contradiction to \cref{lem:exchange}(ii). By \cref{lem:structure}(ii), we have $f\ge\min\{\gamma a,0.428\}$, where $a\ge y$. In particular, $f>0.345$, $A>1.079$, and $qA>1.308$. Moreover, if $f<0.428$, then $a\le f/\gamma$.

\paragraph{Current bundles are safe.}
Suppose that a part $C$ is not safe for $A$. By (S3), $h$ and $f$ are separated. Let $C_1$ be opposite $h$, so $C_1>h+\varepsilon A$ and $C_2>f+\varepsilon A$. Suppose that $C$ has at least three goods, and let $\ell$ be its leader. By \cref{cl:parts}, $C-\ell<0.531<h$, so $\ell\in C_1$. If $C_1=\{\ell\}$, then $C_2\le2(1-\ell)<2(1-h-\varepsilon A)$ by \cref{cl:parts}. This is less than $f+\varepsilon A$ because $2h+3\varepsilon A+f>2$, a contradiction. If $C_1$ contains another good, then $C_2\le1-\ell\le1-y<f+\varepsilon A$ by \eqref{eq:remove}, a contradiction as well. Hence, $C$ consists of two goods $s\in C_1$ and $w\in C_2$. We claim that $w>f+\varepsilon A>0.52$. This is clear if $f\ge0.428$, since then $f+\varepsilon A\ge0.428+\varepsilon(y+0.428)>0.551$. Otherwise, $f\ge\gamma a$, and $a\ge s>h+\varepsilon(h+\gamma a)$ implies that $a>\frac{(1+\varepsilon)y}{1-\varepsilon\gamma}>0.855$. Hence, $f>0.4017$ and $f+\varepsilon A>0.4017+\varepsilon(y+0.4017)>0.52$. Since $s>0.8$, we have $2\max\{s,w\}+\min\{s,w\}>2$, so $(\max\{s,w\},\min\{s,w\})$ is a test. Its first number is larger than $h$, and its second number is larger than $f$ and at least $0.52$. By \eqref{eq:hd}, there is a top pair that contradicts the choice of $h$.

\paragraph{Distributing the other goods.}
Remove $h$ and $f$ from their current bundles, and dissolve $F$. We have to distribute the goods in $F-f$, which are worth at most $q-f$ in total and less than $f$ each. Let $V$ be the current bundle that contained $h$. If $V=X_0$, then we add all goods to $X_0-h$, which results in a value of at most $1-h+q-f=1+q-A<qA$.

If $V$ is a part with at least three goods, then $h$ is its leader, and we add all goods to $V-h$. If $f\ge0.428$, then the resulting set is worth less than $0.531+q-0.428<qA$. Otherwise, $a\le f/\gamma<0.911$, and by \cref{cl:parts}, the resulting set is worth less than $2(0.911-y)+q-f<0.353+q-0.345<qA$.

If $V$ is a fixed bundle and $A\ge1.1$, then we add all goods to $V-h$, and the resulting set is worth at most $(q-h)+(q-f)=2q-A\le qA$.

If $V=\{h\}$, we put all of $F-f$ in its place, since $q-f<qA$.

In the remaining cases, we use $X_0$ as well. Let $S$ be an inclusion-maximal subset of $F-f$ with $S\le qA-a$, and let $S'=F-f-S$. We add $S$ to $X_0$, which results in a value of at most $qA$. If $S'$ is empty, we are done. Otherwise, $S+g>qA-a$ for every $g\in S'$, and therefore
\begin{equation}\label{eq:Sprime}
S'-g<q-f-(qA-a)\text{ for every }g\in S',\quad\text{and}\quad S'<q-(qA-a),
\end{equation}
where the second inequality follows from the first one because $g<f$.

If $V$ is a fixed bundle and $A<1.1$, then $f<1.1-y<0.366$, and $a\le f/\gamma<0.780$. By \eqref{eq:Sprime}, $S'<0.69$, and we can add $S'$ to $V-h$, because $(q-y)+0.69<1.17<qA$.

It remains to consider a part $V=\{h,e\}$ with two goods. If $e>h$, then $(e,h)$ is a test, as $2e+h>2$, and \eqref{eq:hd} contradicts the choice of $h$. Hence, $e\le h$. We add $S'$ to $e$. Suppose that $e+S'$ is not safe for $A$. We claim that $S'\le h+\varepsilon A$, and that $S'-g<f+\varepsilon A$ for every $g\in S'$. If $f\ge0.37$, then the first inequality holds because $S'\le q-f\le q-0.37<y+\varepsilon(y+0.37)$. If $f<0.37$, then $a\le f/\gamma<0.788$, and $S'<0.70$ by \eqref{eq:Sprime}. For the second inequality, by \eqref{eq:Sprime} it suffices to show that $2f+(q+\varepsilon)(h+f)>q+a$. If $f\ge0.428$, this follows from $a<1$. Otherwise, use $a\le f/\gamma$, $h\ge y$ and $f\ge\gamma y$. After these substitutions, the difference of the two sides is at least $(2+q+\varepsilon-1/\gamma)f+(q+\varepsilon)y-q$. Since the coefficients of $f$ and $y$ are both positive, $f\ge\gamma y$, and $y>q^2/2$, this is larger than the value for $f=\gamma y$ and $y=q^2/2$, which is positive.

Now consider the two sides of $e+S'$ in \eqref{eq:unsafe}. If $h$ and $f$ are separated, then the side opposite $h$ is worth more than $h+\varepsilon A$. Since $e\le h$ and $S'\le h+\varepsilon A$, this side contains $e$ and at least one good in $S'$. The other side is a proper subset of $S'$, and is therefore worth less than $f+\varepsilon A$, a contradiction. If $h$ and $f$ are not separated, then some proper subset of $e+S'$ is worth more than $A+\varepsilon A$. However, such a subset is worth at most $\max\{S',\,e+\max_{g\in S'}(S'-g)\}<h+f+\varepsilon A$, a contradiction. We conclude that agent $i$ accepts $A$.

\subsection{The Case \texorpdfstring{$f\ge z$}{f>=z}}

Recall that $z\ge1-\gamma>0.53$ or $z>0.59$, so we have $z\ge1-\gamma$ in both cases.

\begin{claim}\label{cl:bigA}
There is no top pair $(h,d)$ with $h>f>d\ge1-\gamma$ such that $f+d\ge q$ and all current bundles are safe for $\{f,d\}$.
\end{claim}

\begin{proof}[Proof of \cref{cl:bigA}]
Suppose that there is one. Replace $F$ by $F-f+h$ and the other bundle by $A=\{f,d\}$. The leaders $f<h$ remain the same, and either the number of goods decreases, or the second goods $r$ and $d$ are exchanged, where the bundle with leader $f$ receives the better good $d$. It suffices to show that agent $i$ accepts $A$. We have $qA\ge q^2$. Remove $f$ and $d$ from their current bundles, and dissolve $F$. We have to distribute the goods in $F-f$, where $F-f\le q-f\le d$.

Let $V$ be the current bundle that contained $d$. If $V=X_0$, then we add all goods to $X_0-d$, and the resulting set is worth at most $1-d+q-f\le1$. If $V$ is a fixed bundle, then we add all goods to $V-d$, and the resulting set is worth at most $2q-A\le q$. If $V$ is a part with at least three goods, then $d$ is its leader since $y+(1-\gamma)>1$, and we add all goods to $V-d$. The resulting set is worth at most $0.531+q-f\leq 0.531+\frac q2<q^2$. If $V=\{d\}$ we put $F-f$ in its place. Finally, suppose that $V=\{d,e\}$ is a part distinct from $X_0$. Let $S$ be an inclusion-maximal subset of $F-f$ with $S\le\gamma$. We add $S$ to $X_0$, which results in a value of at most $1+\gamma=q^2$, and the set $S'$ of the other goods to $e$. Suppose that $S'$ is nonempty and that $e+S'$ is not safe for $A$. If $f$ and $d$ are separated, then both sides are worth more than $d$, but the side without $e$ is worth at most $S'\le d$, a contradiction. Otherwise, some proper subset of $e+S'$ is worth more than $(1+\varepsilon)q>1.34$. However, removing any good from $S'$ leaves less than $q-f-\gamma$ by the choice of $S$, so every proper subset is worth at most $\max\{d,1+q-\frac q2-\gamma\}<1.34$, a contradiction.
\end{proof}

\begin{claim}\label{cl:nobig}
There is no top pair $(h,d)$ with $h>f$ and $d\ge0.52q$.
\end{claim}

\begin{proof}[Proof of \cref{cl:nobig}]
Suppose that there is one, and choose one with the largest $d$. By \cref{cl:secondlarge}, $d<f$, so $f+d>2\cdot0.52q>q$. If some current bundle is not safe for $\{f,d\}$, then \cref{cl:unsafe} and \eqref{eq:hd} yield a top pair that contradicts the choice of $d$. Otherwise, we have a contradiction to \cref{cl:bigA}.
\end{proof}

Among all top pairs $(h,d)$ with $h\ge y$ and $d\ge z$, choose one with the largest $h$. Since $h\ge y>f$, we have $d<0.52q$ by \cref{cl:nobig} and $d<f$ by \cref{cl:secondlarge}. Let $J=f+d$, where we use the same symbol for the bundle $\{f,d\}$. If some current bundle is not safe for $J$, then \cref{cl:unsafe} and \eqref{eq:hd} yield a top pair whose second good is worth more than $d+\varepsilon J>0.52q$ and whose leader is worth more than $f$, contradicting \cref{cl:nobig}. Hence, all current bundles are safe for $J$. By \cref{cl:bigA}, we have $J<q$, and so $d<\frac q2$.

Let $V$ be the current bundle that contained $d$, and let $R_d=V-d$ be its rest. We have $V\ne X_0$, since the leader of $X_0$ is worth at least $y$, $d<\frac q2<y$, and $y+d>1$. Moreover, $R_d\le h$. Indeed, if $V$ is a fixed bundle, then $R_d\le q-z<y\le h$. The good $d<y$ is not the leader of a part with at least three goods, and it cannot be another good of such a part since $y+d>1$. If $V=\{d,e\}$ with $e>h$, then $e>y$ and $2e+d>2y+z>2$, so $(e,d)$ is a test, and \eqref{eq:hd} contradicts the choice of $h$.

\paragraph{Reducing to large values of $h$.}
Consider replacing $F$ by $F-f+h$ and the other bundle by $J$. As in the proof of \cref{cl:bigA}, this would improve the family, so agent $i$ does not accept $J$. Let $K=F-f$, so $K\le q-f$. After removing $f$ and $d$ from their current bundles and dissolving $F$, we have to distribute the goods in $K$ over $X_0$ and the rest $R_d$. By (S1), $X_0$ can receive goods of total value at most $\delta:=qJ-1$, and $R_d$ can receive goods of total value at most $qJ-h$. Since this must be impossible, we have the following.
\begin{itemize}
\item $K>qJ-h$, since otherwise we could add $K$ to $R_d$.
\item $K-r>\delta$. Otherwise, we could add $K-r$ to $X_0$ and $r$ to $R_d$. To see that $R_d+r$ is safe for $J$, note that $r<0.52$. If $V$ is a fixed bundle, then $R_d+r\le q-z+0.52<qJ$. If $V$ is a part, it must be a pair since $d<y$ and $y+d>1$. As $r<d$ and both goods in $R_d+r$ are worth at most $1$, they cannot satisfy \eqref{eq:unsafe}.
\item $K>(\delta-r)+(qJ-h)$. Otherwise, let $S$ be an inclusion-maximal subset of $K$ with $S\le\delta$. If $S=K$, we are done. If not, then $S>\delta-r$ as each good in $K$ is worth at most $r$, and we could add $S$ to $X_0$ and the other goods, which are worth less than $qJ-h$, to $R_d$.
\end{itemize}
Summing up the last two inequalities and using $K\le q-f$ yields $2(q-f)>2\delta+qJ-h=3qJ-2-h$. Since $f>d$ and $J>2d$, it follows that $1\ge h>3qJ+2f-2-2q>(6q+2)d-2-2q$, and therefore $d<\frac{3+2q}{6q+2}<0.586$. Since $d\ge z$, and $z>0.59$ in case (II) of the lemma, we must be in case (I). Therefore, $y>q^2-z\ge q^2-d$. Let $x\ge y$ denote the leader of $X_0$. Then $x+\varepsilon J\ge y+\varepsilon J>q^2-d+2\varepsilon d>1$ and $h+\varepsilon q\ge y+\varepsilon q>1$.

\paragraph{Splitting the goods in $F$.}
In the remaining case, the small goods in $F$ do not fit together with $J$, and we therefore use some of them to complement $h$. Since $K>qJ-h>q-h$, we can add goods in $K$ from best to worst until the value is at least $q-h$ for the first time. Let $S$ be the resulting set, and let $g$ be the good that was added last, so $S-g<q-h\le S$. We replace $F$ and the other bundle by $A=h+S$ and $A'=f+d+(K-S)$. The leaders $h$ and $f$ remain the same. Since $r\in S$, either the number of goods decreases, or the second goods $d$ and $r$ are exchanged, where the bundle with the worse leader $f$ receives the better good $d$. Hence, it suffices to show that agent $i$ accepts both bundles.

\smallskip
\emph{Agent $i$ accepts $A'$.} Since all current bundles are safe for $J$, they are also safe for $A'$ by (S2). Remove the goods in $A'$ and dissolve $F$. We have to distribute the goods in $S$. We add $S-g$ to $R_d$, and obtain a value of less than $h+(q-h)=q<qA'$. We add $g$ to $X_0$, and claim that $X_0+g$ is safe for $J$, and hence for $A'$. Suppose not. The goods in $X_0-x$ are worth less than $1-x<\varepsilon J$. If $f$ and $d$ are separated, then both sides are worth more than $d+\varepsilon J$, but the side without $x$ is worth less than $\varepsilon J+g<\varepsilon J+d$. Otherwise, one side is worth more than $J+\varepsilon J>1$ and the other side is worth more than $\varepsilon J$. The former side must contain both $x$ and $g$, so the latter side is contained in $X_0-x$, a contradiction.

\smallskip
\emph{Agent $i$ accepts $A$.} We have $A\ge q$ and $qA\ge q^2$. Since $h+\varepsilon A\ge h+\varepsilon q>1$, all parts are safe for $A$ by (S3). Remove the goods in $A$ and dissolve $F$. We have to distribute $f$ and the goods in $K-S$. The latter goods are worth at most $(q-f)-(q-h)=h-f\le1-z\le\gamma$. If $h$ belonged to $X_0$, then we add all of these goods to $X_0-h$, and the resulting set is worth at most $1-h+F-S\le1+q-A\le1$. Otherwise, we add $K-S$ to $X_0$, which results in a value of at most $1+\gamma=q^2$, and $f$ to the rest $R$ of the current bundle that contained $h$. If this bundle is a fixed bundle or a part with at least three goods, then $R+f\le0.531+(q-z)<q^2$, where we use that $f<q-d\le q-z$ and $q-h\leq q-y<0.531$. If it is a singleton part, we simply put $f$ in its place. If it is a part $\{h,e\}$, then we claim that $e\le d+\varepsilon J$. Indeed, $h\geq y>q^2-d>(1+\varepsilon)q-d>f+\varepsilon J$, where the last inequality holds because $J<q$. If $e>d+\varepsilon J$, then $\{h,e\}$ would not be safe for $J$, a contradiction. Hence, $e+f\le J+\varepsilon J<(1+\varepsilon)q<q^2$. In all cases, the resulting sets are safe for $A$.

This contradiction completes the proof of \cref{lem:pair}.\qed

\section{Allocating Larger Bundles in Advance}\label[appendix]{app:rank}

\cref{lem:reduction} allows us to allocate a single good and continue with the remaining agents and goods. The following lemma extends this reduction to several bundles with more than one good, provided that sufficiently many goods that are at least as valuable remain. We do not need it for our results, but it may be of independent interest. For example, in an instance with an identical ranking, we may allocate a pair to an agent who accepts it if both goods in the pair have rank at least $n$. An analogous reduction for MMS allocates the goods with ranks $n$ and $n+1$ \citep[see, e.g.,][]{GargTaki2021}.

\begin{lemma}\label[lemma]{lem:rank}
Fix $\alpha\in(0,1]$. Suppose that we allocate disjoint nonempty bundles to some of the agents, one bundle each, such that every agent accepts the bundle that she receives and $s\ge1$ agents remain. Suppose further that for each remaining agent and each allocated bundle of size $k$, at least $s(k-1)$ remaining goods are each worth at least as much to her as every good in that bundle. Then any $\alpha$-EPMMS allocation of the remaining goods among the $s$ agents extends to one of the original instance.
\end{lemma}

\begin{proof}
Fix a remaining agent $i$, her bundle $A$, and a partition into $s-1$ parts showing its $\alpha$-feasibility. We show that if we add all $n-s$ allocated bundles as further parts, then the resulting partition shows that $A$ is $\alpha$-feasible in the original instance. Consider an allocated bundle $B$ of size $k$, and the $s(k-1)$ goods in the statement. If a part of the original partition contains at least $k$ of these goods, then $B$ results from this part if we replace $k$ of these goods by goods of at most the same value and remove all other goods. This does not increase the maximin share of the union with $A$, so $A$ is $\alpha$-satisfactory toward $B$.

Otherwise, each of the $s-1$ parts contains at most $k-1$ of these goods, so $A$ contains at least $k-1$ of them. Suppose for contradiction that $A$ is not $\alpha$-satisfactory toward $B$. By \cref{lem:cut}(ii), there are partitions $(A_1,A_2)$ of $A$ and $(B_1,B_2)$ of $B$ with $v_i(B_j)>v_i(A_j)$ for $j\in\{1,2\}$. Since each of the $k-1$ goods is worth at least as much as every good in $B$, the bundle $B_j$ contains more goods than the number of these goods in $A_j$. It follows that $k=|B_1|+|B_2|\ge(k-1)+2$, a contradiction.
\end{proof}

\end{document}